\documentclass[aps,prl,twocolumn,superscriptaddress,10pt,article,showpacs,longbibliography,balancelastpage]{revtex4-2}
\usepackage{xcolor}
\usepackage{graphicx}
\usepackage{dcolumn}
\usepackage{bm}
\usepackage{diagbox}
\usepackage{amssymb}

\usepackage[normalem]{ulem}
\usepackage{float}
\usepackage[hidelinks]{hyperref}

\newcommand{\vbm}[0]{$\mathrm{V}_{\mathrm{B}}^-$ }

\newcommand{\nfive}[0]{${}^{15}\mathrm{N}$ }

\begin{document}

\preprint{APS/123-QED}

\title{Infinite-Temperature Spin Transport in a Strongly-Interacting Two-Dimensional Ensemble of Color Centers in Hexagonal Boron Nitride}

\author{Wonjae Lee}
\thanks{These authors contributed equally to this work.}
\affiliation{Department of Physics, Harvard University, Cambridge, Massachusetts 02138, USA}

\author{Zhelun Zhang}
\thanks{These authors contributed equally to this work.}
\affiliation{Department of Physics, Harvard University, Cambridge, Massachusetts 02138, USA}

\author{Jonathan N. Hall\'en}
\thanks{These authors contributed equally to this work.}
\affiliation{Department of Physics, Harvard University, Cambridge, Massachusetts 02138, USA}
\affiliation{Department of Physics, Boston University, 590 Commonwealth Avenue, Boston, Massachusetts 02215, USA}

\author{Sangha Kim}
\affiliation{Department of Physics, Harvard University, Cambridge, Massachusetts 02138, USA}

\author{Vincent S. Liu}
\affiliation{Department of Physics, Harvard University, Cambridge, Massachusetts 02138, USA}

\author{Ruotian Gong}
\affiliation{Department of Physics, Washington University, St. Louis, Missouri 63130, USA}
\affiliation{Department of Physics, University of California, Berkeley, California 94720, USA}

\author{Thomas Poirier}
\affiliation{Tim Taylor Department of Chemical Engineering, Kansas State University, Manhattan, Kansas 66506, USA\looseness=-1}

\author{Bingtian Ye}
\affiliation{Department of Physics, Harvard University, Cambridge, Massachusetts 02138, USA}
\affiliation{School of Physics, Peking University, Beijing 100871, China}

\author{Chong Zu}
\affiliation{Department of Physics, Washington University, St. Louis, Missouri 63130, USA}

\author{James H. Edgar}
\affiliation{Tim Taylor Department of Chemical Engineering, Kansas State University, Manhattan, Kansas 66506, USA\looseness=-1}

\author{Chris R. Laumann}
\affiliation{Department of Physics, Harvard University, Cambridge, Massachusetts 02138, USA}
\affiliation{Department of Physics, Boston University, 590 Commonwealth Avenue, Boston, Massachusetts 02215, USA}

\author{Norman Y. Yao}
\affiliation{Department of Physics, Harvard University, Cambridge, Massachusetts 02138, USA}

\date{\today}

\begin{abstract}
Strongly interacting color-center ensembles are typically three-dimensional.
While such systems have been used as both quantum sensors and simulators of many-body dynamics, accessing lower dimensional interacting spin physics remains an outstanding challenge.
Realizing this goal requires more than just a two-dimensional host material:  interactions must dominate the spin dynamics.
Here, we demonstrate dipolar-interaction dominated two-dimensional spin dynamics in ensembles of negatively charged boron vacancy (\vbm) defects in few-layer hexagonal boron nitride (hBN), where the flake thickness is smaller than the average inter-defect spacing.  
We use many-body noise spectroscopy to characterize the effective dimensionality of the interacting ensemble.
We further investigate infinite temperature spin transport in both two- and three-dimensional \vbm ensembles. 
Our measurements of the local autocorrelations distinguish transport of the conserved component of the spin magnetization from the decay of the transverse components. 
The transport is substantially slower in two-dimensional flakes than in three-dimensional ensembles.
\end{abstract}

\maketitle


Optically addressable spin defects in solids provide a versatile platform for quantum sensing and simulation, combining atomic-scale spatial resolution with robust quantum control~\cite{awschalom2018,Degen2017,Childress2013}.
As quantum sensors, they have enabled nanoscale imaging across a wide range of disciplines ranging from geophysics to the  biological and material sciences~\cite{aslam_quantum_2023,Casola2018,Rovny2024}.
At sufficiently high densities, these defects form strongly-interacting spin ensembles whose intrinsic dipolar couplings provide access to anomalous quantum dynamics~\cite{Wu2025,Kaplan-Lipkin2025,Block2024,put2025,Gao2025,Zu2021} and disordered magnetism~\cite{choi2017,Braemer2022,Kucsko2018}.

\begin{figure}[h!]
    \centering
    \includegraphics[width=\columnwidth]{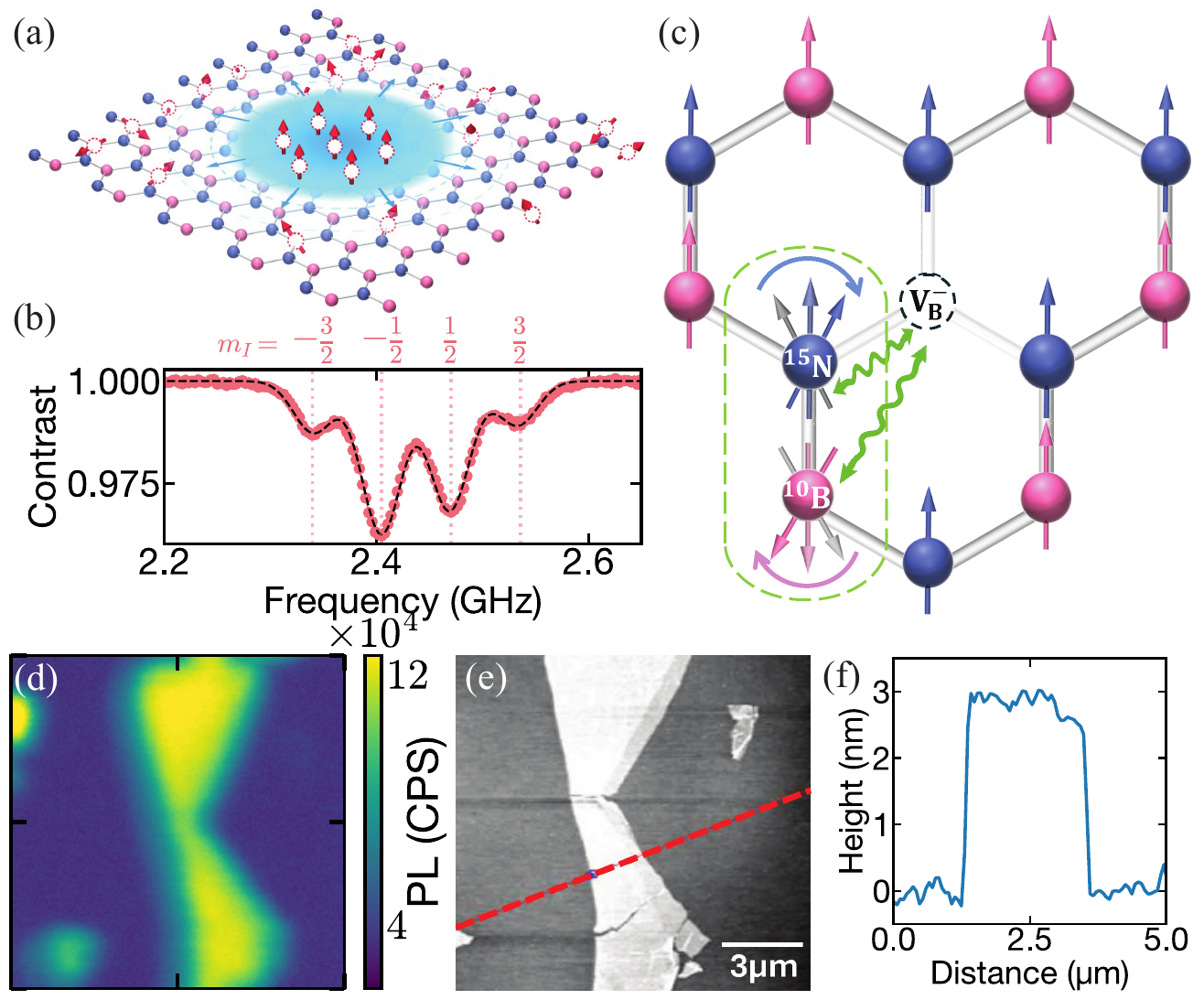}
    \caption{(a) Schematic of spin transport in a \vbm ensemble in hBN. (b) ODMR spectrum measured at $B_z = 37$\,mT, showing the  hyperfine peaks associated with the $|m_s = 0 \rangle \leftrightarrow |m_s = -1 \rangle$ transition. (c) Schematic of nuclear-spin flip-flops, mediated by transverse hyperfine interactions through virtual electronic excitations. (d) \vbm photoluminescence signals measured via confocal microscopy under the 532\,nm optical excitation. (e,f) Atomic force microscopy (AFM) characterization of the same flake as in (d) demonstrating 3\,nm-thickness. The red dashed line indicates the cut along which the AFM measurements were performed. }\label{fig:fig1}
\end{figure}

Color-center ensembles have typically occupied three-dimensional host materials~\cite{doherty2013,Aharonovich2016,awschalom2018,atature2018}, but growing efforts aim to engineer strongly interacting ensembles in lower dimensions~\cite{davis2023,Eichhorn2019,Lobaev2021}. 
The two-dimensional limit requires both a layer thinner than the characteristic inter-defect spacing, and dipolar interactions strong enough to dominate the spin dynamics.
Meeting these conditions opens distinct opportunities for sensing and simulation. 
A thin spin layer provides close and uniform proximity to a sensing target, avoiding the broad distribution of probe depths in three-dimensional ensembles~\cite{Fang2024,Vaidya31122023,tetienne2021}; moreover, dipolar interactions in 2D can generate metrologically useful entanglement directly through quench dynamics~\cite{Wu2025,Kaplan-Lipkin2025,Block2024}.
The combination of reduced dimensionality and disorder also produces qualitatively distinct coupling distributions, enabling studies of collective phenomena such as two-dimensional dipolar spin glasses and anomalous spin transport~\cite{Zu2021,Martin2023,Peng2023,rosenbaum1991dipolar,reich1990dipolar,alonso2015low}.

Progress toward the strongly-interacting 2D regime has been made by engineering thin layers of color centers within bulk hosts.
Delta-doped growth in diamond has provided access to quasi-two-dimensional ensembles of nitrogen-vacancy and silicon-vacancy centers~\cite{davis2023,Eichhorn2019,McLellan2016,Ohno2012,Lobaev2021}.
Alternatively, shallow ion implantation has been widely used to create layers of near-surface color centers~\cite{Ofori-Okai2012,Santori2009,Myers2017}.
In both approaches, the high defect densities required to access the strongly interacting 2D regime place stringent demands on layer thickness and uniformity.

Atomically thin materials have recently emerged as a distinct and intrinsically two-dimensional host platform for optically addressable spin defects~\cite{cakan2025,Aharonovich2022,liu2019,tetienne2021,azzam2021,gottscholl2020,Lee2025,stern2024}.
They can be integrated into van der Waals stacks with other functional materials and devices ~\cite{cakan2025,Aharonovich2022,liu2019,tetienne2021,azzam2021,gottscholl2020,Lee2025,stern2024}, and rapid progress has been made in predicting, creating and characterizing their native color centers. 
Yet achieving dipolar interactions strong enough to dominate the spin dynamics remains an experimental challenge.

In this Letter, we investigate dense ensembles of negatively charged boron vacancies (\vbm) in few-layer hexagonal boron nitride (hBN) and demonstrate a crossover to the strongly interacting 2D regime [Fig.~\ref{fig:fig1}].
Our main results are twofold.
First, we measure the \vbm ensemble's many-body decoherence dynamics across a wide range of both defect densities and hBN thicknesses (Table~\ref{tab:XY-8_T2_summary}).
Saturation of spin coherence time under dynamical decoupling is often taken as evidence that dipolar interactions limit the dynamics. 
We show that strong hyperfine coupling in \vbm ensembles invalidates this diagnostic: electron-spin-mediated nuclear dynamics can also limit coherence [Fig. 1(b,c)].
The functional form of the XY-8 (dynamical decoupling) decay profile instead identifies which \vbm ensembles have reached the strongly interacting 2D regime (H2, Table~\ref{tab:XY-8_T2_summary}).
Second, we probe infinite-temperature spin transport in strongly interacting two- and three-dimensional ensembles by exploiting the ‘disorder winding’ protocol~\cite{Martin2023,Peng2023} to measure the local spin survival probability [Fig.~\ref{fig:fig1}(a)].
The conserved $S^z$ density relaxes more slowly than the transverse $S^x$ spin components, consistent with spin diffusion, and transport is substantially slower in 2D than in 3D.

Our experimental system consists of multiple crystals of isotopically purified bulk $\mathrm{h}{}^{10}\mathrm{B}{}^{15}\mathrm{N}$, which were neutron irradiated at different fluences to control the \vbm defect density~\cite{supp,liu2018,janzen2024,Li2021,gong2024}; flakes of varying thicknesses are then exfoliated onto a silicon substrate~(Table~\ref{tab:XY-8_T2_summary}). 
Each \vbm hosts an electronic spin-triplet ($S=1$) ground state, where the $|m_s = \pm1 \rangle$ states are degenerate and separated from $|m_s = 0 \rangle$ by the zero-field splitting, $D_\textrm{gs} \approx 3.48$\,GHz~\cite{gottscholl2020,gottscholl2021odmr}. 
We apply a magnetic field of $B_z \approx 37$\,mT along the hBN $c$-axis to lift this degeneracy and isolate an effective two-level system $|m_s = 0, -1 \rangle$, which is then coherently manipulated using microwave pulses. 
The spin polarization of the \vbm ensemble is both initialized and readout optically via a 532\,nm laser. 

\begin{table}[h]
\begin{center}

\setlength{\fboxrule}{1.5pt}
\setlength{\fboxsep}{2pt}
\setlength{\tabcolsep}{0.8pt}

\begin{tabular}{|c||c|c|c|}
\hline
\diagbox[width=2.2cm,height=1.34cm]{Thickness}{Fluence\,\\($\mathrm{cm^{-2}}$)}
&
\raisebox{-1.5ex}{\shortstack{$1.4\times10^{16}$\\$[<1 \,\mathrm{ppm}]$}}
&
\raisebox{-1.5ex}{\shortstack{$1.4\times10^{17}$\\$[27 \,\mathrm{ppm}]$}}
&
\raisebox{-1.5ex}{\shortstack{$8.4\times10^{17}$\\$[68 \,\mathrm{ppm}]$}}
\\
\hline

\raisebox{0ex}{$>30$\,nm}
&
\begin{tabular}{c}
L3 \\ \hline
$T_2=840\pm30$ \\
$\beta=0.90\pm0.05$
\end{tabular}
&
\begin{tabular}{c}
M3 \\ \hline
$390 \pm 30$ \\
$1.01 \pm 0.13$ 
\end{tabular}
&
\begin{tabular}{c}
H3 \\ \hline
$210 \pm 10$ \\
$1.01 \pm 0.06$
\end{tabular}
\\
\hline

\raisebox{0ex}{3\,nm}
&
\begin{tabular}{c}
L2 \\ \hline
$T_2=870 \pm 50$ \\
$\beta=0.97 \pm 0.08$
\end{tabular}
&
\begin{tabular}{c}
M2 \\ \hline
$830 \pm 40$ \\
$1.04 \pm 0.08$
\end{tabular}
&
\fbox{
\begin{tabular}{c}
\textbf{H2} \\ \hline
$470 \pm 30$ \\
$0.69 \pm 0.06 $
\end{tabular}
}
\\
\hline

\end{tabular}
\end{center}

\caption{Summary of parameters for all samples across different
\vbm densities and thicknesses.
The neutron fluence indicates the defect creation dose used to generate
\vbm defects~\cite{supp}. The XY-8 decoherence profiles are fitted to a stretched
exponential form,
$C(t)=\exp\left[-(t/T_2)^\beta\right]$, where $T_2$ is given in ns.
\label{tab:XY-8_T2_summary}}
\end{table}

\begin{figure}
    \centering
    \includegraphics[width=\columnwidth]{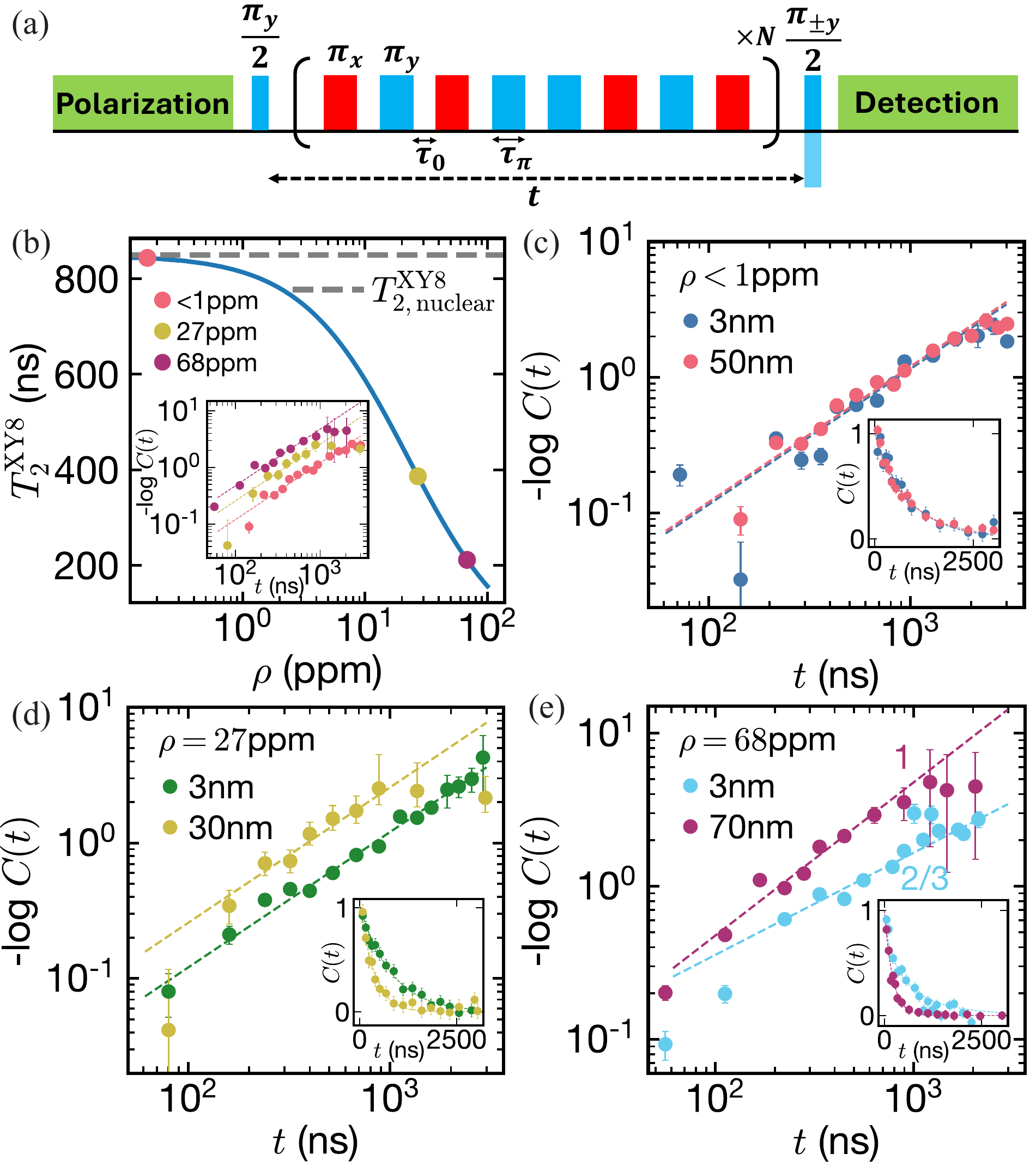}
    \caption{(a) Schematic of the XY-8 pulse sequence. The interpulse spacing $\tau_0$ is fixed while the number of pulses is varied, keeping the center frequency of the filter function constant during the measurement. Differential measurements are performed to suppress the effects of charge  dynamics~\cite{supp}. (b) Predicted $T_{2}^\mathrm{XY8}$ as a function of \vbm density from DTWA simulations, including the contribution from nuclear-spin-induced decoherence $T_\mathrm{2}^\mathrm{XY8}\sim850$\,ns. Symbols indicate densities estimated from the measured XY-8 coherence times of the three-dimensional samples L3, M3, and H3 (inset). For the dilute sample L3, the decoherence is dominated by nuclear spin dynamics, preventing a reliable density estimate. 
    (c) XY-8 measurements of samples L3 ($\beta = 0.90\pm0.05$, pink) and L2 with ($\beta = 0.97\pm0.08$, blue), where $\beta$ denotes the stretch exponent. (d) Corresponding measurements of samples M3 ($\beta = 1.01\pm0.13$, gold) and M2 ($\beta = 1.04\pm0.08$, green). (e) Measurements of samples H3 ($\beta = 1.01\pm0.06$, purple) and H2 ($\beta = 0.69\pm0.06$, cyan). The reduced stretch exponent of H2 indicates two-dimensional spin dynamics.
    }
    \label{fig:fig2}
\end{figure}

\emph{Characterizing the interacting regime}---Probing the intrinsic dipolar interactions between spin defects is challenging because environmental noise and local disorder often dominate the dynamics.
Dynamical decoupling can mitigate these effects, and the dipolar-interaction-limited regime is conventionally identified by two signatures: (i) the saturation of the coherence time $T_2$ as a function of the dynamical decoupling parameters and (ii) an extension of the saturated $T_2$ upon further decoupling the dipolar interactions themselves.
For the former, one often employs a so-called XY-8 dynamical decoupling sequence [Fig.~\ref{fig:fig2}(a)], which is designed to suppress fluctuating on-site fields while preserving the native dipolar interactions~\cite{choi2020,Du2009,Lange2010,gong2023}. 
By decreasing the interpulse spacing in the XY-8 sequence, the decoupling bandwidth can be extended to progressively higher frequencies, suppressing environmental fluctuations until $T_2$ saturates at its dipolar-interaction-limited value. 
For the latter, one asks whether the saturated XY-8 coherence time-scale is further extended by utilizing a pulse sequence (e.g.~DROID) that also suppresses the dipolar interactions~\cite{gong2023,Zhou2020}. 

We begin by measuring the lowest density \vbm samples (L2, L3 in Table~\ref{tab:XY-8_T2_summary}). 
For both thick and thin flakes, we observe a saturation of $T_2^\mathrm{XY8}$ at approximately $\sim 850$\,ns~\cite{supp}. 
Intriguingly, we do not observe any coherence enhancement under  DROID, suggesting  that the saturated XY-8 coherence may not actually be limited by dipolar interactions~\cite{supp}.

\emph{Coherence saturation from hyperfine-mediated nuclear dynamics}---
The large hyperfine splitting of the \vbm defect compared to other color centers suggests that coupled electron-nuclear spin dynamics may underlie the observed XY-8 saturation. 
Each \vbm spin is coupled to nearby nuclear spins through the hyperfine interaction, $H_\mathrm{hyp} = \sum_j \mathbf{S}\mathbf{A}^j\mathbf{I}^j$, where $\mathbf{I}^j$ is the spin operator of the $j$th nuclear spin and $\mathbf{A}^j$ is the corresponding hyperfine tensor.
The three nearest-neighbor \nfive nuclei ($I=1/2$) split the \vbm electronic transition into four principal hyperfine lines separated by $A_{zz}\approx (2\pi) \times 66\,\mathrm{MHz}$ [Fig.~\ref{fig:fig1}(b)]~\cite{ivady2020,clua2023}. 
Couplings to further nuclei broaden these principal lines into peaks of width similar to our experimentally accessible Rabi frequencies, $\Omega \approx (2\pi)\times 60-80\,\mathrm{MHz}$; thus, our experiments predominantly address a single hyperfine manifold and spins at the edges of the hyperfine peak are only weakly driven~\cite{supp}. 
These hyperfine interactions can drive nuclear spin dynamics in two ways.
First, there is direct spin exchange between the nuclear spins and the \vbm electronic spin, but this is strongly suppressed by the zero-field splitting.
Second, virtual electron-spin flips mediate indirect exchange between nuclear spins [Fig.~\ref{fig:fig1}(c)].
These mediated interactions are orders of magnitude \emph{stronger} than the direct nuclear dipolar couplings and therefore dominate nuclear-spin evolution.
The resulting dynamics cause the \vbm transition frequency to fluctuate, introducing a time-dependent detuning for the microwave pulses used in the dynamical decoupling sequence [Fig.~\ref{fig:fig2}(a)]~\cite{supp}.

Unlike the slow evolution generated by direct nuclear dipole-dipole couplings, these hyperfine-mediated detuning fluctuations are relevant on our experimental control timescales.
Indeed, during finite-duration microwave pulses, these fluctuations introduce rotation errors that are not fully compensated by the XY-8 sequence; the accumulation of these errors naturally leads to coherence decay, providing a possible explanation for our observed $T_2^\mathrm{XY8}$ saturation.
To quantify this mechanism, we perform an analytical estimate based on an infinite-temperature expansion of the hyperfine-field autocorrelation function and exact-diagonalization numerical simulations~\cite{supp}. 
The simulations explicitly account for the first two shells of nuclear spins, the finite width of the hyperfine peaks and the finite Rabi frequency of the microwave pulses. 
Both approaches predict a hyperfine-induced limit of $T_2^\mathrm{XY8} \sim 1\,\mu \mathrm{s}$~\cite{supp}, consistent with the experimentally observed saturation at approximately $850$\,ns.

\emph{Approaching two-dimensional, strongly-interacting ensembles}---The interaction-limited regime can only be accessed in sufficiently dense \vbm ensembles where defect-defect interactions are strong relative to the 
nuclear-spin-induced time-scale described above.
For our highest-density samples (H2, H3 in Table~\ref{tab:XY-8_T2_summary}),  we observe XY8-saturated coherence times well below the nuclear-spin limit of $\sim1\,\mu$s, suggesting that this regime is indeed accessible.
However, we note that shorter coherence times could also arise from additional impurities or damage introduced during higher-fluence irradiation~\cite{haykal2022,Durand2023}.

To distinguish these possibilities while also probing the effective dimensionality, we analyze the temporal profile of the $T_2^\mathrm{XY8}$ decay.
The key insight is that dipolar interactions produce a characteristic decoherence profile whose functional form encodes the dimensionality of the ensemble.
For long-range dipolar interactions in a positionally disordered ensemble, the interaction-dominated decay takes the form~\cite{davis2023}
\begin{equation}
    C(t)\approx\exp\!\left[-c\rho_D(J_0t)^{D/3}\right],
\end{equation}
where $D$ is the effective spatial dimension, $\rho_D$ is the corresponding spin density in a $D$-dimensional volume, $J_0$ is the dipolar coupling constant, and $c$ is a dimensionless factor.
Thus, while the density sets the decay timescale, the dimensionality determines the stretch exponent $\beta=D/3$: A three-dimensional \vbm ensemble should exhibit exponential decay, while a two-dimensional ensemble should exhibit stretched-exponential decay with $\beta=2/3$.

As depicted in Fig.~\ref{fig:fig2}e (purple data), sample H3 (70\,nm thickness)  exhibits three-dimensional spin dynamics with nearly exponential decay ($\beta=1.01 \pm 0.06$).
By reducing the thickness to $\sim 3$\,nm (approximately 9 hBN layers), we observe a qualitatively different decoherence profile with a stretch exponent $\beta=0.69 \pm 0.06$, consistent with the spin dynamics being effectively two-dimensional.
This provides direct evidence that the dynamics are governed by inter-defect dipolar interactions and identifies sample H2 as a strongly-interacting, two-dimensional ensemble.

Two remarks are in order.
First, we estimate the \vbm densities [Table~\ref{tab:XY-8_T2_summary}] by comparing the measured $T_2^\mathrm{XY8}$ values with predictions from discrete truncated Wigner approximation (DTWA) simulations~\cite{supp}.
For the highest-density samples, we obtain $\rho\approx68$\,ppm, corresponding to an average inter-defect spacing of $\sim5$\,nm~\footnote{The quoted densities include all \vbm defects. 
Addressing a single hyperfine peak drives approximately $3/8$ of the spins, giving an effective density of $26$\,ppm and an average inter-defect spacing of $7$\,nm~\cite{supp}. Throughout the text, $\rho$ denotes the three-dimensional volumetric spin density. 
For a thin layered ensemble of thickness $d$, the corresponding two-dimensional areal density is $\sigma=\rho \cdot d$.}.
This spacing is consistent with the observed three-dimensional dynamics in H3 (70\,nm thickness) and two-dimensional dynamics in H2 (3\,nm thickness).
Second, at intermediate densities ($\rho\approx 28$~ppm), $T_2^{\rm XY8}$ saturates below the nuclear-spin-induced limit in sample M3 (30\,nm thickness), but not in sample M2 (3\,nm thickness).
This reflects the reduced number of nearby interacting defects in thinner ensembles.
Thus, although sample M2 satisfies the geometric condition for two-dimensionality, its coherence remains limited by nuclear spins, obscuring the dimensional signature of dipolar dynamics~\cite{supp}.

\begin{figure}
    \centering
    \includegraphics[width=\columnwidth]{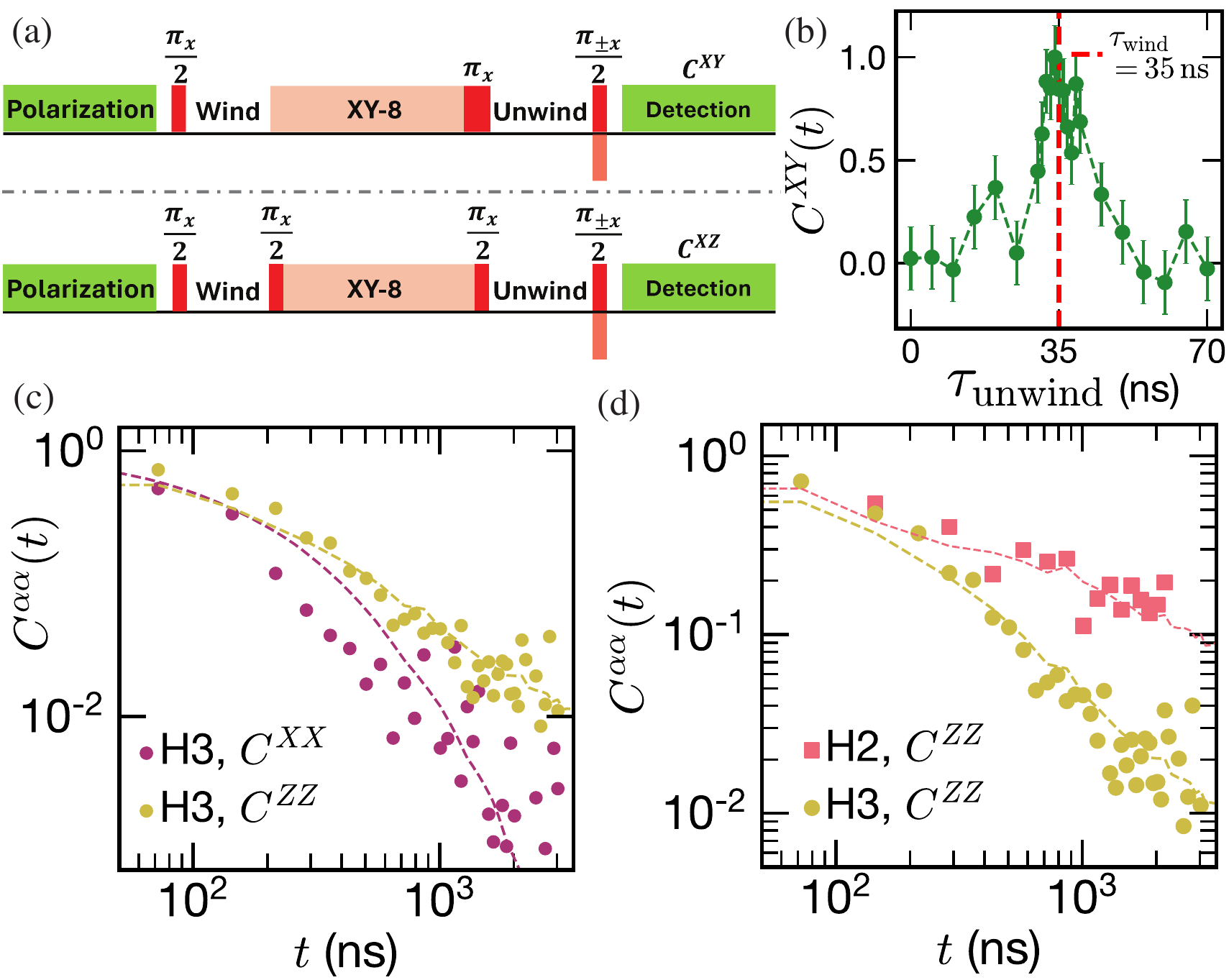}
    \caption{(a) Disorder-winding pulse sequences probing linear combinations of local spin autocorrelations: $\sum_i \langle S^x_i (t) S^x_i (0) \rangle$ and $\sum_i \langle S^y_i (t) S^y_i (0) \rangle$  for $C^{XY}(t)$ (top), and $\sum_i \langle S^x_i (t) S^x_i (0) \rangle$ and $\sum_i \langle S^z_i (t) S^z_i (0) \rangle$ for $C^{XZ}(t)$ (bottom). (b) Normalized spin polarization $C^{XY}$ of sample H2 as a function of the unwinding time, showing an echo revival at $\tau_\mathrm{wind} = \tau_\mathrm{unwind}$. The XY-8 sequence consists of a single cycle with $N = 8$ pulses. (c) Extracted local autocorrelators $C^{XX}(t)$ (purple) and $C^{ZZ}(t)$ (gold) for the three-dimensional sample H3, with DTWA predictions incorporating off-resonant pulse errors and imperfect unwinding due to dynamic disorder, independently characterized experimentally~\cite{supp}. (d) Comparison of $C^{ZZ}(t)$ between the three-dimensional sample H3 (gold) and two-dimensional sample H2 (pink), with theoretical predictions~\cite{supp}.
    }\label{fig:fig3}
\end{figure}

\emph{Spin transport in two-dimensional \vbm ensembles}---Having observed interaction-dominated two-dimensional spin dynamics, we now investigate how a conserved spin polarization spreads through this disordered dipolar network.
Keeping only energy-conserving terms (i.e.~secular approximation), the dipolar interactions reduce to an XXZ model,
\begin{equation}\label{eq:vb_dipole_int2}
H_\textrm{dip} = \sum_{i<j} - \frac{J_0 A_{ij}}{r^3_{ij}} \left[ S_i^z S_j^z - \frac{1}{2} (S_i^+ S_j^- + S_i^- S_j^+) \right],
\end{equation}
where $A_{ij} = 1-3\cos^2\theta_{ij}$ captures the dipolar angular dependence and total $S^z=\sum_i S_i^z$ is manifestly conserved. 
Transport of this conserved $S^z$-density is expected to be diffusive at sufficiently late times~\cite{Khemani2018,Ye2020}. 
However, positional disorder generates a broad distribution of interaction strengths, potentially enabling strongly coupled spin clusters to retain memory of the initial polarization for anomalously long time-scales~\cite{Zu2021, Bulchandani2017}.

To probe these dynamics, our goal is to measure local $S^z$ autocorrelations, which quantify how much spin polarization remains at an initial site as a function of time~\cite{Peng2023, Zu2021}.
However, isolating such local autocorrelations is challenging since our experiments only provide access to global controls and readout, naturally yielding signals that contain correlations between different sites.
To overcome this limitation, we leverage the system's intrinsic on-site disorder, $\sum_i h_i S_i^z$, through a \emph{disorder winding} protocol~\cite{Martin2023,Peng2023}.

As depicted in Fig.~\ref{fig:fig3}a (top panel), the protocol brackets XY-8 evolution with so-called winding and unwinding intervals.
During winding, each spin accumulates a site-dependent phase, $\theta_i=h_i\tau_\mathrm{wind}$, randomizing its orientation within the winding plane~\cite{supp}.
Following the XY-8 evolution, a $\pi$-pulse and an equal unwinding interval refocus the disorder-induced phases, so that each spin is measured along its initial local orientation [Fig.~\ref{fig:fig3}(b)].
Averaging over the random phases suppresses cross-site contributions, leaving only the desired infinite-temperature local autocorrelations.
The resulting signal is a linear combination of $S^x$ autocorrelations,  $\sum_i \langle S^x_i (t) S^x_i (0) \rangle$, and $S^y$ autocorrelations, $\sum_i \langle S^y_i (t) S^y_i (0) \rangle$, 
where $\langle \cdot \rangle$ denotes an infinite temperature average.
A simple modification of the protocol [bottom, Fig.~\ref{fig:fig3}(a)] to prepare randomized initial states in the $xz$-plane yields an analogous linear combination of $S^x$ and $S^z$ autocorrelations~\cite{supp}.
Rotational symmetry about the $z$-axis implies $\langle S_i^x(t)S_i^x(0)\rangle=\langle S_i^y(t)S_i^y(0)\rangle$, allowing us to combine the two disorder winding measurements to extract the local autocorrelations $C^{XX}(t)=\langle S_i^x(t)S_i^x(0)\rangle$ and $C^{ZZ}(t)=\langle S_i^z(t)S_i^z(0)\rangle$.

One expects the dynamics of these two autocorrelators to be quite distinct. 
Indeed, conservation of total $S^z$ implies that local $S^z$ polarization can relax only through transport to other sites, whereas the transverse $S^x$ magnetization can simply decay.
One therefore expects $C^{ZZ}(t)$ to decay significantly more slowly than $C^{XX}(t)$, providing a natural diagnostic of the distinct dynamics of a conserved spin density.
This hierarchy is indeed borne out by the data for our high-density three-dimensional sample H3 [Fig.~\ref{fig:fig3}(c)] (see the Supplemental Material for analogous measurements on H2~\cite{supp}).

Focusing on the dynamics of the conserved spin density, we next explore how confinement to two dimensions modifies the transport.
Comparing $C^{ZZ}(t)$ for samples H2 and H3, we observe substantially slower decay in the two-dimensional ensemble [Fig.~\ref{fig:fig3}(d)], indicating that the local spin polarization persists for longer times.
This is consistent with the fact that conventional spin diffusion predicts $C^{ZZ}(t)\propto t^{-d/2}$, corresponding to a slower decay in 2D than in 3D~\cite{Zu2021}.
However, disorder substantially delays the onset of this asymptotic regime.
Indeed, our DTWA simulations recover the expected diffusive power-laws only at times $t \gtrsim 100\,\mu$s, beyond the experimentally accessible evolution times for both H2 and H3~\cite{supp}.

\emph{Outlook}---Our work opens the door to several intriguing future directions.
First, advances in pulse engineering offer a promising route to increase the fraction of driven \vbm spins, thereby suppressing nuclear-spin-induced decoherence~\cite{Nakamura2026,Sadi2026}. 
This could substantially relax the defect density requirements for accessing the interaction-limited regime.
Second, the two-dimensional geometry of few-layer hBN is ideally suited to local, in situ probing of correlated quantum materials while also offering access to spin squeezing through native dipolar interactions.
This combination makes \vbm ensembles a promising platform for entanglement-enhanced quantum sensing in the solid state~\cite{Wu2025,Casola2018,Fang2024,Vaidya31122023,tetienne2021}.
Finally, our results establish \vbm ensembles as a new platform for exploring the rich many-body physics which arises through the combination of disorder, long-ranged interactions, and reduced dimensionality~\cite{davis2023,rosenbaum1991dipolar,reich1990dipolar,alonso2015low}.

\emph{Acknowledgements}---We gratefully acknowledge the insight of and discussions with W. Wu, C. Liu, T. Luo, J. Liu, T. Kaufmann, T. Provost, and V. Jacques. 
This work was supported by the National Science Foundation through the Quantum Leap Challenge Institute for Fault Tolerant Quantum Systems, Architectures and Applications (QLCI-FTQSAA) under Award No. 2553619.
J. H. Edgar and T. Poirier appreciate support for hBN crystal growth from the National Science Foundation, award number 2413808.  Neutron irradiation of the hexagonal boron nitride crystals at the Ohio State University was supported by the U.S. Department of Energy, Office of Nuclear Energy under DOE Idaho Operations Office Contract DE-AC07- 05ID14517 as part of a Nuclear Science User Facilities award (24-4911 DOI: 10.46936/NSUF/60019037) and (23-4683 DOI 10.46936/NSUF/60019038).

\bibliography{ms}

\providecommand{\noopsort}[1]{}\providecommand{\singleletter}[1]{#1}%
\begin{thebibliography}{77}%
\makeatletter
\providecommand \@ifxundefined [1]{%
 \@ifx{#1\undefined}
}%
\providecommand \@ifnum [1]{%
 \ifnum #1\expandafter \@firstoftwo
 \else \expandafter \@secondoftwo
 \fi
}%
\providecommand \@ifx [1]{%
 \ifx #1\expandafter \@firstoftwo
 \else \expandafter \@secondoftwo
 \fi
}%
\providecommand \natexlab [1]{#1}%
\providecommand \enquote  [1]{``#1''}%
\providecommand \bibnamefont  [1]{#1}%
\providecommand \bibfnamefont [1]{#1}%
\providecommand \citenamefont [1]{#1}%
\providecommand \href@noop [0]{\@secondoftwo}%
\providecommand \href [0]{\begingroup \@sanitize@url \@href}%
\providecommand \@href[1]{\@@startlink{#1}\@@href}%
\providecommand \@@href[1]{\endgroup#1\@@endlink}%
\providecommand \@sanitize@url [0]{\catcode `\\12\catcode `\$12\catcode `\&12\catcode `\#12\catcode `\^12\catcode `\_12\catcode `\%12\relax}%
\providecommand \@@startlink[1]{}%
\providecommand \@@endlink[0]{}%
\providecommand \url  [0]{\begingroup\@sanitize@url \@url }%
\providecommand \@url [1]{\endgroup\@href {#1}{\urlprefix }}%
\providecommand \urlprefix  [0]{URL }%
\providecommand \Eprint [0]{\href }%
\providecommand \doibase [0]{https://doi.org/}%
\providecommand \selectlanguage [0]{\@gobble}%
\providecommand \bibinfo  [0]{\@secondoftwo}%
\providecommand \bibfield  [0]{\@secondoftwo}%
\providecommand \translation [1]{[#1]}%
\providecommand \BibitemOpen [0]{}%
\providecommand \bibitemStop [0]{}%
\providecommand \bibitemNoStop [0]{.\EOS\space}%
\providecommand \EOS [0]{\spacefactor3000\relax}%
\providecommand \BibitemShut  [1]{\csname bibitem#1\endcsname}%
\let\auto@bib@innerbib\@empty
\bibitem [{\citenamefont {Awschalom}\ \emph {et~al.}(2018)\citenamefont {Awschalom}, \citenamefont {Hanson}, \citenamefont {Wrachtrup},\ and\ \citenamefont {Zhou}}]{awschalom2018}%
  \BibitemOpen
  \bibfield  {author} {\bibinfo {author} {\bibfnamefont {D.~D.}\ \bibnamefont {Awschalom}}, \bibinfo {author} {\bibfnamefont {R.}~\bibnamefont {Hanson}}, \bibinfo {author} {\bibfnamefont {J.}~\bibnamefont {Wrachtrup}},\ and\ \bibinfo {author} {\bibfnamefont {B.~B.}\ \bibnamefont {Zhou}},\ }\bibfield  {title} {\bibinfo {title} {Quantum technologies with optically interfaced solid-state spins},\ }\href {https://www.nature.com/articles/s41566-018-0232-2} {\bibfield  {journal} {\bibinfo  {journal} {Nature Photonics}\ }\textbf {\bibinfo {volume} {12}},\ \bibinfo {pages} {516} (\bibinfo {year} {2018})}\BibitemShut {NoStop}%
\bibitem [{\citenamefont {Degen}\ \emph {et~al.}(2017)\citenamefont {Degen}, \citenamefont {Reinhard},\ and\ \citenamefont {Cappellaro}}]{Degen2017}%
  \BibitemOpen
  \bibfield  {author} {\bibinfo {author} {\bibfnamefont {C.~L.}\ \bibnamefont {Degen}}, \bibinfo {author} {\bibfnamefont {F.}~\bibnamefont {Reinhard}},\ and\ \bibinfo {author} {\bibfnamefont {P.}~\bibnamefont {Cappellaro}},\ }\bibfield  {title} {\bibinfo {title} {Quantum sensing},\ }\href {https://doi.org/10.1103/RevModPhys.89.035002} {\bibfield  {journal} {\bibinfo  {journal} {Rev. Mod. Phys.}\ }\textbf {\bibinfo {volume} {89}},\ \bibinfo {pages} {035002} (\bibinfo {year} {2017})}\BibitemShut {NoStop}%
\bibitem [{\citenamefont {Childress}\ and\ \citenamefont {Hanson}(2013)}]{Childress2013}%
  \BibitemOpen
  \bibfield  {author} {\bibinfo {author} {\bibfnamefont {L.}~\bibnamefont {Childress}}\ and\ \bibinfo {author} {\bibfnamefont {R.}~\bibnamefont {Hanson}},\ }\bibfield  {title} {\bibinfo {title} {Diamond nv centers for quantum computing and quantum networks},\ }\href {https://doi.org/10.1557/mrs.2013.20} {\bibfield  {journal} {\bibinfo  {journal} {MRS Bulletin}\ }\textbf {\bibinfo {volume} {38}},\ \bibinfo {pages} {134} (\bibinfo {year} {2013})}\BibitemShut {NoStop}%
\bibitem [{\citenamefont {Aslam}\ \emph {et~al.}(2023)\citenamefont {Aslam}, \citenamefont {Zhou}, \citenamefont {Urbach}, \citenamefont {Turner}, \citenamefont {Walsworth}, \citenamefont {Lukin},\ and\ \citenamefont {Park}}]{aslam_quantum_2023}%
  \BibitemOpen
  \bibfield  {author} {\bibinfo {author} {\bibfnamefont {N.}~\bibnamefont {Aslam}}, \bibinfo {author} {\bibfnamefont {H.}~\bibnamefont {Zhou}}, \bibinfo {author} {\bibfnamefont {E.~K.}\ \bibnamefont {Urbach}}, \bibinfo {author} {\bibfnamefont {M.~J.}\ \bibnamefont {Turner}}, \bibinfo {author} {\bibfnamefont {R.~L.}\ \bibnamefont {Walsworth}}, \bibinfo {author} {\bibfnamefont {M.~D.}\ \bibnamefont {Lukin}},\ and\ \bibinfo {author} {\bibfnamefont {H.}~\bibnamefont {Park}},\ }\bibfield  {title} {\bibinfo {title} {Quantum sensors for biomedical applications},\ }\href {https://doi.org/10.1038/s42254-023-00558-3} {\bibfield  {journal} {\bibinfo  {journal} {Nature Reviews Physics}\ }\textbf {\bibinfo {volume} {5}},\ \bibinfo {pages} {157} (\bibinfo {year} {2023})}\BibitemShut {NoStop}%
\bibitem [{\citenamefont {Casola}\ \emph {et~al.}(2018)\citenamefont {Casola}, \citenamefont {van~der Sar},\ and\ \citenamefont {Yacoby}}]{Casola2018}%
  \BibitemOpen
  \bibfield  {author} {\bibinfo {author} {\bibfnamefont {F.}~\bibnamefont {Casola}}, \bibinfo {author} {\bibfnamefont {T.}~\bibnamefont {van~der Sar}},\ and\ \bibinfo {author} {\bibfnamefont {A.}~\bibnamefont {Yacoby}},\ }\bibfield  {title} {\bibinfo {title} {Probing condensed matter physics with magnetometry based on nitrogen-vacancy centres in diamond},\ }\href {https://doi.org/10.1038/natrevmats.2017.88} {\bibfield  {journal} {\bibinfo  {journal} {Nature Reviews Materials}\ }\textbf {\bibinfo {volume} {3}},\ \bibinfo {pages} {17088} (\bibinfo {year} {2018})}\BibitemShut {NoStop}%
\bibitem [{\citenamefont {Rovny}\ \emph {et~al.}(2024)\citenamefont {Rovny}, \citenamefont {Gopalakrishnan}, \citenamefont {Jayich}, \citenamefont {Maletinsky}, \citenamefont {Demler},\ and\ \citenamefont {de~Leon}}]{Rovny2024}%
  \BibitemOpen
  \bibfield  {author} {\bibinfo {author} {\bibfnamefont {J.}~\bibnamefont {Rovny}}, \bibinfo {author} {\bibfnamefont {S.}~\bibnamefont {Gopalakrishnan}}, \bibinfo {author} {\bibfnamefont {A.~C.~B.}\ \bibnamefont {Jayich}}, \bibinfo {author} {\bibfnamefont {P.}~\bibnamefont {Maletinsky}}, \bibinfo {author} {\bibfnamefont {E.}~\bibnamefont {Demler}},\ and\ \bibinfo {author} {\bibfnamefont {N.~P.}\ \bibnamefont {de~Leon}},\ }\bibfield  {title} {\bibinfo {title} {Nanoscale diamond quantum sensors for many-body physics},\ }\href {https://doi.org/10.1038/s42254-024-00775-4} {\bibfield  {journal} {\bibinfo  {journal} {Nature Reviews Physics}\ }\textbf {\bibinfo {volume} {6}},\ \bibinfo {pages} {753} (\bibinfo {year} {2024})}\BibitemShut {NoStop}%
\bibitem [{\citenamefont {Wu}\ \emph {et~al.}(2025)\citenamefont {Wu}, \citenamefont {Davis}, \citenamefont {Hughes}, \citenamefont {Ye}, \citenamefont {Wang}, \citenamefont {Kufel}, \citenamefont {Ono}, \citenamefont {Meynell}, \citenamefont {Block}, \citenamefont {Liu}, \citenamefont {Yang}, \citenamefont {Bleszynski~Jayich},\ and\ \citenamefont {Yao}}]{Wu2025}%
  \BibitemOpen
  \bibfield  {author} {\bibinfo {author} {\bibfnamefont {W.}~\bibnamefont {Wu}}, \bibinfo {author} {\bibfnamefont {E.~J.}\ \bibnamefont {Davis}}, \bibinfo {author} {\bibfnamefont {L.~B.}\ \bibnamefont {Hughes}}, \bibinfo {author} {\bibfnamefont {B.}~\bibnamefont {Ye}}, \bibinfo {author} {\bibfnamefont {Z.}~\bibnamefont {Wang}}, \bibinfo {author} {\bibfnamefont {D.}~\bibnamefont {Kufel}}, \bibinfo {author} {\bibfnamefont {T.}~\bibnamefont {Ono}}, \bibinfo {author} {\bibfnamefont {S.~A.}\ \bibnamefont {Meynell}}, \bibinfo {author} {\bibfnamefont {M.}~\bibnamefont {Block}}, \bibinfo {author} {\bibfnamefont {C.}~\bibnamefont {Liu}}, \bibinfo {author} {\bibfnamefont {H.}~\bibnamefont {Yang}}, \bibinfo {author} {\bibfnamefont {A.~C.}\ \bibnamefont {Bleszynski~Jayich}},\ and\ \bibinfo {author} {\bibfnamefont {N.~Y.}\ \bibnamefont {Yao}},\ }\bibfield  {title} {\bibinfo {title} {Spin squeezing in an ensemble of nitrogen--vacancy centres in diamond},\ }\href {https://doi.org/10.1038/s41586-025-09524-8} {\bibfield
  {journal} {\bibinfo  {journal} {Nature}\ }\textbf {\bibinfo {volume} {646}},\ \bibinfo {pages} {74} (\bibinfo {year} {2025})}\BibitemShut {NoStop}%
\bibitem [{\citenamefont {Kaplan-Lipkin}\ \emph {et~al.}(2025{\natexlab{a}})\citenamefont {Kaplan-Lipkin}, \citenamefont {Crowley}, \citenamefont {Hallén}, \citenamefont {Wang}, \citenamefont {Wu}, \citenamefont {Chern}, \citenamefont {Laumann}, \citenamefont {Pollet},\ and\ \citenamefont {Yao}}]{Kaplan-Lipkin2025}%
  \BibitemOpen
  \bibfield  {author} {\bibinfo {author} {\bibfnamefont {A.}~\bibnamefont {Kaplan-Lipkin}}, \bibinfo {author} {\bibfnamefont {P.~J.~D.}\ \bibnamefont {Crowley}}, \bibinfo {author} {\bibfnamefont {J.~N.}\ \bibnamefont {Hallén}}, \bibinfo {author} {\bibfnamefont {Z.}~\bibnamefont {Wang}}, \bibinfo {author} {\bibfnamefont {W.}~\bibnamefont {Wu}}, \bibinfo {author} {\bibfnamefont {S.}~\bibnamefont {Chern}}, \bibinfo {author} {\bibfnamefont {C.~R.}\ \bibnamefont {Laumann}}, \bibinfo {author} {\bibfnamefont {L.}~\bibnamefont {Pollet}},\ and\ \bibinfo {author} {\bibfnamefont {N.~Y.}\ \bibnamefont {Yao}},\ }\href {https://arxiv.org/abs/2512.19781} {\bibinfo {title} {Theory of scalable spin squeezing with disordered quantum dipoles}} (\bibinfo {year} {2025}{\natexlab{a}}),\ \Eprint {https://arxiv.org/abs/2512.19781} {arXiv:2512.19781 [quant-ph]} \BibitemShut {NoStop}%
\bibitem [{\citenamefont {Block}\ \emph {et~al.}(2024)\citenamefont {Block}, \citenamefont {Ye}, \citenamefont {Roberts}, \citenamefont {Chern}, \citenamefont {Wu}, \citenamefont {Wang}, \citenamefont {Pollet}, \citenamefont {Davis}, \citenamefont {Halperin},\ and\ \citenamefont {Yao}}]{Block2024}%
  \BibitemOpen
  \bibfield  {author} {\bibinfo {author} {\bibfnamefont {M.}~\bibnamefont {Block}}, \bibinfo {author} {\bibfnamefont {B.}~\bibnamefont {Ye}}, \bibinfo {author} {\bibfnamefont {B.}~\bibnamefont {Roberts}}, \bibinfo {author} {\bibfnamefont {S.}~\bibnamefont {Chern}}, \bibinfo {author} {\bibfnamefont {W.}~\bibnamefont {Wu}}, \bibinfo {author} {\bibfnamefont {Z.}~\bibnamefont {Wang}}, \bibinfo {author} {\bibfnamefont {L.}~\bibnamefont {Pollet}}, \bibinfo {author} {\bibfnamefont {E.~J.}\ \bibnamefont {Davis}}, \bibinfo {author} {\bibfnamefont {B.~I.}\ \bibnamefont {Halperin}},\ and\ \bibinfo {author} {\bibfnamefont {N.~Y.}\ \bibnamefont {Yao}},\ }\bibfield  {title} {\bibinfo {title} {Scalable spin squeezing from finite-temperature easy-plane magnetism},\ }\href {https://doi.org/10.1038/s41567-024-02562-5} {\bibfield  {journal} {\bibinfo  {journal} {Nature Physics}\ }\textbf {\bibinfo {volume} {20}},\ \bibinfo {pages} {1575} (\bibinfo {year} {2024})}\BibitemShut {NoStop}%
\bibitem [{\citenamefont {Put}\ \emph {et~al.}(2026)\citenamefont {Put}, \citenamefont {Leitao}, \citenamefont {Gao}, \citenamefont {Spaegele}, \citenamefont {Makarova}, \citenamefont {Hughes~Wyatt}, \citenamefont {Maccabe}, \citenamefont {Mammen}, \citenamefont {Machielse}, \citenamefont {Zhou}, \citenamefont {Pustelny}, \citenamefont {Jayich}, \citenamefont {Capasso}, \citenamefont {Martin}, \citenamefont {Park},\ and\ \citenamefont {Lukin}}]{put2025}%
  \BibitemOpen
  \bibfield  {author} {\bibinfo {author} {\bibfnamefont {P.}~\bibnamefont {Put}}, \bibinfo {author} {\bibfnamefont {N.~T.}\ \bibnamefont {Leitao}}, \bibinfo {author} {\bibfnamefont {H.}~\bibnamefont {Gao}}, \bibinfo {author} {\bibfnamefont {C.}~\bibnamefont {Spaegele}}, \bibinfo {author} {\bibfnamefont {O.}~\bibnamefont {Makarova}}, \bibinfo {author} {\bibfnamefont {L.~B.}\ \bibnamefont {Hughes~Wyatt}}, \bibinfo {author} {\bibfnamefont {A.~C.}\ \bibnamefont {Maccabe}}, \bibinfo {author} {\bibfnamefont {M.}~\bibnamefont {Mammen}}, \bibinfo {author} {\bibfnamefont {B.}~\bibnamefont {Machielse}}, \bibinfo {author} {\bibfnamefont {H.}~\bibnamefont {Zhou}}, \bibinfo {author} {\bibfnamefont {S.}~\bibnamefont {Pustelny}}, \bibinfo {author} {\bibfnamefont {A.~C.~B.}\ \bibnamefont {Jayich}}, \bibinfo {author} {\bibfnamefont {F.}~\bibnamefont {Capasso}}, \bibinfo {author} {\bibfnamefont {L.~S.}\ \bibnamefont {Martin}}, \bibinfo {author} {\bibfnamefont {H.}~\bibnamefont {Park}},\ and\ \bibinfo {author} {\bibfnamefont
  {M.~D.}\ \bibnamefont {Lukin}},\ }\bibfield  {title} {\bibinfo {title} {Collective many-body dynamics in a solid-state quantum sensor controlled through nanoscale magnetic gradients},\ }\href {https://doi.org/10.1103/hyrk-1ftz} {\bibfield  {journal} {\bibinfo  {journal} {Phys. Rev. X}\ }\textbf {\bibinfo {volume} {16}},\ \bibinfo {pages} {041043} (\bibinfo {year} {2026})}\BibitemShut {NoStop}%
\bibitem [{\citenamefont {Gao}\ \emph {et~al.}(2025)\citenamefont {Gao}, \citenamefont {Martin}, \citenamefont {Hughes}, \citenamefont {Leitao}, \citenamefont {Put}, \citenamefont {Zhou}, \citenamefont {Koyluoglu}, \citenamefont {Meynell}, \citenamefont {Jayich}, \citenamefont {Park},\ and\ \citenamefont {Lukin}}]{Gao2025}%
  \BibitemOpen
  \bibfield  {author} {\bibinfo {author} {\bibfnamefont {H.}~\bibnamefont {Gao}}, \bibinfo {author} {\bibfnamefont {L.~S.}\ \bibnamefont {Martin}}, \bibinfo {author} {\bibfnamefont {L.~B.}\ \bibnamefont {Hughes}}, \bibinfo {author} {\bibfnamefont {N.~T.}\ \bibnamefont {Leitao}}, \bibinfo {author} {\bibfnamefont {P.}~\bibnamefont {Put}}, \bibinfo {author} {\bibfnamefont {H.}~\bibnamefont {Zhou}}, \bibinfo {author} {\bibfnamefont {N.~U.}\ \bibnamefont {Koyluoglu}}, \bibinfo {author} {\bibfnamefont {S.~A.}\ \bibnamefont {Meynell}}, \bibinfo {author} {\bibfnamefont {A.~C.~B.}\ \bibnamefont {Jayich}}, \bibinfo {author} {\bibfnamefont {H.}~\bibnamefont {Park}},\ and\ \bibinfo {author} {\bibfnamefont {M.~D.}\ \bibnamefont {Lukin}},\ }\bibfield  {title} {\bibinfo {title} {Signal amplification in a solid-state sensor through asymmetric many-body echo},\ }\href {https://doi.org/10.1038/s41586-025-09452-7} {\bibfield  {journal} {\bibinfo  {journal} {Nature}\ }\textbf {\bibinfo {volume} {646}},\ \bibinfo {pages} {68}
  (\bibinfo {year} {2025})}\BibitemShut {NoStop}%
\bibitem [{\citenamefont {Zu}\ \emph {et~al.}(2021)\citenamefont {Zu}, \citenamefont {Machado}, \citenamefont {Ye}, \citenamefont {Choi}, \citenamefont {Kobrin}, \citenamefont {Mittiga}, \citenamefont {Hsieh}, \citenamefont {Bhattacharyya}, \citenamefont {Markham}, \citenamefont {Twitchen}, \citenamefont {Jarmola}, \citenamefont {Budker}, \citenamefont {Laumann}, \citenamefont {Moore},\ and\ \citenamefont {Yao}}]{Zu2021}%
  \BibitemOpen
  \bibfield  {author} {\bibinfo {author} {\bibfnamefont {C.}~\bibnamefont {Zu}}, \bibinfo {author} {\bibfnamefont {F.}~\bibnamefont {Machado}}, \bibinfo {author} {\bibfnamefont {B.}~\bibnamefont {Ye}}, \bibinfo {author} {\bibfnamefont {S.}~\bibnamefont {Choi}}, \bibinfo {author} {\bibfnamefont {B.}~\bibnamefont {Kobrin}}, \bibinfo {author} {\bibfnamefont {T.}~\bibnamefont {Mittiga}}, \bibinfo {author} {\bibfnamefont {S.}~\bibnamefont {Hsieh}}, \bibinfo {author} {\bibfnamefont {P.}~\bibnamefont {Bhattacharyya}}, \bibinfo {author} {\bibfnamefont {M.}~\bibnamefont {Markham}}, \bibinfo {author} {\bibfnamefont {D.}~\bibnamefont {Twitchen}}, \bibinfo {author} {\bibfnamefont {A.}~\bibnamefont {Jarmola}}, \bibinfo {author} {\bibfnamefont {D.}~\bibnamefont {Budker}}, \bibinfo {author} {\bibfnamefont {C.~R.}\ \bibnamefont {Laumann}}, \bibinfo {author} {\bibfnamefont {J.~E.}\ \bibnamefont {Moore}},\ and\ \bibinfo {author} {\bibfnamefont {N.~Y.}\ \bibnamefont {Yao}},\ }\bibfield  {title} {\bibinfo {title} {Emergent
  hydrodynamics in a strongly interacting dipolar spin ensemble},\ }\href {https://doi.org/10.1038/s41586-021-03763-1} {\bibfield  {journal} {\bibinfo  {journal} {Nature}\ }\textbf {\bibinfo {volume} {597}},\ \bibinfo {pages} {45} (\bibinfo {year} {2021})}\BibitemShut {NoStop}%
\bibitem [{\citenamefont {Choi}\ \emph {et~al.}(2017)\citenamefont {Choi}, \citenamefont {Choi}, \citenamefont {Landig}, \citenamefont {Kucsko}, \citenamefont {Zhou}, \citenamefont {Isoya}, \citenamefont {Jelezko}, \citenamefont {Onoda}, \citenamefont {Sumiya}, \citenamefont {Khemani} \emph {et~al.}}]{choi2017}%
  \BibitemOpen
  \bibfield  {author} {\bibinfo {author} {\bibfnamefont {S.}~\bibnamefont {Choi}}, \bibinfo {author} {\bibfnamefont {J.}~\bibnamefont {Choi}}, \bibinfo {author} {\bibfnamefont {R.}~\bibnamefont {Landig}}, \bibinfo {author} {\bibfnamefont {G.}~\bibnamefont {Kucsko}}, \bibinfo {author} {\bibfnamefont {H.}~\bibnamefont {Zhou}}, \bibinfo {author} {\bibfnamefont {J.}~\bibnamefont {Isoya}}, \bibinfo {author} {\bibfnamefont {F.}~\bibnamefont {Jelezko}}, \bibinfo {author} {\bibfnamefont {S.}~\bibnamefont {Onoda}}, \bibinfo {author} {\bibfnamefont {H.}~\bibnamefont {Sumiya}}, \bibinfo {author} {\bibfnamefont {V.}~\bibnamefont {Khemani}}, \emph {et~al.},\ }\bibfield  {title} {\bibinfo {title} {Observation of discrete time-crystalline order in a disordered dipolar many-body system},\ }\href {https://www.nature.com/articles/nature21426} {\bibfield  {journal} {\bibinfo  {journal} {Nature}\ }\textbf {\bibinfo {volume} {543}},\ \bibinfo {pages} {221} (\bibinfo {year} {2017})}\BibitemShut {NoStop}%
\bibitem [{\citenamefont {Braemer}\ \emph {et~al.}(2022)\citenamefont {Braemer}, \citenamefont {Franz}, \citenamefont {Weidem\"uller},\ and\ \citenamefont {G\"arttner}}]{Braemer2022}%
  \BibitemOpen
  \bibfield  {author} {\bibinfo {author} {\bibfnamefont {A.}~\bibnamefont {Braemer}}, \bibinfo {author} {\bibfnamefont {T.}~\bibnamefont {Franz}}, \bibinfo {author} {\bibfnamefont {M.}~\bibnamefont {Weidem\"uller}},\ and\ \bibinfo {author} {\bibfnamefont {M.}~\bibnamefont {G\"arttner}},\ }\bibfield  {title} {\bibinfo {title} {Pair localization in dipolar systems with tunable positional disorder},\ }\href {https://doi.org/10.1103/PhysRevB.106.134212} {\bibfield  {journal} {\bibinfo  {journal} {Phys. Rev. B}\ }\textbf {\bibinfo {volume} {106}},\ \bibinfo {pages} {134212} (\bibinfo {year} {2022})}\BibitemShut {NoStop}%
\bibitem [{\citenamefont {Kucsko}\ \emph {et~al.}(2018)\citenamefont {Kucsko}, \citenamefont {Choi}, \citenamefont {Choi}, \citenamefont {Maurer}, \citenamefont {Zhou}, \citenamefont {Landig}, \citenamefont {Sumiya}, \citenamefont {Onoda}, \citenamefont {Isoya}, \citenamefont {Jelezko}, \citenamefont {Demler}, \citenamefont {Yao},\ and\ \citenamefont {Lukin}}]{Kucsko2018}%
  \BibitemOpen
  \bibfield  {author} {\bibinfo {author} {\bibfnamefont {G.}~\bibnamefont {Kucsko}}, \bibinfo {author} {\bibfnamefont {S.}~\bibnamefont {Choi}}, \bibinfo {author} {\bibfnamefont {J.}~\bibnamefont {Choi}}, \bibinfo {author} {\bibfnamefont {P.~C.}\ \bibnamefont {Maurer}}, \bibinfo {author} {\bibfnamefont {H.}~\bibnamefont {Zhou}}, \bibinfo {author} {\bibfnamefont {R.}~\bibnamefont {Landig}}, \bibinfo {author} {\bibfnamefont {H.}~\bibnamefont {Sumiya}}, \bibinfo {author} {\bibfnamefont {S.}~\bibnamefont {Onoda}}, \bibinfo {author} {\bibfnamefont {J.}~\bibnamefont {Isoya}}, \bibinfo {author} {\bibfnamefont {F.}~\bibnamefont {Jelezko}}, \bibinfo {author} {\bibfnamefont {E.}~\bibnamefont {Demler}}, \bibinfo {author} {\bibfnamefont {N.~Y.}\ \bibnamefont {Yao}},\ and\ \bibinfo {author} {\bibfnamefont {M.~D.}\ \bibnamefont {Lukin}},\ }\bibfield  {title} {\bibinfo {title} {Critical thermalization of a disordered dipolar spin system in diamond},\ }\href {https://doi.org/10.1103/PhysRevLett.121.023601} {\bibfield
  {journal} {\bibinfo  {journal} {Phys. Rev. Lett.}\ }\textbf {\bibinfo {volume} {121}},\ \bibinfo {pages} {023601} (\bibinfo {year} {2018})}\BibitemShut {NoStop}%
\bibitem [{\citenamefont {Doherty}\ \emph {et~al.}(2013)\citenamefont {Doherty}, \citenamefont {Manson}, \citenamefont {Delaney}, \citenamefont {Jelezko}, \citenamefont {Wrachtrup},\ and\ \citenamefont {Hollenberg}}]{doherty2013}%
  \BibitemOpen
  \bibfield  {author} {\bibinfo {author} {\bibfnamefont {M.~W.}\ \bibnamefont {Doherty}}, \bibinfo {author} {\bibfnamefont {N.~B.}\ \bibnamefont {Manson}}, \bibinfo {author} {\bibfnamefont {P.}~\bibnamefont {Delaney}}, \bibinfo {author} {\bibfnamefont {F.}~\bibnamefont {Jelezko}}, \bibinfo {author} {\bibfnamefont {J.}~\bibnamefont {Wrachtrup}},\ and\ \bibinfo {author} {\bibfnamefont {L.~C.}\ \bibnamefont {Hollenberg}},\ }\bibfield  {title} {\bibinfo {title} {The nitrogen-vacancy colour centre in diamond},\ }\href {https://www.sciencedirect.com/science/article/pii/S0370157313000562} {\bibfield  {journal} {\bibinfo  {journal} {Physics Reports}\ }\textbf {\bibinfo {volume} {528}},\ \bibinfo {pages} {1} (\bibinfo {year} {2013})}\BibitemShut {NoStop}%
\bibitem [{\citenamefont {Aharonovich}\ \emph {et~al.}(2016)\citenamefont {Aharonovich}, \citenamefont {Englund},\ and\ \citenamefont {Toth}}]{Aharonovich2016}%
  \BibitemOpen
  \bibfield  {author} {\bibinfo {author} {\bibfnamefont {I.}~\bibnamefont {Aharonovich}}, \bibinfo {author} {\bibfnamefont {D.}~\bibnamefont {Englund}},\ and\ \bibinfo {author} {\bibfnamefont {M.}~\bibnamefont {Toth}},\ }\bibfield  {title} {\bibinfo {title} {Solid-state single-photon emitters},\ }\href {https://doi.org/10.1038/nphoton.2016.186} {\bibfield  {journal} {\bibinfo  {journal} {Nature Photonics}\ }\textbf {\bibinfo {volume} {10}},\ \bibinfo {pages} {631} (\bibinfo {year} {2016})}\BibitemShut {NoStop}%
\bibitem [{\citenamefont {Atat{\"u}re}\ \emph {et~al.}(2018)\citenamefont {Atat{\"u}re}, \citenamefont {Englund}, \citenamefont {Vamivakas}, \citenamefont {Lee},\ and\ \citenamefont {Wrachtrup}}]{atature2018}%
  \BibitemOpen
  \bibfield  {author} {\bibinfo {author} {\bibfnamefont {M.}~\bibnamefont {Atat{\"u}re}}, \bibinfo {author} {\bibfnamefont {D.}~\bibnamefont {Englund}}, \bibinfo {author} {\bibfnamefont {N.}~\bibnamefont {Vamivakas}}, \bibinfo {author} {\bibfnamefont {S.-Y.}\ \bibnamefont {Lee}},\ and\ \bibinfo {author} {\bibfnamefont {J.}~\bibnamefont {Wrachtrup}},\ }\bibfield  {title} {\bibinfo {title} {Material platforms for spin-based photonic quantum technologies},\ }\href {https://www.nature.com/articles/s41578-018-0008-9} {\bibfield  {journal} {\bibinfo  {journal} {Nature Reviews Materials}\ }\textbf {\bibinfo {volume} {3}},\ \bibinfo {pages} {38} (\bibinfo {year} {2018})}\BibitemShut {NoStop}%
\bibitem [{\citenamefont {Davis}\ \emph {et~al.}(2023)\citenamefont {Davis}, \citenamefont {Ye}, \citenamefont {Machado}, \citenamefont {Meynell}, \citenamefont {Wu}, \citenamefont {Mittiga}, \citenamefont {Schenken}, \citenamefont {Joos}, \citenamefont {Kobrin}, \citenamefont {Lyu} \emph {et~al.}}]{davis2023}%
  \BibitemOpen
  \bibfield  {author} {\bibinfo {author} {\bibfnamefont {E.~J.}\ \bibnamefont {Davis}}, \bibinfo {author} {\bibfnamefont {B.}~\bibnamefont {Ye}}, \bibinfo {author} {\bibfnamefont {F.}~\bibnamefont {Machado}}, \bibinfo {author} {\bibfnamefont {S.~A.}\ \bibnamefont {Meynell}}, \bibinfo {author} {\bibfnamefont {W.}~\bibnamefont {Wu}}, \bibinfo {author} {\bibfnamefont {T.}~\bibnamefont {Mittiga}}, \bibinfo {author} {\bibfnamefont {W.}~\bibnamefont {Schenken}}, \bibinfo {author} {\bibfnamefont {M.}~\bibnamefont {Joos}}, \bibinfo {author} {\bibfnamefont {B.}~\bibnamefont {Kobrin}}, \bibinfo {author} {\bibfnamefont {Y.}~\bibnamefont {Lyu}}, \emph {et~al.},\ }\bibfield  {title} {\bibinfo {title} {Probing many-body dynamics in a two-dimensional dipolar spin ensemble},\ }\href {https://www.nature.com/articles/s41567-023-01944-5} {\bibfield  {journal} {\bibinfo  {journal} {Nature physics}\ }\textbf {\bibinfo {volume} {19}},\ \bibinfo {pages} {836} (\bibinfo {year} {2023})}\BibitemShut {NoStop}%
\bibitem [{\citenamefont {Eichhorn}\ \emph {et~al.}(2019)\citenamefont {Eichhorn}, \citenamefont {McLellan},\ and\ \citenamefont {Bleszynski~Jayich}}]{Eichhorn2019}%
  \BibitemOpen
  \bibfield  {author} {\bibinfo {author} {\bibfnamefont {T.~R.}\ \bibnamefont {Eichhorn}}, \bibinfo {author} {\bibfnamefont {C.~A.}\ \bibnamefont {McLellan}},\ and\ \bibinfo {author} {\bibfnamefont {A.~C.}\ \bibnamefont {Bleszynski~Jayich}},\ }\bibfield  {title} {\bibinfo {title} {Optimizing the formation of depth-confined nitrogen vacancy center spin ensembles in diamond for quantum sensing},\ }\href {https://doi.org/10.1103/PhysRevMaterials.3.113802} {\bibfield  {journal} {\bibinfo  {journal} {Phys. Rev. Mater.}\ }\textbf {\bibinfo {volume} {3}},\ \bibinfo {pages} {113802} (\bibinfo {year} {2019})}\BibitemShut {NoStop}%
\bibitem [{\citenamefont {Lobaev}\ \emph {et~al.}(2021)\citenamefont {Lobaev}, \citenamefont {Gorbachev}, \citenamefont {Radishev}, \citenamefont {Vikharev}, \citenamefont {Bogdanov}, \citenamefont {Isaev},\ and\ \citenamefont {Drozdov}}]{Lobaev2021}%
  \BibitemOpen
  \bibfield  {author} {\bibinfo {author} {\bibfnamefont {M.~A.}\ \bibnamefont {Lobaev}}, \bibinfo {author} {\bibfnamefont {A.~M.}\ \bibnamefont {Gorbachev}}, \bibinfo {author} {\bibfnamefont {D.~B.}\ \bibnamefont {Radishev}}, \bibinfo {author} {\bibfnamefont {A.~L.}\ \bibnamefont {Vikharev}}, \bibinfo {author} {\bibfnamefont {S.~A.}\ \bibnamefont {Bogdanov}}, \bibinfo {author} {\bibfnamefont {V.~A.}\ \bibnamefont {Isaev}},\ and\ \bibinfo {author} {\bibfnamefont {M.~N.}\ \bibnamefont {Drozdov}},\ }\bibfield  {title} {\bibinfo {title} {Investigation of silicon-vacancy center formation during the cvd diamond growth of thin and delta doped layers},\ }\href {https://doi.org/10.1039/d1tc01538a} {\bibfield  {journal} {\bibinfo  {journal} {Journal of Materials Chemistry C}\ }\textbf {\bibinfo {volume} {9}},\ \bibinfo {pages} {9229} (\bibinfo {year} {2021})}\BibitemShut {NoStop}%
\bibitem [{\citenamefont {Fang}\ \emph {et~al.}(2024)\citenamefont {Fang}, \citenamefont {Wang}, \citenamefont {Marie},\ and\ \citenamefont {Sun}}]{Fang2024}%
  \BibitemOpen
  \bibfield  {author} {\bibinfo {author} {\bibfnamefont {H.-H.}\ \bibnamefont {Fang}}, \bibinfo {author} {\bibfnamefont {X.-J.}\ \bibnamefont {Wang}}, \bibinfo {author} {\bibfnamefont {X.}~\bibnamefont {Marie}},\ and\ \bibinfo {author} {\bibfnamefont {H.-B.}\ \bibnamefont {Sun}},\ }\bibfield  {title} {\bibinfo {title} {Quantum sensing with optically accessible spin defects in van der waals layered materials},\ }\href {https://doi.org/10.1038/s41377-024-01630-y} {\bibfield  {journal} {\bibinfo  {journal} {Light: Science {\&} Applications}\ }\textbf {\bibinfo {volume} {13}},\ \bibinfo {pages} {303} (\bibinfo {year} {2024})}\BibitemShut {NoStop}%
\bibitem [{\citenamefont {Vaidya}\ \emph {et~al.}(2023)\citenamefont {Vaidya}, \citenamefont {Gao}, \citenamefont {Dikshit}, \citenamefont {Aharonovich},\ and\ \citenamefont {Li}}]{Vaidya31122023}%
  \BibitemOpen
  \bibfield  {author} {\bibinfo {author} {\bibfnamefont {S.}~\bibnamefont {Vaidya}}, \bibinfo {author} {\bibfnamefont {X.}~\bibnamefont {Gao}}, \bibinfo {author} {\bibfnamefont {S.}~\bibnamefont {Dikshit}}, \bibinfo {author} {\bibfnamefont {I.}~\bibnamefont {Aharonovich}},\ and\ \bibinfo {author} {\bibfnamefont {T.}~\bibnamefont {Li}},\ }\bibfield  {title} {\bibinfo {title} {Quantum sensing and imaging with spin defects in hexagonal boron nitride},\ }\href {https://www.tandfonline.com/doi/full/10.1080/23746149.2023.2206049} {\bibfield  {journal} {\bibinfo  {journal} {Advances in Physics: X}\ }\textbf {\bibinfo {volume} {8}},\ \bibinfo {pages} {2206049} (\bibinfo {year} {2023})}\BibitemShut {NoStop}%
\bibitem [{\citenamefont {Tetienne}(2021)}]{tetienne2021}%
  \BibitemOpen
  \bibfield  {author} {\bibinfo {author} {\bibfnamefont {J.-P.}\ \bibnamefont {Tetienne}},\ }\bibfield  {title} {\bibinfo {title} {Quantum sensors go flat},\ }\href {https://www.nature.com/articles/s41567-021-01338-5} {\bibfield  {journal} {\bibinfo  {journal} {Nature Physics}\ }\textbf {\bibinfo {volume} {17}},\ \bibinfo {pages} {1074} (\bibinfo {year} {2021})}\BibitemShut {NoStop}%
\bibitem [{\citenamefont {Martin}\ \emph {et~al.}(2023)\citenamefont {Martin}, \citenamefont {Zhou}, \citenamefont {Leitao}, \citenamefont {Maskara}, \citenamefont {Makarova}, \citenamefont {Gao}, \citenamefont {Zhu}, \citenamefont {Park}, \citenamefont {Tyler}, \citenamefont {Park}, \citenamefont {Choi},\ and\ \citenamefont {Lukin}}]{Martin2023}%
  \BibitemOpen
  \bibfield  {author} {\bibinfo {author} {\bibfnamefont {L.~S.}\ \bibnamefont {Martin}}, \bibinfo {author} {\bibfnamefont {H.}~\bibnamefont {Zhou}}, \bibinfo {author} {\bibfnamefont {N.~T.}\ \bibnamefont {Leitao}}, \bibinfo {author} {\bibfnamefont {N.}~\bibnamefont {Maskara}}, \bibinfo {author} {\bibfnamefont {O.}~\bibnamefont {Makarova}}, \bibinfo {author} {\bibfnamefont {H.}~\bibnamefont {Gao}}, \bibinfo {author} {\bibfnamefont {Q.-Z.}\ \bibnamefont {Zhu}}, \bibinfo {author} {\bibfnamefont {M.}~\bibnamefont {Park}}, \bibinfo {author} {\bibfnamefont {M.}~\bibnamefont {Tyler}}, \bibinfo {author} {\bibfnamefont {H.}~\bibnamefont {Park}}, \bibinfo {author} {\bibfnamefont {S.}~\bibnamefont {Choi}},\ and\ \bibinfo {author} {\bibfnamefont {M.~D.}\ \bibnamefont {Lukin}},\ }\bibfield  {title} {\bibinfo {title} {Controlling local thermalization dynamics in a floquet-engineered dipolar ensemble},\ }\href {https://doi.org/10.1103/PhysRevLett.130.210403} {\bibfield  {journal} {\bibinfo  {journal} {Phys. Rev. Lett.}\
  }\textbf {\bibinfo {volume} {130}},\ \bibinfo {pages} {210403} (\bibinfo {year} {2023})}\BibitemShut {NoStop}%
\bibitem [{\citenamefont {Peng}\ \emph {et~al.}(2023)\citenamefont {Peng}, \citenamefont {Ye}, \citenamefont {Yao},\ and\ \citenamefont {Cappellaro}}]{Peng2023}%
  \BibitemOpen
  \bibfield  {author} {\bibinfo {author} {\bibfnamefont {P.}~\bibnamefont {Peng}}, \bibinfo {author} {\bibfnamefont {B.}~\bibnamefont {Ye}}, \bibinfo {author} {\bibfnamefont {N.~Y.}\ \bibnamefont {Yao}},\ and\ \bibinfo {author} {\bibfnamefont {P.}~\bibnamefont {Cappellaro}},\ }\bibfield  {title} {\bibinfo {title} {Exploiting disorder to probe spin and energy hydrodynamics},\ }\href {https://doi.org/10.1038/s41567-023-02024-4} {\bibfield  {journal} {\bibinfo  {journal} {Nature Physics}\ }\textbf {\bibinfo {volume} {19}},\ \bibinfo {pages} {1027} (\bibinfo {year} {2023})}\BibitemShut {NoStop}%
\bibitem [{\citenamefont {Rosenbaum}\ \emph {et~al.}(1991)\citenamefont {Rosenbaum}, \citenamefont {Wu}, \citenamefont {Ellman}, \citenamefont {Yang}, \citenamefont {Aeppli},\ and\ \citenamefont {Reich}}]{rosenbaum1991dipolar}%
  \BibitemOpen
  \bibfield  {author} {\bibinfo {author} {\bibfnamefont {T.~F.}\ \bibnamefont {Rosenbaum}}, \bibinfo {author} {\bibfnamefont {W.}~\bibnamefont {Wu}}, \bibinfo {author} {\bibfnamefont {B.}~\bibnamefont {Ellman}}, \bibinfo {author} {\bibfnamefont {J.}~\bibnamefont {Yang}}, \bibinfo {author} {\bibfnamefont {G.}~\bibnamefont {Aeppli}},\ and\ \bibinfo {author} {\bibfnamefont {D.~H.}\ \bibnamefont {Reich}},\ }\bibfield  {title} {\bibinfo {title} {Dipolar ferromagnets and glasses},\ }\href {https://pubs.aip.org/aip/jap/article-abstract/70/10/5946/500657/Dipolar-ferromagnets-and-glasses-invited?redirectedFrom=fulltext} {\bibfield  {journal} {\bibinfo  {journal} {Journal of applied physics}\ }\textbf {\bibinfo {volume} {70}},\ \bibinfo {pages} {5946} (\bibinfo {year} {1991})}\BibitemShut {NoStop}%
\bibitem [{\citenamefont {Reich}\ \emph {et~al.}(1990)\citenamefont {Reich}, \citenamefont {Ellman}, \citenamefont {Yang}, \citenamefont {Rosenbaum}, \citenamefont {Aeppli},\ and\ \citenamefont {Belanger}}]{reich1990dipolar}%
  \BibitemOpen
  \bibfield  {author} {\bibinfo {author} {\bibfnamefont {D.~H.}\ \bibnamefont {Reich}}, \bibinfo {author} {\bibfnamefont {B.}~\bibnamefont {Ellman}}, \bibinfo {author} {\bibfnamefont {J.}~\bibnamefont {Yang}}, \bibinfo {author} {\bibfnamefont {T.~F.}\ \bibnamefont {Rosenbaum}}, \bibinfo {author} {\bibfnamefont {G.}~\bibnamefont {Aeppli}},\ and\ \bibinfo {author} {\bibfnamefont {D.~P.}\ \bibnamefont {Belanger}},\ }\bibfield  {title} {\bibinfo {title} {Dipolar magnets and glasses: Neutron-scattering, dynamical, and calorimetric studies of randomly distributed ising spins},\ }\href {https://journals.aps.org/prb/abstract/10.1103/PhysRevB.42.4631} {\bibfield  {journal} {\bibinfo  {journal} {Physical Review B}\ }\textbf {\bibinfo {volume} {42}},\ \bibinfo {pages} {4631} (\bibinfo {year} {1990})}\BibitemShut {NoStop}%
\bibitem [{\citenamefont {Alonso}(2015)}]{alonso2015low}%
  \BibitemOpen
  \bibfield  {author} {\bibinfo {author} {\bibfnamefont {J.~J.}\ \bibnamefont {Alonso}},\ }\bibfield  {title} {\bibinfo {title} {Low-temperature spin-glass behavior in a diluted dipolar ising system},\ }\href {link.aps.org/doi/10.1103/PhysRevB.91.094406} {\bibfield  {journal} {\bibinfo  {journal} {Physical Review B}\ }\textbf {\bibinfo {volume} {91}},\ \bibinfo {pages} {094406} (\bibinfo {year} {2015})}\BibitemShut {NoStop}%
\bibitem [{\citenamefont {McLellan}\ \emph {et~al.}(2016)\citenamefont {McLellan}, \citenamefont {Myers}, \citenamefont {Kraemer}, \citenamefont {Ohno}, \citenamefont {Awschalom},\ and\ \citenamefont {Bleszynski~Jayich}}]{McLellan2016}%
  \BibitemOpen
  \bibfield  {author} {\bibinfo {author} {\bibfnamefont {C.~A.}\ \bibnamefont {McLellan}}, \bibinfo {author} {\bibfnamefont {B.~A.}\ \bibnamefont {Myers}}, \bibinfo {author} {\bibfnamefont {S.}~\bibnamefont {Kraemer}}, \bibinfo {author} {\bibfnamefont {K.}~\bibnamefont {Ohno}}, \bibinfo {author} {\bibfnamefont {D.~D.}\ \bibnamefont {Awschalom}},\ and\ \bibinfo {author} {\bibfnamefont {A.~C.}\ \bibnamefont {Bleszynski~Jayich}},\ }\bibfield  {title} {\bibinfo {title} {Patterned formation of highly coherent nitrogen-vacancy centers using a focused electron irradiation technique},\ }\href {https://pubs.acs.org/nalefd/article-abstract/16/4/2450/1408085/Patterned-Formation-of-Highly-Coherent-Nitrogen?redirectedFrom=fulltext} {\bibfield  {journal} {\bibinfo  {journal} {Nano Letters}\ }\textbf {\bibinfo {volume} {16}},\ \bibinfo {pages} {2450} (\bibinfo {year} {2016})}\BibitemShut {NoStop}%
\bibitem [{\citenamefont {Ohno}\ \emph {et~al.}(2012)\citenamefont {Ohno}, \citenamefont {Joseph~Heremans}, \citenamefont {Bassett}, \citenamefont {Myers}, \citenamefont {Toyli}, \citenamefont {Bleszynski~Jayich}, \citenamefont {Palmstrøm},\ and\ \citenamefont {Awschalom}}]{Ohno2012}%
  \BibitemOpen
  \bibfield  {author} {\bibinfo {author} {\bibfnamefont {K.}~\bibnamefont {Ohno}}, \bibinfo {author} {\bibfnamefont {F.}~\bibnamefont {Joseph~Heremans}}, \bibinfo {author} {\bibfnamefont {L.~C.}\ \bibnamefont {Bassett}}, \bibinfo {author} {\bibfnamefont {B.~A.}\ \bibnamefont {Myers}}, \bibinfo {author} {\bibfnamefont {D.~M.}\ \bibnamefont {Toyli}}, \bibinfo {author} {\bibfnamefont {A.~C.}\ \bibnamefont {Bleszynski~Jayich}}, \bibinfo {author} {\bibfnamefont {C.~J.}\ \bibnamefont {Palmstrøm}},\ and\ \bibinfo {author} {\bibfnamefont {D.~D.}\ \bibnamefont {Awschalom}},\ }\bibfield  {title} {\bibinfo {title} {Engineering shallow spins in diamond with nitrogen delta-doping},\ }\href {https://pubs.aip.org/aip/apl/article-abstract/101/8/082413/112025/Engineering-shallow-spins-in-diamond-with-nitrogen?redirectedFrom=fulltext} {\bibfield  {journal} {\bibinfo  {journal} {Applied Physics Letters}\ }\textbf {\bibinfo {volume} {101}},\ \bibinfo {pages} {082413} (\bibinfo {year} {2012})}\BibitemShut {NoStop}%
\bibitem [{\citenamefont {Ofori-Okai}\ \emph {et~al.}(2012)\citenamefont {Ofori-Okai}, \citenamefont {Pezzagna}, \citenamefont {Chang}, \citenamefont {Loretz}, \citenamefont {Schirhagl}, \citenamefont {Tao}, \citenamefont {Moores}, \citenamefont {Groot-Berning}, \citenamefont {Meijer},\ and\ \citenamefont {Degen}}]{Ofori-Okai2012}%
  \BibitemOpen
  \bibfield  {author} {\bibinfo {author} {\bibfnamefont {B.~K.}\ \bibnamefont {Ofori-Okai}}, \bibinfo {author} {\bibfnamefont {S.}~\bibnamefont {Pezzagna}}, \bibinfo {author} {\bibfnamefont {K.}~\bibnamefont {Chang}}, \bibinfo {author} {\bibfnamefont {M.}~\bibnamefont {Loretz}}, \bibinfo {author} {\bibfnamefont {R.}~\bibnamefont {Schirhagl}}, \bibinfo {author} {\bibfnamefont {Y.}~\bibnamefont {Tao}}, \bibinfo {author} {\bibfnamefont {B.~A.}\ \bibnamefont {Moores}}, \bibinfo {author} {\bibfnamefont {K.}~\bibnamefont {Groot-Berning}}, \bibinfo {author} {\bibfnamefont {J.}~\bibnamefont {Meijer}},\ and\ \bibinfo {author} {\bibfnamefont {C.~L.}\ \bibnamefont {Degen}},\ }\bibfield  {title} {\bibinfo {title} {Spin properties of very shallow nitrogen vacancy defects in diamond},\ }\href {https://doi.org/10.1103/PhysRevB.86.081406} {\bibfield  {journal} {\bibinfo  {journal} {Phys. Rev. B}\ }\textbf {\bibinfo {volume} {86}},\ \bibinfo {pages} {081406(R)} (\bibinfo {year} {2012})}\BibitemShut {NoStop}%
\bibitem [{\citenamefont {Santori}\ \emph {et~al.}(2009)\citenamefont {Santori}, \citenamefont {Barclay}, \citenamefont {Fu},\ and\ \citenamefont {Beausoleil}}]{Santori2009}%
  \BibitemOpen
  \bibfield  {author} {\bibinfo {author} {\bibfnamefont {C.}~\bibnamefont {Santori}}, \bibinfo {author} {\bibfnamefont {P.~E.}\ \bibnamefont {Barclay}}, \bibinfo {author} {\bibfnamefont {K.-M.~C.}\ \bibnamefont {Fu}},\ and\ \bibinfo {author} {\bibfnamefont {R.~G.}\ \bibnamefont {Beausoleil}},\ }\bibfield  {title} {\bibinfo {title} {Vertical distribution of nitrogen-vacancy centers in diamond formed by ion implantation and annealing},\ }\href {https://doi.org/10.1103/PhysRevB.79.125313} {\bibfield  {journal} {\bibinfo  {journal} {Phys. Rev. B}\ }\textbf {\bibinfo {volume} {79}},\ \bibinfo {pages} {125313} (\bibinfo {year} {2009})}\BibitemShut {NoStop}%
\bibitem [{\citenamefont {Myers}\ \emph {et~al.}(2017)\citenamefont {Myers}, \citenamefont {Ariyaratne},\ and\ \citenamefont {Jayich}}]{Myers2017}%
  \BibitemOpen
  \bibfield  {author} {\bibinfo {author} {\bibfnamefont {B.~A.}\ \bibnamefont {Myers}}, \bibinfo {author} {\bibfnamefont {A.}~\bibnamefont {Ariyaratne}},\ and\ \bibinfo {author} {\bibfnamefont {A.~C.~B.}\ \bibnamefont {Jayich}},\ }\bibfield  {title} {\bibinfo {title} {Double-quantum spin-relaxation limits to coherence of near-surface nitrogen-vacancy centers},\ }\href {https://doi.org/10.1103/PhysRevLett.118.197201} {\bibfield  {journal} {\bibinfo  {journal} {Phys. Rev. Lett.}\ }\textbf {\bibinfo {volume} {118}},\ \bibinfo {pages} {197201} (\bibinfo {year} {2017})}\BibitemShut {NoStop}%
\bibitem [{\citenamefont {Çakan}\ \emph {et~al.}(2025)\citenamefont {Çakan}, \citenamefont {Cholsuk}, \citenamefont {Gale}, \citenamefont {Kianinia}, \citenamefont {Paçal}, \citenamefont {Ateş}, \citenamefont {Aharonovich}, \citenamefont {Toth},\ and\ \citenamefont {Vogl}}]{cakan2025}%
  \BibitemOpen
  \bibfield  {author} {\bibinfo {author} {\bibfnamefont {A.}~\bibnamefont {Çakan}}, \bibinfo {author} {\bibfnamefont {C.}~\bibnamefont {Cholsuk}}, \bibinfo {author} {\bibfnamefont {A.}~\bibnamefont {Gale}}, \bibinfo {author} {\bibfnamefont {M.}~\bibnamefont {Kianinia}}, \bibinfo {author} {\bibfnamefont {S.}~\bibnamefont {Paçal}}, \bibinfo {author} {\bibfnamefont {S.}~\bibnamefont {Ateş}}, \bibinfo {author} {\bibfnamefont {I.}~\bibnamefont {Aharonovich}}, \bibinfo {author} {\bibfnamefont {M.}~\bibnamefont {Toth}},\ and\ \bibinfo {author} {\bibfnamefont {T.}~\bibnamefont {Vogl}},\ }\bibfield  {title} {\bibinfo {title} {Quantum optics applications of hexagonal boron nitride defects},\ }\href {https://advanced.onlinelibrary.wiley.com/doi/10.1002/adom.202402508} {\bibfield  {journal} {\bibinfo  {journal} {Advanced Optical Materials}\ }\textbf {\bibinfo {volume} {13}},\ \bibinfo {pages} {2402508} (\bibinfo {year} {2025})}\BibitemShut {NoStop}%
\bibitem [{\citenamefont {Aharonovich}\ \emph {et~al.}(2022)\citenamefont {Aharonovich}, \citenamefont {Tetienne},\ and\ \citenamefont {Toth}}]{Aharonovich2022}%
  \BibitemOpen
  \bibfield  {author} {\bibinfo {author} {\bibfnamefont {I.}~\bibnamefont {Aharonovich}}, \bibinfo {author} {\bibfnamefont {J.-P.}\ \bibnamefont {Tetienne}},\ and\ \bibinfo {author} {\bibfnamefont {M.}~\bibnamefont {Toth}},\ }\bibfield  {title} {\bibinfo {title} {Quantum emitters in hexagonal boron nitride},\ }\href {https://doi.org/10.1021/acs.nanolett.2c03743} {\bibfield  {journal} {\bibinfo  {journal} {Nano Letters}\ }\textbf {\bibinfo {volume} {22}},\ \bibinfo {pages} {9227} (\bibinfo {year} {2022})}\BibitemShut {NoStop}%
\bibitem [{\citenamefont {Liu}\ and\ \citenamefont {Hersam}(2019)}]{liu2019}%
  \BibitemOpen
  \bibfield  {author} {\bibinfo {author} {\bibfnamefont {X.}~\bibnamefont {Liu}}\ and\ \bibinfo {author} {\bibfnamefont {M.~C.}\ \bibnamefont {Hersam}},\ }\bibfield  {title} {\bibinfo {title} {2d materials for quantum information science},\ }\href {https://www.nature.com/articles/s41578-019-0136-x} {\bibfield  {journal} {\bibinfo  {journal} {Nature Reviews Materials}\ }\textbf {\bibinfo {volume} {4}},\ \bibinfo {pages} {669} (\bibinfo {year} {2019})}\BibitemShut {NoStop}%
\bibitem [{\citenamefont {Azzam}\ \emph {et~al.}(2021)\citenamefont {Azzam}, \citenamefont {Parto},\ and\ \citenamefont {Moody}}]{azzam2021}%
  \BibitemOpen
  \bibfield  {author} {\bibinfo {author} {\bibfnamefont {S.~I.}\ \bibnamefont {Azzam}}, \bibinfo {author} {\bibfnamefont {K.}~\bibnamefont {Parto}},\ and\ \bibinfo {author} {\bibfnamefont {G.}~\bibnamefont {Moody}},\ }\bibfield  {title} {\bibinfo {title} {Prospects and challenges of quantum emitters in 2d materials},\ }\href {https://doi.org/10.1063/5.0054116} {\bibfield  {journal} {\bibinfo  {journal} {Applied Physics Letters}\ }\textbf {\bibinfo {volume} {118}} (\bibinfo {year} {2021})}\BibitemShut {NoStop}%
\bibitem [{\citenamefont {Gottscholl}\ \emph {et~al.}(2020)\citenamefont {Gottscholl}, \citenamefont {Kianinia}, \citenamefont {Soltamov}, \citenamefont {Orlinskii}, \citenamefont {Mamin}, \citenamefont {Bradac}, \citenamefont {Kasper}, \citenamefont {Krambrock}, \citenamefont {Sperlich}, \citenamefont {Toth} \emph {et~al.}}]{gottscholl2020}%
  \BibitemOpen
  \bibfield  {author} {\bibinfo {author} {\bibfnamefont {A.}~\bibnamefont {Gottscholl}}, \bibinfo {author} {\bibfnamefont {M.}~\bibnamefont {Kianinia}}, \bibinfo {author} {\bibfnamefont {V.}~\bibnamefont {Soltamov}}, \bibinfo {author} {\bibfnamefont {S.}~\bibnamefont {Orlinskii}}, \bibinfo {author} {\bibfnamefont {G.}~\bibnamefont {Mamin}}, \bibinfo {author} {\bibfnamefont {C.}~\bibnamefont {Bradac}}, \bibinfo {author} {\bibfnamefont {C.}~\bibnamefont {Kasper}}, \bibinfo {author} {\bibfnamefont {K.}~\bibnamefont {Krambrock}}, \bibinfo {author} {\bibfnamefont {A.}~\bibnamefont {Sperlich}}, \bibinfo {author} {\bibfnamefont {M.}~\bibnamefont {Toth}}, \emph {et~al.},\ }\bibfield  {title} {\bibinfo {title} {Initialization and read-out of intrinsic spin defects in a van der waals crystal at room temperature},\ }\href {https://www.nature.com/articles/s41563-020-0619-6} {\bibfield  {journal} {\bibinfo  {journal} {Nature materials}\ }\textbf {\bibinfo {volume} {19}},\ \bibinfo {pages} {540} (\bibinfo {year}
  {2020})}\BibitemShut {NoStop}%
\bibitem [{\citenamefont {Lee}\ \emph {et~al.}(2025)\citenamefont {Lee}, \citenamefont {Liu}, \citenamefont {Zhang}, \citenamefont {Kim}, \citenamefont {Gong}, \citenamefont {Du}, \citenamefont {Pham}, \citenamefont {Poirier}, \citenamefont {Hao}, \citenamefont {Edgar}, \citenamefont {Kim}, \citenamefont {Zu}, \citenamefont {Davis},\ and\ \citenamefont {Yao}}]{Lee2025}%
  \BibitemOpen
  \bibfield  {author} {\bibinfo {author} {\bibfnamefont {W.}~\bibnamefont {Lee}}, \bibinfo {author} {\bibfnamefont {V.~S.}\ \bibnamefont {Liu}}, \bibinfo {author} {\bibfnamefont {Z.}~\bibnamefont {Zhang}}, \bibinfo {author} {\bibfnamefont {S.}~\bibnamefont {Kim}}, \bibinfo {author} {\bibfnamefont {R.}~\bibnamefont {Gong}}, \bibinfo {author} {\bibfnamefont {X.}~\bibnamefont {Du}}, \bibinfo {author} {\bibfnamefont {K.}~\bibnamefont {Pham}}, \bibinfo {author} {\bibfnamefont {T.}~\bibnamefont {Poirier}}, \bibinfo {author} {\bibfnamefont {Z.}~\bibnamefont {Hao}}, \bibinfo {author} {\bibfnamefont {J.~H.}\ \bibnamefont {Edgar}}, \bibinfo {author} {\bibfnamefont {P.}~\bibnamefont {Kim}}, \bibinfo {author} {\bibfnamefont {C.}~\bibnamefont {Zu}}, \bibinfo {author} {\bibfnamefont {E.~J.}\ \bibnamefont {Davis}},\ and\ \bibinfo {author} {\bibfnamefont {N.~Y.}\ \bibnamefont {Yao}},\ }\bibfield  {title} {\bibinfo {title} {Intrinsic high-fidelity spin polarization of charged vacancies in hexagonal boron nitride},\ }\href
  {https://doi.org/10.1103/PhysRevLett.134.096202} {\bibfield  {journal} {\bibinfo  {journal} {Phys. Rev. Lett.}\ }\textbf {\bibinfo {volume} {134}},\ \bibinfo {pages} {096202} (\bibinfo {year} {2025})}\BibitemShut {NoStop}%
\bibitem [{\citenamefont {Stern}\ \emph {et~al.}(2024)\citenamefont {Stern}, \citenamefont {M.~Gilardoni}, \citenamefont {Gu}, \citenamefont {Eizagirre~Barker}, \citenamefont {Powell}, \citenamefont {Deng}, \citenamefont {Fraser}, \citenamefont {Follet}, \citenamefont {Li}, \citenamefont {Ramsay} \emph {et~al.}}]{stern2024}%
  \BibitemOpen
  \bibfield  {author} {\bibinfo {author} {\bibfnamefont {H.~L.}\ \bibnamefont {Stern}}, \bibinfo {author} {\bibfnamefont {C.}~\bibnamefont {M.~Gilardoni}}, \bibinfo {author} {\bibfnamefont {Q.}~\bibnamefont {Gu}}, \bibinfo {author} {\bibfnamefont {S.}~\bibnamefont {Eizagirre~Barker}}, \bibinfo {author} {\bibfnamefont {O.~F.}\ \bibnamefont {Powell}}, \bibinfo {author} {\bibfnamefont {X.}~\bibnamefont {Deng}}, \bibinfo {author} {\bibfnamefont {S.~A.}\ \bibnamefont {Fraser}}, \bibinfo {author} {\bibfnamefont {L.}~\bibnamefont {Follet}}, \bibinfo {author} {\bibfnamefont {C.}~\bibnamefont {Li}}, \bibinfo {author} {\bibfnamefont {A.~J.}\ \bibnamefont {Ramsay}}, \emph {et~al.},\ }\bibfield  {title} {\bibinfo {title} {A quantum coherent spin in hexagonal boron nitride at ambient conditions},\ }\href {https://www.nature.com/articles/s41563-024-01887-z} {\bibfield  {journal} {\bibinfo  {journal} {Nature Materials}\ ,\ \bibinfo {pages} {1}} (\bibinfo {year} {2024})}\BibitemShut {NoStop}%
\bibitem [{sup()}]{supp}%
  \BibitemOpen
  \href@noop {} {}\bibinfo {note} {See Supplemental Material at [URL] for the details of sample preparations, experimental setup and protocols, and data analysis~[\onlinecite{Lee2025,gong2023,haykal2022,liu2018,janzen2024,Li2021,gong2024,choi2020,Zhou2020,Wu2025,Avi2025,Braemer2024,Schachenmayer2015,WURTZ2018341,Carbone2025,Melendez2026,ivady2020,Durand2023,Sun2025,Patra2026,clua2023,weston2018,Udvarhelyi2023,Block2021,Mittiga2018,strand_properties_2019,Zu2021,LUCCHESE20101592,Martin2023,Peng2023,Rizzato2023}]}\BibitemShut {NoStop}%
\bibitem [{\citenamefont {Liu}\ \emph {et~al.}(2018)\citenamefont {Liu}, \citenamefont {He}, \citenamefont {Xue}, \citenamefont {Li}, \citenamefont {Liu},\ and\ \citenamefont {Edgar}}]{liu2018}%
  \BibitemOpen
  \bibfield  {author} {\bibinfo {author} {\bibfnamefont {S.}~\bibnamefont {Liu}}, \bibinfo {author} {\bibfnamefont {R.}~\bibnamefont {He}}, \bibinfo {author} {\bibfnamefont {L.}~\bibnamefont {Xue}}, \bibinfo {author} {\bibfnamefont {J.}~\bibnamefont {Li}}, \bibinfo {author} {\bibfnamefont {B.}~\bibnamefont {Liu}},\ and\ \bibinfo {author} {\bibfnamefont {J.~H.}\ \bibnamefont {Edgar}},\ }\bibfield  {title} {\bibinfo {title} {Single crystal growth of millimeter-sized monoisotopic hexagonal boron nitride},\ }\href {https://doi.org/10.1021/acs.chemmater.8b02589} {\bibfield  {journal} {\bibinfo  {journal} {Chemistry of materials}\ }\textbf {\bibinfo {volume} {30}},\ \bibinfo {pages} {6222} (\bibinfo {year} {2018})}\BibitemShut {NoStop}%
\bibitem [{\citenamefont {Janzen}\ \emph {et~al.}(2024)\citenamefont {Janzen}, \citenamefont {Schutte}, \citenamefont {Plo}, \citenamefont {Rousseau}, \citenamefont {Michel}, \citenamefont {Desrat}, \citenamefont {Valvin}, \citenamefont {Jacques}, \citenamefont {Cassabois}, \citenamefont {Gil} \emph {et~al.}}]{janzen2024}%
  \BibitemOpen
  \bibfield  {author} {\bibinfo {author} {\bibfnamefont {E.}~\bibnamefont {Janzen}}, \bibinfo {author} {\bibfnamefont {H.}~\bibnamefont {Schutte}}, \bibinfo {author} {\bibfnamefont {J.}~\bibnamefont {Plo}}, \bibinfo {author} {\bibfnamefont {A.}~\bibnamefont {Rousseau}}, \bibinfo {author} {\bibfnamefont {T.}~\bibnamefont {Michel}}, \bibinfo {author} {\bibfnamefont {W.}~\bibnamefont {Desrat}}, \bibinfo {author} {\bibfnamefont {P.}~\bibnamefont {Valvin}}, \bibinfo {author} {\bibfnamefont {V.}~\bibnamefont {Jacques}}, \bibinfo {author} {\bibfnamefont {G.}~\bibnamefont {Cassabois}}, \bibinfo {author} {\bibfnamefont {B.}~\bibnamefont {Gil}}, \emph {et~al.},\ }\bibfield  {title} {\bibinfo {title} {Boron and nitrogen isotope effects on hexagonal boron nitride properties},\ }\href {https://doi.org/10.1002/adma.202306033} {\bibfield  {journal} {\bibinfo  {journal} {Advanced Materials}\ }\textbf {\bibinfo {volume} {36}},\ \bibinfo {pages} {2306033} (\bibinfo {year} {2024})}\BibitemShut {NoStop}%
\bibitem [{\citenamefont {Li}\ \emph {et~al.}(2021)\citenamefont {Li}, \citenamefont {Glaser}, \citenamefont {Elias}, \citenamefont {Ye}, \citenamefont {Evans}, \citenamefont {Xue}, \citenamefont {Liu}, \citenamefont {Cassabois}, \citenamefont {Gil}, \citenamefont {Valvin}, \citenamefont {Pelini}, \citenamefont {Yeats}, \citenamefont {He}, \citenamefont {Liu},\ and\ \citenamefont {Edgar}}]{Li2021}%
  \BibitemOpen
  \bibfield  {author} {\bibinfo {author} {\bibfnamefont {J.}~\bibnamefont {Li}}, \bibinfo {author} {\bibfnamefont {E.~R.}\ \bibnamefont {Glaser}}, \bibinfo {author} {\bibfnamefont {C.}~\bibnamefont {Elias}}, \bibinfo {author} {\bibfnamefont {G.}~\bibnamefont {Ye}}, \bibinfo {author} {\bibfnamefont {D.}~\bibnamefont {Evans}}, \bibinfo {author} {\bibfnamefont {L.}~\bibnamefont {Xue}}, \bibinfo {author} {\bibfnamefont {S.}~\bibnamefont {Liu}}, \bibinfo {author} {\bibfnamefont {G.}~\bibnamefont {Cassabois}}, \bibinfo {author} {\bibfnamefont {B.}~\bibnamefont {Gil}}, \bibinfo {author} {\bibfnamefont {P.}~\bibnamefont {Valvin}}, \bibinfo {author} {\bibfnamefont {T.}~\bibnamefont {Pelini}}, \bibinfo {author} {\bibfnamefont {A.~L.}\ \bibnamefont {Yeats}}, \bibinfo {author} {\bibfnamefont {R.}~\bibnamefont {He}}, \bibinfo {author} {\bibfnamefont {B.}~\bibnamefont {Liu}},\ and\ \bibinfo {author} {\bibfnamefont {J.~H.}\ \bibnamefont {Edgar}},\ }\bibfield  {title} {\bibinfo {title} {Defect engineering of monoisotopic
  hexagonal boron nitride crystals via neutron transmutation doping},\ }\href {https://doi.org/10.1021/acs.chemmater.1c02849} {\bibfield  {journal} {\bibinfo  {journal} {Chemistry of Materials}\ }\textbf {\bibinfo {volume} {33}},\ \bibinfo {pages} {9231} (\bibinfo {year} {2021})}\BibitemShut {NoStop}%
\bibitem [{\citenamefont {Gong}\ \emph {et~al.}(2024)\citenamefont {Gong}, \citenamefont {Du}, \citenamefont {Janzen}, \citenamefont {Liu}, \citenamefont {Liu}, \citenamefont {He}, \citenamefont {Ye}, \citenamefont {Li}, \citenamefont {Yao}, \citenamefont {Edgar} \emph {et~al.}}]{gong2024}%
  \BibitemOpen
  \bibfield  {author} {\bibinfo {author} {\bibfnamefont {R.}~\bibnamefont {Gong}}, \bibinfo {author} {\bibfnamefont {X.}~\bibnamefont {Du}}, \bibinfo {author} {\bibfnamefont {E.}~\bibnamefont {Janzen}}, \bibinfo {author} {\bibfnamefont {V.}~\bibnamefont {Liu}}, \bibinfo {author} {\bibfnamefont {Z.}~\bibnamefont {Liu}}, \bibinfo {author} {\bibfnamefont {G.}~\bibnamefont {He}}, \bibinfo {author} {\bibfnamefont {B.}~\bibnamefont {Ye}}, \bibinfo {author} {\bibfnamefont {T.}~\bibnamefont {Li}}, \bibinfo {author} {\bibfnamefont {N.~Y.}\ \bibnamefont {Yao}}, \bibinfo {author} {\bibfnamefont {J.~H.}\ \bibnamefont {Edgar}}, \emph {et~al.},\ }\bibfield  {title} {\bibinfo {title} {Isotope engineering for spin defects in van der waals materials},\ }\href@noop {} {\bibfield  {journal} {\bibinfo  {journal} {Nature Communications}\ }\textbf {\bibinfo {volume} {15}},\ \bibinfo {pages} {104} (\bibinfo {year} {2024})}\BibitemShut {NoStop}%
\bibitem [{\citenamefont {Gottscholl}\ \emph {et~al.}(2021)\citenamefont {Gottscholl}, \citenamefont {Diez}, \citenamefont {Soltamov}, \citenamefont {Kasper}, \citenamefont {Sperlich}, \citenamefont {Kianinia}, \citenamefont {Bradac}, \citenamefont {Aharonovich},\ and\ \citenamefont {Dyakonov}}]{gottscholl2021odmr}%
  \BibitemOpen
  \bibfield  {author} {\bibinfo {author} {\bibfnamefont {A.}~\bibnamefont {Gottscholl}}, \bibinfo {author} {\bibfnamefont {M.}~\bibnamefont {Diez}}, \bibinfo {author} {\bibfnamefont {V.}~\bibnamefont {Soltamov}}, \bibinfo {author} {\bibfnamefont {C.}~\bibnamefont {Kasper}}, \bibinfo {author} {\bibfnamefont {A.}~\bibnamefont {Sperlich}}, \bibinfo {author} {\bibfnamefont {M.}~\bibnamefont {Kianinia}}, \bibinfo {author} {\bibfnamefont {C.}~\bibnamefont {Bradac}}, \bibinfo {author} {\bibfnamefont {I.}~\bibnamefont {Aharonovich}},\ and\ \bibinfo {author} {\bibfnamefont {V.}~\bibnamefont {Dyakonov}},\ }\bibfield  {title} {\bibinfo {title} {Room temperature coherent control of spin defects in hexagonal boron nitride},\ }\href {https://www.science.org/doi/10.1126/sciadv.abf3630} {\bibfield  {journal} {\bibinfo  {journal} {Science Advances}\ }\textbf {\bibinfo {volume} {7}},\ \bibinfo {pages} {eabf3630} (\bibinfo {year} {2021})}\BibitemShut {NoStop}%
\bibitem [{\citenamefont {Choi}\ \emph {et~al.}(2020)\citenamefont {Choi}, \citenamefont {Zhou}, \citenamefont {Knowles}, \citenamefont {Landig}, \citenamefont {Choi},\ and\ \citenamefont {Lukin}}]{choi2020}%
  \BibitemOpen
  \bibfield  {author} {\bibinfo {author} {\bibfnamefont {J.}~\bibnamefont {Choi}}, \bibinfo {author} {\bibfnamefont {H.}~\bibnamefont {Zhou}}, \bibinfo {author} {\bibfnamefont {H.~S.}\ \bibnamefont {Knowles}}, \bibinfo {author} {\bibfnamefont {R.}~\bibnamefont {Landig}}, \bibinfo {author} {\bibfnamefont {S.}~\bibnamefont {Choi}},\ and\ \bibinfo {author} {\bibfnamefont {M.~D.}\ \bibnamefont {Lukin}},\ }\bibfield  {title} {\bibinfo {title} {Robust dynamic hamiltonian engineering of many-body spin systems},\ }\href {https://doi.org/10.1103/PhysRevX.10.031002} {\bibfield  {journal} {\bibinfo  {journal} {Phys. Rev. X}\ }\textbf {\bibinfo {volume} {10}},\ \bibinfo {pages} {031002} (\bibinfo {year} {2020})}\BibitemShut {NoStop}%
\bibitem [{\citenamefont {Du}\ \emph {et~al.}(2009)\citenamefont {Du}, \citenamefont {Rong}, \citenamefont {Zhao}, \citenamefont {Wang}, \citenamefont {Yang},\ and\ \citenamefont {Liu}}]{Du2009}%
  \BibitemOpen
  \bibfield  {author} {\bibinfo {author} {\bibfnamefont {J.}~\bibnamefont {Du}}, \bibinfo {author} {\bibfnamefont {X.}~\bibnamefont {Rong}}, \bibinfo {author} {\bibfnamefont {N.}~\bibnamefont {Zhao}}, \bibinfo {author} {\bibfnamefont {Y.}~\bibnamefont {Wang}}, \bibinfo {author} {\bibfnamefont {J.}~\bibnamefont {Yang}},\ and\ \bibinfo {author} {\bibfnamefont {R.~B.}\ \bibnamefont {Liu}},\ }\bibfield  {title} {\bibinfo {title} {Preserving electron spin coherence in solids by optimal dynamical decoupling},\ }\href {https://doi.org/10.1038/nature08470} {\bibfield  {journal} {\bibinfo  {journal} {Nature}\ }\textbf {\bibinfo {volume} {461}},\ \bibinfo {pages} {1265} (\bibinfo {year} {2009})}\BibitemShut {NoStop}%
\bibitem [{\citenamefont {de~Lange}\ \emph {et~al.}(2010)\citenamefont {de~Lange}, \citenamefont {Wang}, \citenamefont {Ristè}, \citenamefont {Dobrovitski},\ and\ \citenamefont {Hanson}}]{Lange2010}%
  \BibitemOpen
  \bibfield  {author} {\bibinfo {author} {\bibfnamefont {G.}~\bibnamefont {de~Lange}}, \bibinfo {author} {\bibfnamefont {Z.~H.}\ \bibnamefont {Wang}}, \bibinfo {author} {\bibfnamefont {D.}~\bibnamefont {Ristè}}, \bibinfo {author} {\bibfnamefont {V.~V.}\ \bibnamefont {Dobrovitski}},\ and\ \bibinfo {author} {\bibfnamefont {R.}~\bibnamefont {Hanson}},\ }\bibfield  {title} {\bibinfo {title} {Universal dynamical decoupling of a single solid-state spin from a spin bath},\ }\href {https://doi.org/10.1126/science.1192739} {\bibfield  {journal} {\bibinfo  {journal} {Science}\ }\textbf {\bibinfo {volume} {330}},\ \bibinfo {pages} {60} (\bibinfo {year} {2010})}\BibitemShut {NoStop}%
\bibitem [{\citenamefont {Gong}\ \emph {et~al.}(2023)\citenamefont {Gong}, \citenamefont {He}, \citenamefont {Gao}, \citenamefont {Ju}, \citenamefont {Liu}, \citenamefont {Ye}, \citenamefont {Henriksen}, \citenamefont {Li},\ and\ \citenamefont {Zu}}]{gong2023}%
  \BibitemOpen
  \bibfield  {author} {\bibinfo {author} {\bibfnamefont {R.}~\bibnamefont {Gong}}, \bibinfo {author} {\bibfnamefont {G.}~\bibnamefont {He}}, \bibinfo {author} {\bibfnamefont {X.}~\bibnamefont {Gao}}, \bibinfo {author} {\bibfnamefont {P.}~\bibnamefont {Ju}}, \bibinfo {author} {\bibfnamefont {Z.}~\bibnamefont {Liu}}, \bibinfo {author} {\bibfnamefont {B.}~\bibnamefont {Ye}}, \bibinfo {author} {\bibfnamefont {E.~A.}\ \bibnamefont {Henriksen}}, \bibinfo {author} {\bibfnamefont {T.}~\bibnamefont {Li}},\ and\ \bibinfo {author} {\bibfnamefont {C.}~\bibnamefont {Zu}},\ }\bibfield  {title} {\bibinfo {title} {Coherent dynamics of strongly interacting electronic spin defects in hexagonal boron nitride},\ }\href {https://www.nature.com/articles/s41467-023-39115-y} {\bibfield  {journal} {\bibinfo  {journal} {Nature Communications}\ }\textbf {\bibinfo {volume} {14}},\ \bibinfo {pages} {3299} (\bibinfo {year} {2023})}\BibitemShut {NoStop}%
\bibitem [{\citenamefont {Zhou}\ \emph {et~al.}(2020)\citenamefont {Zhou}, \citenamefont {Choi}, \citenamefont {Choi}, \citenamefont {Landig}, \citenamefont {Douglas}, \citenamefont {Isoya}, \citenamefont {Jelezko}, \citenamefont {Onoda}, \citenamefont {Sumiya}, \citenamefont {Cappellaro}, \citenamefont {Knowles}, \citenamefont {Park},\ and\ \citenamefont {Lukin}}]{Zhou2020}%
  \BibitemOpen
  \bibfield  {author} {\bibinfo {author} {\bibfnamefont {H.}~\bibnamefont {Zhou}}, \bibinfo {author} {\bibfnamefont {J.}~\bibnamefont {Choi}}, \bibinfo {author} {\bibfnamefont {S.}~\bibnamefont {Choi}}, \bibinfo {author} {\bibfnamefont {R.}~\bibnamefont {Landig}}, \bibinfo {author} {\bibfnamefont {A.~M.}\ \bibnamefont {Douglas}}, \bibinfo {author} {\bibfnamefont {J.}~\bibnamefont {Isoya}}, \bibinfo {author} {\bibfnamefont {F.}~\bibnamefont {Jelezko}}, \bibinfo {author} {\bibfnamefont {S.}~\bibnamefont {Onoda}}, \bibinfo {author} {\bibfnamefont {H.}~\bibnamefont {Sumiya}}, \bibinfo {author} {\bibfnamefont {P.}~\bibnamefont {Cappellaro}}, \bibinfo {author} {\bibfnamefont {H.~S.}\ \bibnamefont {Knowles}}, \bibinfo {author} {\bibfnamefont {H.}~\bibnamefont {Park}},\ and\ \bibinfo {author} {\bibfnamefont {M.~D.}\ \bibnamefont {Lukin}},\ }\bibfield  {title} {\bibinfo {title} {Quantum metrology with strongly interacting spin systems},\ }\href {https://doi.org/10.1103/PhysRevX.10.031003} {\bibfield  {journal}
  {\bibinfo  {journal} {Phys. Rev. X}\ }\textbf {\bibinfo {volume} {10}},\ \bibinfo {pages} {031003} (\bibinfo {year} {2020})}\BibitemShut {NoStop}%
\bibitem [{\citenamefont {Iv{\'a}dy}\ \emph {et~al.}(2020)\citenamefont {Iv{\'a}dy}, \citenamefont {Barcza}, \citenamefont {Thiering}, \citenamefont {Li}, \citenamefont {Hamdi}, \citenamefont {Chou}, \citenamefont {Legeza},\ and\ \citenamefont {Gali}}]{ivady2020}%
  \BibitemOpen
  \bibfield  {author} {\bibinfo {author} {\bibfnamefont {V.}~\bibnamefont {Iv{\'a}dy}}, \bibinfo {author} {\bibfnamefont {G.}~\bibnamefont {Barcza}}, \bibinfo {author} {\bibfnamefont {G.}~\bibnamefont {Thiering}}, \bibinfo {author} {\bibfnamefont {S.}~\bibnamefont {Li}}, \bibinfo {author} {\bibfnamefont {H.}~\bibnamefont {Hamdi}}, \bibinfo {author} {\bibfnamefont {J.-P.}\ \bibnamefont {Chou}}, \bibinfo {author} {\bibfnamefont {{\"O}.}~\bibnamefont {Legeza}},\ and\ \bibinfo {author} {\bibfnamefont {A.}~\bibnamefont {Gali}},\ }\bibfield  {title} {\bibinfo {title} {Ab initio theory of the negatively charged boron vacancy qubit in hexagonal boron nitride},\ }\href {https://www.nature.com/articles/s41524-020-0305-x} {\bibfield  {journal} {\bibinfo  {journal} {npj Computational Materials}\ }\textbf {\bibinfo {volume} {6}},\ \bibinfo {pages} {41} (\bibinfo {year} {2020})}\BibitemShut {NoStop}%
\bibitem [{\citenamefont {Clua-Provost}\ \emph {et~al.}(2023)\citenamefont {Clua-Provost}, \citenamefont {Durand}, \citenamefont {Mu}, \citenamefont {Rastoin}, \citenamefont {Frauni{\'e}}, \citenamefont {Janzen}, \citenamefont {Schutte}, \citenamefont {Edgar}, \citenamefont {Seine}, \citenamefont {Claverie}, \citenamefont {Marie}, \citenamefont {Robert}, \citenamefont {Gil}, \citenamefont {Cassabois},\ and\ \citenamefont {Jacques}}]{clua2023}%
  \BibitemOpen
  \bibfield  {author} {\bibinfo {author} {\bibfnamefont {T.}~\bibnamefont {Clua-Provost}}, \bibinfo {author} {\bibfnamefont {A.}~\bibnamefont {Durand}}, \bibinfo {author} {\bibfnamefont {Z.}~\bibnamefont {Mu}}, \bibinfo {author} {\bibfnamefont {T.}~\bibnamefont {Rastoin}}, \bibinfo {author} {\bibfnamefont {J.}~\bibnamefont {Frauni{\'e}}}, \bibinfo {author} {\bibfnamefont {E.}~\bibnamefont {Janzen}}, \bibinfo {author} {\bibfnamefont {H.}~\bibnamefont {Schutte}}, \bibinfo {author} {\bibfnamefont {J.~H.}\ \bibnamefont {Edgar}}, \bibinfo {author} {\bibfnamefont {G.}~\bibnamefont {Seine}}, \bibinfo {author} {\bibfnamefont {A.}~\bibnamefont {Claverie}}, \bibinfo {author} {\bibfnamefont {X.}~\bibnamefont {Marie}}, \bibinfo {author} {\bibfnamefont {C.}~\bibnamefont {Robert}}, \bibinfo {author} {\bibfnamefont {B.}~\bibnamefont {Gil}}, \bibinfo {author} {\bibfnamefont {G.}~\bibnamefont {Cassabois}},\ and\ \bibinfo {author} {\bibfnamefont {V.}~\bibnamefont {Jacques}},\ }\bibfield  {title} {\bibinfo {title} {Isotopic
  control of the boron-vacancy spin defect in hexagonal boron nitride},\ }\href {https://journals.aps.org/prl/abstract/10.1103/PhysRevLett.131.126901} {\bibfield  {journal} {\bibinfo  {journal} {Physical Review Letters}\ }\textbf {\bibinfo {volume} {131}},\ \bibinfo {pages} {126901} (\bibinfo {year} {2023})}\BibitemShut {NoStop}%
\bibitem [{\citenamefont {Haykal}\ \emph {et~al.}(2022)\citenamefont {Haykal}, \citenamefont {Tanos}, \citenamefont {Minotto}, \citenamefont {Durand}, \citenamefont {Fabre}, \citenamefont {Li}, \citenamefont {Edgar}, \citenamefont {Ivady}, \citenamefont {Gali}, \citenamefont {Michel} \emph {et~al.}}]{haykal2022}%
  \BibitemOpen
  \bibfield  {author} {\bibinfo {author} {\bibfnamefont {A.}~\bibnamefont {Haykal}}, \bibinfo {author} {\bibfnamefont {R.}~\bibnamefont {Tanos}}, \bibinfo {author} {\bibfnamefont {N.}~\bibnamefont {Minotto}}, \bibinfo {author} {\bibfnamefont {A.}~\bibnamefont {Durand}}, \bibinfo {author} {\bibfnamefont {F.}~\bibnamefont {Fabre}}, \bibinfo {author} {\bibfnamefont {J.}~\bibnamefont {Li}}, \bibinfo {author} {\bibfnamefont {J.}~\bibnamefont {Edgar}}, \bibinfo {author} {\bibfnamefont {V.}~\bibnamefont {Ivady}}, \bibinfo {author} {\bibfnamefont {A.}~\bibnamefont {Gali}}, \bibinfo {author} {\bibfnamefont {T.}~\bibnamefont {Michel}}, \emph {et~al.},\ }\bibfield  {title} {\bibinfo {title} {Decoherence of vb- spin defects in monoisotopic hexagonal boron nitride},\ }\href {https://www.nature.com/articles/s41467-022-31743-0} {\bibfield  {journal} {\bibinfo  {journal} {Nature Communications}\ }\textbf {\bibinfo {volume} {13}},\ \bibinfo {pages} {4347} (\bibinfo {year} {2022})}\BibitemShut {NoStop}%
\bibitem [{\citenamefont {Durand}\ \emph {et~al.}(2023)\citenamefont {Durand}, \citenamefont {Clua-Provost}, \citenamefont {Fabre}, \citenamefont {Kumar}, \citenamefont {Li}, \citenamefont {Edgar}, \citenamefont {Udvarhelyi}, \citenamefont {Gali}, \citenamefont {Marie}, \citenamefont {Robert}, \citenamefont {G\'erard}, \citenamefont {Gil}, \citenamefont {Cassabois},\ and\ \citenamefont {Jacques}}]{Durand2023}%
  \BibitemOpen
  \bibfield  {author} {\bibinfo {author} {\bibfnamefont {A.}~\bibnamefont {Durand}}, \bibinfo {author} {\bibfnamefont {T.}~\bibnamefont {Clua-Provost}}, \bibinfo {author} {\bibfnamefont {F.}~\bibnamefont {Fabre}}, \bibinfo {author} {\bibfnamefont {P.}~\bibnamefont {Kumar}}, \bibinfo {author} {\bibfnamefont {J.}~\bibnamefont {Li}}, \bibinfo {author} {\bibfnamefont {J.~H.}\ \bibnamefont {Edgar}}, \bibinfo {author} {\bibfnamefont {P.}~\bibnamefont {Udvarhelyi}}, \bibinfo {author} {\bibfnamefont {A.}~\bibnamefont {Gali}}, \bibinfo {author} {\bibfnamefont {X.}~\bibnamefont {Marie}}, \bibinfo {author} {\bibfnamefont {C.}~\bibnamefont {Robert}}, \bibinfo {author} {\bibfnamefont {J.~M.}\ \bibnamefont {G\'erard}}, \bibinfo {author} {\bibfnamefont {B.}~\bibnamefont {Gil}}, \bibinfo {author} {\bibfnamefont {G.}~\bibnamefont {Cassabois}},\ and\ \bibinfo {author} {\bibfnamefont {V.}~\bibnamefont {Jacques}},\ }\bibfield  {title} {\bibinfo {title} {Optically active spin defects in few-layer thick hexagonal boron nitride},\
  }\href {https://doi.org/10.1103/PhysRevLett.131.116902} {\bibfield  {journal} {\bibinfo  {journal} {Phys. Rev. Lett.}\ }\textbf {\bibinfo {volume} {131}},\ \bibinfo {pages} {116902} (\bibinfo {year} {2023})}\BibitemShut {NoStop}%
\bibitem [{Note1()}]{Note1}%
  \BibitemOpen
  \bibinfo {note} {The quoted densities include all $\protect \mathrm {V}_{\protect \mathrm {B}}^-$ defects. Addressing a single hyperfine peak drives approximately $3/8$ of the spins, giving an effective density of $26$\protect \,ppm and an average inter-defect spacing of $7$\protect \,nm~\cite {supp}. Throughout the text, $\rho $ denotes the three-dimensional volumetric spin density. For a thin layered ensemble of thickness $d$, the corresponding two-dimensional areal density is $\sigma =\rho \cdot d$.}\BibitemShut {Stop}%
\bibitem [{\citenamefont {Khemani}\ \emph {et~al.}(2018)\citenamefont {Khemani}, \citenamefont {Vishwanath},\ and\ \citenamefont {Huse}}]{Khemani2018}%
  \BibitemOpen
  \bibfield  {author} {\bibinfo {author} {\bibfnamefont {V.}~\bibnamefont {Khemani}}, \bibinfo {author} {\bibfnamefont {A.}~\bibnamefont {Vishwanath}},\ and\ \bibinfo {author} {\bibfnamefont {D.~A.}\ \bibnamefont {Huse}},\ }\bibfield  {title} {\bibinfo {title} {Operator spreading and the emergence of dissipative hydrodynamics under unitary evolution with conservation laws},\ }\href {https://doi.org/10.1103/PhysRevX.8.031057} {\bibfield  {journal} {\bibinfo  {journal} {Phys. Rev. X}\ }\textbf {\bibinfo {volume} {8}},\ \bibinfo {pages} {031057} (\bibinfo {year} {2018})}\BibitemShut {NoStop}%
\bibitem [{\citenamefont {Ye}\ \emph {et~al.}(2020)\citenamefont {Ye}, \citenamefont {Machado}, \citenamefont {White}, \citenamefont {Mong},\ and\ \citenamefont {Yao}}]{Ye2020}%
  \BibitemOpen
  \bibfield  {author} {\bibinfo {author} {\bibfnamefont {B.}~\bibnamefont {Ye}}, \bibinfo {author} {\bibfnamefont {F.}~\bibnamefont {Machado}}, \bibinfo {author} {\bibfnamefont {C.~D.}\ \bibnamefont {White}}, \bibinfo {author} {\bibfnamefont {R.~S.~K.}\ \bibnamefont {Mong}},\ and\ \bibinfo {author} {\bibfnamefont {N.~Y.}\ \bibnamefont {Yao}},\ }\bibfield  {title} {\bibinfo {title} {Emergent hydrodynamics in nonequilibrium quantum systems},\ }\href {https://doi.org/10.1103/PhysRevLett.125.030601} {\bibfield  {journal} {\bibinfo  {journal} {Phys. Rev. Lett.}\ }\textbf {\bibinfo {volume} {125}},\ \bibinfo {pages} {030601} (\bibinfo {year} {2020})}\BibitemShut {NoStop}%
\bibitem [{\citenamefont {Bulchandani}\ \emph {et~al.}(2017)\citenamefont {Bulchandani}, \citenamefont {Vasseur}, \citenamefont {Karrasch},\ and\ \citenamefont {Moore}}]{Bulchandani2017}%
  \BibitemOpen
  \bibfield  {author} {\bibinfo {author} {\bibfnamefont {V.~B.}\ \bibnamefont {Bulchandani}}, \bibinfo {author} {\bibfnamefont {R.}~\bibnamefont {Vasseur}}, \bibinfo {author} {\bibfnamefont {C.}~\bibnamefont {Karrasch}},\ and\ \bibinfo {author} {\bibfnamefont {J.~E.}\ \bibnamefont {Moore}},\ }\bibfield  {title} {\bibinfo {title} {Solvable hydrodynamics of quantum integrable systems},\ }\href {https://doi.org/10.1103/PhysRevLett.119.220604} {\bibfield  {journal} {\bibinfo  {journal} {Phys. Rev. Lett.}\ }\textbf {\bibinfo {volume} {119}},\ \bibinfo {pages} {220604} (\bibinfo {year} {2017})}\BibitemShut {NoStop}%
\bibitem [{\citenamefont {Nakamura}\ \emph {et~al.}(2026)\citenamefont {Nakamura}, \citenamefont {Iwasaki}, \citenamefont {Nakaharai}, \citenamefont {Ogawa}, \citenamefont {Morita}, \citenamefont {Watanabe}, \citenamefont {Taniguchi}, \citenamefont {Sasaki},\ and\ \citenamefont {Kobayashi}}]{Nakamura2026}%
  \BibitemOpen
  \bibfield  {author} {\bibinfo {author} {\bibfnamefont {Y.}~\bibnamefont {Nakamura}}, \bibinfo {author} {\bibfnamefont {T.}~\bibnamefont {Iwasaki}}, \bibinfo {author} {\bibfnamefont {S.}~\bibnamefont {Nakaharai}}, \bibinfo {author} {\bibfnamefont {S.}~\bibnamefont {Ogawa}}, \bibinfo {author} {\bibfnamefont {Y.}~\bibnamefont {Morita}}, \bibinfo {author} {\bibfnamefont {K.}~\bibnamefont {Watanabe}}, \bibinfo {author} {\bibfnamefont {T.}~\bibnamefont {Taniguchi}}, \bibinfo {author} {\bibfnamefont {K.}~\bibnamefont {Sasaki}},\ and\ \bibinfo {author} {\bibfnamefont {K.}~\bibnamefont {Kobayashi}},\ }\bibfield  {title} {\bibinfo {title} {Spin-coherence characterization of boron vacancy defects in hexagonal boron nitride with broadband microwave pulses},\ }\href {https://doi.org/10.1063/5.0341305} {\bibfield  {journal} {\bibinfo  {journal} {Applied Physics Letters}\ }\textbf {\bibinfo {volume} {129}},\ \bibinfo {pages} {094002} (\bibinfo {year} {2026})}\BibitemShut {NoStop}%
\bibitem [{\citenamefont {Sadi}\ \emph {et~al.}(2026)\citenamefont {Sadi}, \citenamefont {Dudley}, \citenamefont {Basso}, \citenamefont {Poirier}, \citenamefont {Edgar}, \citenamefont {Henshaw}, \citenamefont {Bermel}, \citenamefont {Chen},\ and\ \citenamefont {Mounce}}]{Sadi2026}%
  \BibitemOpen
  \bibfield  {author} {\bibinfo {author} {\bibfnamefont {M.~A.}\ \bibnamefont {Sadi}}, \bibinfo {author} {\bibfnamefont {T.}~\bibnamefont {Dudley}}, \bibinfo {author} {\bibfnamefont {L.}~\bibnamefont {Basso}}, \bibinfo {author} {\bibfnamefont {T.}~\bibnamefont {Poirier}}, \bibinfo {author} {\bibfnamefont {J.~H.}\ \bibnamefont {Edgar}}, \bibinfo {author} {\bibfnamefont {J.}~\bibnamefont {Henshaw}}, \bibinfo {author} {\bibfnamefont {P.}~\bibnamefont {Bermel}}, \bibinfo {author} {\bibfnamefont {Y.~P.}\ \bibnamefont {Chen}},\ and\ \bibinfo {author} {\bibfnamefont {A.}~\bibnamefont {Mounce}},\ }\bibfield  {title} {\bibinfo {title} {Landau–zener transition enhanced quantum sensing in spin defects of hexagonal boron nitride},\ }\href {https://doi.org/10.1021/acsnano.6c03144} {\bibfield  {journal} {\bibinfo  {journal} {ACS Nano}\ }\textbf {\bibinfo {volume} {20}},\ \bibinfo {pages} {18219} (\bibinfo {year} {2026})}\BibitemShut {NoStop}%
\bibitem [{\citenamefont {Kaplan-Lipkin}\ \emph {et~al.}(2025{\natexlab{b}})\citenamefont {Kaplan-Lipkin}, \citenamefont {Crowley}, \citenamefont {Hallén}, \citenamefont {Wang}, \citenamefont {Wu}, \citenamefont {Chern}, \citenamefont {Laumann}, \citenamefont {Pollet},\ and\ \citenamefont {Yao}}]{Avi2025}%
  \BibitemOpen
  \bibfield  {author} {\bibinfo {author} {\bibfnamefont {A.}~\bibnamefont {Kaplan-Lipkin}}, \bibinfo {author} {\bibfnamefont {P.~J.~D.}\ \bibnamefont {Crowley}}, \bibinfo {author} {\bibfnamefont {J.~N.}\ \bibnamefont {Hallén}}, \bibinfo {author} {\bibfnamefont {Z.}~\bibnamefont {Wang}}, \bibinfo {author} {\bibfnamefont {W.}~\bibnamefont {Wu}}, \bibinfo {author} {\bibfnamefont {S.}~\bibnamefont {Chern}}, \bibinfo {author} {\bibfnamefont {C.~R.}\ \bibnamefont {Laumann}}, \bibinfo {author} {\bibfnamefont {L.}~\bibnamefont {Pollet}},\ and\ \bibinfo {author} {\bibfnamefont {N.~Y.}\ \bibnamefont {Yao}},\ }\href {https://arxiv.org/abs/2512.19781} {\bibinfo {title} {Theory of scalable spin squeezing with disordered quantum dipoles}} (\bibinfo {year} {2025}{\natexlab{b}}),\ \Eprint {https://arxiv.org/abs/2512.19781} {arXiv:2512.19781 [quant-ph]} \BibitemShut {NoStop}%
\bibitem [{\citenamefont {Braemer}\ \emph {et~al.}(2024)\citenamefont {Braemer}, \citenamefont {Vahedi},\ and\ \citenamefont {G\"arttner}}]{Braemer2024}%
  \BibitemOpen
  \bibfield  {author} {\bibinfo {author} {\bibfnamefont {A.}~\bibnamefont {Braemer}}, \bibinfo {author} {\bibfnamefont {J.}~\bibnamefont {Vahedi}},\ and\ \bibinfo {author} {\bibfnamefont {M.}~\bibnamefont {G\"arttner}},\ }\bibfield  {title} {\bibinfo {title} {Cluster truncated wigner approximation for bond-disordered heisenberg spin models},\ }\href {https://doi.org/10.1103/PhysRevB.110.054204} {\bibfield  {journal} {\bibinfo  {journal} {Phys. Rev. B}\ }\textbf {\bibinfo {volume} {110}},\ \bibinfo {pages} {054204} (\bibinfo {year} {2024})}\BibitemShut {NoStop}%
\bibitem [{\citenamefont {Schachenmayer}\ \emph {et~al.}(2015)\citenamefont {Schachenmayer}, \citenamefont {Pikovski},\ and\ \citenamefont {Rey}}]{Schachenmayer2015}%
  \BibitemOpen
  \bibfield  {author} {\bibinfo {author} {\bibfnamefont {J.}~\bibnamefont {Schachenmayer}}, \bibinfo {author} {\bibfnamefont {A.}~\bibnamefont {Pikovski}},\ and\ \bibinfo {author} {\bibfnamefont {A.~M.}\ \bibnamefont {Rey}},\ }\bibfield  {title} {\bibinfo {title} {Many-body quantum spin dynamics with monte carlo trajectories on a discrete phase space},\ }\href {https://doi.org/10.1103/PhysRevX.5.011022} {\bibfield  {journal} {\bibinfo  {journal} {Phys. Rev. X}\ }\textbf {\bibinfo {volume} {5}},\ \bibinfo {pages} {011022} (\bibinfo {year} {2015})}\BibitemShut {NoStop}%
\bibitem [{\citenamefont {Wurtz}\ \emph {et~al.}(2018)\citenamefont {Wurtz}, \citenamefont {Polkovnikov},\ and\ \citenamefont {Sels}}]{WURTZ2018341}%
  \BibitemOpen
  \bibfield  {author} {\bibinfo {author} {\bibfnamefont {J.}~\bibnamefont {Wurtz}}, \bibinfo {author} {\bibfnamefont {A.}~\bibnamefont {Polkovnikov}},\ and\ \bibinfo {author} {\bibfnamefont {D.}~\bibnamefont {Sels}},\ }\bibfield  {title} {\bibinfo {title} {Cluster truncated wigner approximation in strongly interacting systems},\ }\href {https://doi.org/https://doi.org/10.1016/j.aop.2018.06.001} {\bibfield  {journal} {\bibinfo  {journal} {Annals of Physics}\ }\textbf {\bibinfo {volume} {395}},\ \bibinfo {pages} {341} (\bibinfo {year} {2018})}\BibitemShut {NoStop}%
\bibitem [{\citenamefont {Carbone}\ \emph {et~al.}(2025)\citenamefont {Carbone}, \citenamefont {Breev}, \citenamefont {Figueiredo}, \citenamefont {Kretschmer}, \citenamefont {Geilen}, \citenamefont {Ben~Mhenni}, \citenamefont {Arceri}, \citenamefont {Krasheninnikov}, \citenamefont {Wubs}, \citenamefont {Holleitner}, \citenamefont {Huck}, \citenamefont {Kastl},\ and\ \citenamefont {Stenger}}]{Carbone2025}%
  \BibitemOpen
  \bibfield  {author} {\bibinfo {author} {\bibfnamefont {A.}~\bibnamefont {Carbone}}, \bibinfo {author} {\bibfnamefont {I.~D.}\ \bibnamefont {Breev}}, \bibinfo {author} {\bibfnamefont {J.}~\bibnamefont {Figueiredo}}, \bibinfo {author} {\bibfnamefont {S.}~\bibnamefont {Kretschmer}}, \bibinfo {author} {\bibfnamefont {L.}~\bibnamefont {Geilen}}, \bibinfo {author} {\bibfnamefont {A.}~\bibnamefont {Ben~Mhenni}}, \bibinfo {author} {\bibfnamefont {J.}~\bibnamefont {Arceri}}, \bibinfo {author} {\bibfnamefont {A.~V.}\ \bibnamefont {Krasheninnikov}}, \bibinfo {author} {\bibfnamefont {M.}~\bibnamefont {Wubs}}, \bibinfo {author} {\bibfnamefont {A.~W.}\ \bibnamefont {Holleitner}}, \bibinfo {author} {\bibfnamefont {A.}~\bibnamefont {Huck}}, \bibinfo {author} {\bibfnamefont {C.}~\bibnamefont {Kastl}},\ and\ \bibinfo {author} {\bibfnamefont {N.}~\bibnamefont {Stenger}},\ }\bibfield  {title} {\bibinfo {title} {Quantifying the creation of negatively charged boron vacancies in he-ion irradiated hexagonal boron nitride},\ }\href
  {https://doi.org/10.1103/PhysRevMaterials.9.056203} {\bibfield  {journal} {\bibinfo  {journal} {Phys. Rev. Mater.}\ }\textbf {\bibinfo {volume} {9}},\ \bibinfo {pages} {056203} (\bibinfo {year} {2025})}\BibitemShut {NoStop}%
\bibitem [{\citenamefont {Melendez}\ \emph {et~al.}(2026)\citenamefont {Melendez}, \citenamefont {Gong}, \citenamefont {He}, \citenamefont {Wang}, \citenamefont {Wu}, \citenamefont {Poirier}, \citenamefont {Randolph}, \citenamefont {Ghosh}, \citenamefont {Liang}, \citenamefont {Jesse}, \citenamefont {Li}, \citenamefont {Damron}, \citenamefont {Lawrie}, \citenamefont {Edgar}, \citenamefont {Vlassiouk}, \citenamefont {Zu},\ and\ \citenamefont {Zhao}}]{Melendez2026}%
  \BibitemOpen
  \bibfield  {author} {\bibinfo {author} {\bibfnamefont {A.~L.}\ \bibnamefont {Melendez}}, \bibinfo {author} {\bibfnamefont {R.}~\bibnamefont {Gong}}, \bibinfo {author} {\bibfnamefont {G.}~\bibnamefont {He}}, \bibinfo {author} {\bibfnamefont {Y.}~\bibnamefont {Wang}}, \bibinfo {author} {\bibfnamefont {Y.-C.}\ \bibnamefont {Wu}}, \bibinfo {author} {\bibfnamefont {T.}~\bibnamefont {Poirier}}, \bibinfo {author} {\bibfnamefont {S.}~\bibnamefont {Randolph}}, \bibinfo {author} {\bibfnamefont {S.}~\bibnamefont {Ghosh}}, \bibinfo {author} {\bibfnamefont {L.}~\bibnamefont {Liang}}, \bibinfo {author} {\bibfnamefont {S.}~\bibnamefont {Jesse}}, \bibinfo {author} {\bibfnamefont {A.-P.}\ \bibnamefont {Li}}, \bibinfo {author} {\bibfnamefont {J.~T.}\ \bibnamefont {Damron}}, \bibinfo {author} {\bibfnamefont {B.~J.}\ \bibnamefont {Lawrie}}, \bibinfo {author} {\bibfnamefont {J.~H.}\ \bibnamefont {Edgar}}, \bibinfo {author} {\bibfnamefont {I.~V.}\ \bibnamefont {Vlassiouk}}, \bibinfo {author} {\bibfnamefont {C.}~\bibnamefont
  {Zu}},\ and\ \bibinfo {author} {\bibfnamefont {H.}~\bibnamefont {Zhao}},\ }\bibfield  {title} {\bibinfo {title} {Probing boron vacancy defects in hbn via single spin relaxometry},\ }\href {https://doi.org/10.1038/s41467-026-70545-6} {\bibfield  {journal} {\bibinfo  {journal} {Nature Communications}\ }\textbf {\bibinfo {volume} {17}},\ \bibinfo {pages} {3718} (\bibinfo {year} {2026})}\BibitemShut {NoStop}%
\bibitem [{\citenamefont {Sun}\ \emph {et~al.}(2025)\citenamefont {Sun}, \citenamefont {Yu}, \citenamefont {Zhou}, \citenamefont {Ye}, \citenamefont {Wang}, \citenamefont {Liu}, \citenamefont {Guo}, \citenamefont {Liu}, \citenamefont {Huang}, \citenamefont {Wang}, \citenamefont {Shi}, \citenamefont {Xia},\ and\ \citenamefont {Wang}}]{Sun2025}%
  \BibitemOpen
  \bibfield  {author} {\bibinfo {author} {\bibfnamefont {H.}~\bibnamefont {Sun}}, \bibinfo {author} {\bibfnamefont {P.}~\bibnamefont {Yu}}, \bibinfo {author} {\bibfnamefont {X.}~\bibnamefont {Zhou}}, \bibinfo {author} {\bibfnamefont {X.}~\bibnamefont {Ye}}, \bibinfo {author} {\bibfnamefont {M.}~\bibnamefont {Wang}}, \bibinfo {author} {\bibfnamefont {Z.}~\bibnamefont {Liu}}, \bibinfo {author} {\bibfnamefont {Y.}~\bibnamefont {Guo}}, \bibinfo {author} {\bibfnamefont {W.}~\bibnamefont {Liu}}, \bibinfo {author} {\bibfnamefont {Y.}~\bibnamefont {Huang}}, \bibinfo {author} {\bibfnamefont {P.}~\bibnamefont {Wang}}, \bibinfo {author} {\bibfnamefont {F.}~\bibnamefont {Shi}}, \bibinfo {author} {\bibfnamefont {K.}~\bibnamefont {Xia}},\ and\ \bibinfo {author} {\bibfnamefont {Y.}~\bibnamefont {Wang}},\ }\bibfield  {title} {\bibinfo {title} {Room-temperature hybrid 2d-3d quantum spin system for enhanced magnetic sensing and many-body dynamics},\ }\href {https://doi.org/10.1038/s41534-025-01152-4} {\bibfield  {journal}
  {\bibinfo  {journal} {npj Quantum Information}\ }\textbf {\bibinfo {volume} {12}},\ \bibinfo {pages} {10} (\bibinfo {year} {2025})}\BibitemShut {NoStop}%
\bibitem [{\citenamefont {Patra}\ \emph {et~al.}(2026)\citenamefont {Patra}, \citenamefont {Konrad}, \citenamefont {Sperlich}, \citenamefont {Biktagirov}, \citenamefont {Schmidt}, \citenamefont {Spencer}, \citenamefont {Aharonovich}, \citenamefont {Höfling},\ and\ \citenamefont {Dyakonov}}]{Patra2026}%
  \BibitemOpen
  \bibfield  {author} {\bibinfo {author} {\bibfnamefont {A.}~\bibnamefont {Patra}}, \bibinfo {author} {\bibfnamefont {P.}~\bibnamefont {Konrad}}, \bibinfo {author} {\bibfnamefont {A.}~\bibnamefont {Sperlich}}, \bibinfo {author} {\bibfnamefont {T.}~\bibnamefont {Biktagirov}}, \bibinfo {author} {\bibfnamefont {W.~G.}\ \bibnamefont {Schmidt}}, \bibinfo {author} {\bibfnamefont {L.}~\bibnamefont {Spencer}}, \bibinfo {author} {\bibfnamefont {I.}~\bibnamefont {Aharonovich}}, \bibinfo {author} {\bibfnamefont {S.}~\bibnamefont {Höfling}},\ and\ \bibinfo {author} {\bibfnamefont {V.}~\bibnamefont {Dyakonov}},\ }\bibfield  {title} {\bibinfo {title} {Quantifying spin defect density in hbn via raman and photoluminescence analysis},\ }\href {https://doi.org/10.1002/adfm.202517851} {\bibfield  {journal} {\bibinfo  {journal} {Advanced Functional Materials}\ }\textbf {\bibinfo {volume} {36}},\ \bibinfo {pages} {e17851} (\bibinfo {year} {2026})}\BibitemShut {NoStop}%
\bibitem [{\citenamefont {Weston}\ \emph {et~al.}(2018)\citenamefont {Weston}, \citenamefont {Wickramaratne}, \citenamefont {Mackoit}, \citenamefont {Alkauskas},\ and\ \citenamefont {Van~de Walle}}]{weston2018}%
  \BibitemOpen
  \bibfield  {author} {\bibinfo {author} {\bibfnamefont {L.}~\bibnamefont {Weston}}, \bibinfo {author} {\bibfnamefont {D.}~\bibnamefont {Wickramaratne}}, \bibinfo {author} {\bibfnamefont {M.}~\bibnamefont {Mackoit}}, \bibinfo {author} {\bibfnamefont {A.}~\bibnamefont {Alkauskas}},\ and\ \bibinfo {author} {\bibfnamefont {C.~G.}\ \bibnamefont {Van~de Walle}},\ }\bibfield  {title} {\bibinfo {title} {Native point defects and impurities in hexagonal boron nitride},\ }\href {https://doi.org/10.1103/PhysRevB.97.214104} {\bibfield  {journal} {\bibinfo  {journal} {Phys. Rev. B}\ }\textbf {\bibinfo {volume} {97}},\ \bibinfo {pages} {214104} (\bibinfo {year} {2018})}\BibitemShut {NoStop}%
\bibitem [{\citenamefont {Udvarhelyi}\ \emph {et~al.}(2023)\citenamefont {Udvarhelyi}, \citenamefont {Clua-Provost}, \citenamefont {Durand}, \citenamefont {Li}, \citenamefont {Edgar}, \citenamefont {Gil}, \citenamefont {Cassabois}, \citenamefont {Jacques},\ and\ \citenamefont {Gali}}]{Udvarhelyi2023}%
  \BibitemOpen
  \bibfield  {author} {\bibinfo {author} {\bibfnamefont {P.}~\bibnamefont {Udvarhelyi}}, \bibinfo {author} {\bibfnamefont {T.}~\bibnamefont {Clua-Provost}}, \bibinfo {author} {\bibfnamefont {A.}~\bibnamefont {Durand}}, \bibinfo {author} {\bibfnamefont {J.}~\bibnamefont {Li}}, \bibinfo {author} {\bibfnamefont {J.~H.}\ \bibnamefont {Edgar}}, \bibinfo {author} {\bibfnamefont {B.}~\bibnamefont {Gil}}, \bibinfo {author} {\bibfnamefont {G.}~\bibnamefont {Cassabois}}, \bibinfo {author} {\bibfnamefont {V.}~\bibnamefont {Jacques}},\ and\ \bibinfo {author} {\bibfnamefont {A.}~\bibnamefont {Gali}},\ }\bibfield  {title} {\bibinfo {title} {A planar defect spin sensor in a two-dimensional material susceptible to strain and electric fields},\ }\href {https://www.nature.com/articles/s41524-023-01111-7} {\bibfield  {journal} {\bibinfo  {journal} {npj Computational Materials}\ }\textbf {\bibinfo {volume} {9}},\ \bibinfo {pages} {150} (\bibinfo {year} {2023})}\BibitemShut {NoStop}%
\bibitem [{\citenamefont {Block}\ \emph {et~al.}(2021)\citenamefont {Block}, \citenamefont {Kobrin}, \citenamefont {Jarmola}, \citenamefont {Hsieh}, \citenamefont {Zu}, \citenamefont {Figueroa}, \citenamefont {Acosta}, \citenamefont {Minguzzi}, \citenamefont {Maze}, \citenamefont {Budker},\ and\ \citenamefont {Yao}}]{Block2021}%
  \BibitemOpen
  \bibfield  {author} {\bibinfo {author} {\bibfnamefont {M.}~\bibnamefont {Block}}, \bibinfo {author} {\bibfnamefont {B.}~\bibnamefont {Kobrin}}, \bibinfo {author} {\bibfnamefont {A.}~\bibnamefont {Jarmola}}, \bibinfo {author} {\bibfnamefont {S.}~\bibnamefont {Hsieh}}, \bibinfo {author} {\bibfnamefont {C.}~\bibnamefont {Zu}}, \bibinfo {author} {\bibfnamefont {N.}~\bibnamefont {Figueroa}}, \bibinfo {author} {\bibfnamefont {V.}~\bibnamefont {Acosta}}, \bibinfo {author} {\bibfnamefont {J.}~\bibnamefont {Minguzzi}}, \bibinfo {author} {\bibfnamefont {J.}~\bibnamefont {Maze}}, \bibinfo {author} {\bibfnamefont {D.}~\bibnamefont {Budker}},\ and\ \bibinfo {author} {\bibfnamefont {N.}~\bibnamefont {Yao}},\ }\bibfield  {title} {\bibinfo {title} {Optically enhanced electric field sensing using nitrogen-vacancy ensembles},\ }\href {https://doi.org/10.1103/PhysRevApplied.16.024024} {\bibfield  {journal} {\bibinfo  {journal} {Phys. Rev. Appl.}\ }\textbf {\bibinfo {volume} {16}},\ \bibinfo {pages} {024024} (\bibinfo {year}
  {2021})}\BibitemShut {NoStop}%
\bibitem [{\citenamefont {Mittiga}\ \emph {et~al.}(2018)\citenamefont {Mittiga}, \citenamefont {Hsieh}, \citenamefont {Zu}, \citenamefont {Kobrin}, \citenamefont {Machado}, \citenamefont {Bhattacharyya}, \citenamefont {Rui}, \citenamefont {Jarmola}, \citenamefont {Choi}, \citenamefont {Budker},\ and\ \citenamefont {Yao}}]{Mittiga2018}%
  \BibitemOpen
  \bibfield  {author} {\bibinfo {author} {\bibfnamefont {T.}~\bibnamefont {Mittiga}}, \bibinfo {author} {\bibfnamefont {S.}~\bibnamefont {Hsieh}}, \bibinfo {author} {\bibfnamefont {C.}~\bibnamefont {Zu}}, \bibinfo {author} {\bibfnamefont {B.}~\bibnamefont {Kobrin}}, \bibinfo {author} {\bibfnamefont {F.}~\bibnamefont {Machado}}, \bibinfo {author} {\bibfnamefont {P.}~\bibnamefont {Bhattacharyya}}, \bibinfo {author} {\bibfnamefont {N.~Z.}\ \bibnamefont {Rui}}, \bibinfo {author} {\bibfnamefont {A.}~\bibnamefont {Jarmola}}, \bibinfo {author} {\bibfnamefont {S.}~\bibnamefont {Choi}}, \bibinfo {author} {\bibfnamefont {D.}~\bibnamefont {Budker}},\ and\ \bibinfo {author} {\bibfnamefont {N.~Y.}\ \bibnamefont {Yao}},\ }\bibfield  {title} {\bibinfo {title} {Imaging the local charge environment of nitrogen-vacancy centers in diamond},\ }\href {https://doi.org/10.1103/PhysRevLett.121.246402} {\bibfield  {journal} {\bibinfo  {journal} {Phys. Rev. Lett.}\ }\textbf {\bibinfo {volume} {121}},\ \bibinfo {pages} {246402}
  (\bibinfo {year} {2018})}\BibitemShut {NoStop}%
\bibitem [{\citenamefont {Strand}\ \emph {et~al.}(2019)\citenamefont {Strand}, \citenamefont {Larcher},\ and\ \citenamefont {Shluger}}]{strand_properties_2019}%
  \BibitemOpen
  \bibfield  {author} {\bibinfo {author} {\bibfnamefont {J.}~\bibnamefont {Strand}}, \bibinfo {author} {\bibfnamefont {L.}~\bibnamefont {Larcher}},\ and\ \bibinfo {author} {\bibfnamefont {A.~L.}\ \bibnamefont {Shluger}},\ }\bibfield  {title} {\bibinfo {title} {Properties of intrinsic point defects and dimers in hexagonal boron nitride},\ }\href {https://doi.org/10.1088/1361-648X/ab4e5d} {\bibfield  {journal} {\bibinfo  {journal} {Journal of Physics: Condensed Matter}\ }\textbf {\bibinfo {volume} {32}},\ \bibinfo {pages} {055706} (\bibinfo {year} {2019})},\ \bibinfo {note} {publisher: IOP Publishing}\BibitemShut {NoStop}%
\bibitem [{\citenamefont {Lucchese}\ \emph {et~al.}(2010)\citenamefont {Lucchese}, \citenamefont {Stavale}, \citenamefont {Ferreira}, \citenamefont {Vilani}, \citenamefont {Moutinho}, \citenamefont {Capaz}, \citenamefont {Achete},\ and\ \citenamefont {Jorio}}]{LUCCHESE20101592}%
  \BibitemOpen
  \bibfield  {author} {\bibinfo {author} {\bibfnamefont {M.}~\bibnamefont {Lucchese}}, \bibinfo {author} {\bibfnamefont {F.}~\bibnamefont {Stavale}}, \bibinfo {author} {\bibfnamefont {E.~M.}\ \bibnamefont {Ferreira}}, \bibinfo {author} {\bibfnamefont {C.}~\bibnamefont {Vilani}}, \bibinfo {author} {\bibfnamefont {M.}~\bibnamefont {Moutinho}}, \bibinfo {author} {\bibfnamefont {R.~B.}\ \bibnamefont {Capaz}}, \bibinfo {author} {\bibfnamefont {C.}~\bibnamefont {Achete}},\ and\ \bibinfo {author} {\bibfnamefont {A.}~\bibnamefont {Jorio}},\ }\bibfield  {title} {\bibinfo {title} {Quantifying ion-induced defects and raman relaxation length in graphene},\ }\href {https://doi.org/https://doi.org/10.1016/j.carbon.2009.12.057} {\bibfield  {journal} {\bibinfo  {journal} {Carbon}\ }\textbf {\bibinfo {volume} {48}},\ \bibinfo {pages} {1592} (\bibinfo {year} {2010})}\BibitemShut {NoStop}%
\bibitem [{\citenamefont {Rizzato}\ \emph {et~al.}(2023)\citenamefont {Rizzato}, \citenamefont {Schalk}, \citenamefont {Mohr}, \citenamefont {Hermann}, \citenamefont {Leibold}, \citenamefont {Bruckmaier}, \citenamefont {Salvitti}, \citenamefont {Qian}, \citenamefont {Ji}, \citenamefont {Astakhov}, \citenamefont {Kentsch}, \citenamefont {Helm}, \citenamefont {Stier}, \citenamefont {Finley},\ and\ \citenamefont {Bucher}}]{Rizzato2023}%
  \BibitemOpen
  \bibfield  {author} {\bibinfo {author} {\bibfnamefont {R.}~\bibnamefont {Rizzato}}, \bibinfo {author} {\bibfnamefont {M.}~\bibnamefont {Schalk}}, \bibinfo {author} {\bibfnamefont {S.}~\bibnamefont {Mohr}}, \bibinfo {author} {\bibfnamefont {J.~C.}\ \bibnamefont {Hermann}}, \bibinfo {author} {\bibfnamefont {J.~P.}\ \bibnamefont {Leibold}}, \bibinfo {author} {\bibfnamefont {F.}~\bibnamefont {Bruckmaier}}, \bibinfo {author} {\bibfnamefont {G.}~\bibnamefont {Salvitti}}, \bibinfo {author} {\bibfnamefont {C.}~\bibnamefont {Qian}}, \bibinfo {author} {\bibfnamefont {P.}~\bibnamefont {Ji}}, \bibinfo {author} {\bibfnamefont {G.~V.}\ \bibnamefont {Astakhov}}, \bibinfo {author} {\bibfnamefont {U.}~\bibnamefont {Kentsch}}, \bibinfo {author} {\bibfnamefont {M.}~\bibnamefont {Helm}}, \bibinfo {author} {\bibfnamefont {A.~V.}\ \bibnamefont {Stier}}, \bibinfo {author} {\bibfnamefont {J.~J.}\ \bibnamefont {Finley}},\ and\ \bibinfo {author} {\bibfnamefont {D.~B.}\ \bibnamefont {Bucher}},\ }\bibfield  {title} {\bibinfo {title}
  {Extending the coherence of spin defects in hbn enables advanced qubit control and quantum sensing},\ }\href {https://doi.org/10.1038/s41467-023-40473-w} {\bibfield  {journal} {\bibinfo  {journal} {Nature Communications}\ }\textbf {\bibinfo {volume} {14}},\ \bibinfo {pages} {5089} (\bibinfo {year} {2023})}\BibitemShut {NoStop}%
\end{thebibliography}%


\providecommand{\noopsort}[1]{}\providecommand{\singleletter}[1]{#1}%
\begin{thebibliography}{32}%
\makeatletter
\providecommand \@ifxundefined [1]{%
 \@ifx{#1\undefined}
}%
\providecommand \@ifnum [1]{%
 \ifnum #1\expandafter \@firstoftwo
 \else \expandafter \@secondoftwo
 \fi
}%
\providecommand \@ifx [1]{%
 \ifx #1\expandafter \@firstoftwo
 \else \expandafter \@secondoftwo
 \fi
}%
\providecommand \natexlab [1]{#1}%
\providecommand \enquote  [1]{``#1''}%
\providecommand \bibnamefont  [1]{#1}%
\providecommand \bibfnamefont [1]{#1}%
\providecommand \citenamefont [1]{#1}%
\providecommand \href@noop [0]{\@secondoftwo}%
\providecommand \href [0]{\begingroup \@sanitize@url \@href}%
\providecommand \@href[1]{\@@startlink{#1}\@@href}%
\providecommand \@@href[1]{\endgroup#1\@@endlink}%
\providecommand \@sanitize@url [0]{\catcode `\\12\catcode `\$12\catcode `\&12\catcode `\#12\catcode `\^12\catcode `\_12\catcode `\%12\relax}%
\providecommand \@@startlink[1]{}%
\providecommand \@@endlink[0]{}%
\providecommand \url  [0]{\begingroup\@sanitize@url \@url }%
\providecommand \@url [1]{\endgroup\@href {#1}{\urlprefix }}%
\providecommand \urlprefix  [0]{URL }%
\providecommand \Eprint [0]{\href }%
\providecommand \doibase [0]{https://doi.org/}%
\providecommand \selectlanguage [0]{\@gobble}%
\providecommand \bibinfo  [0]{\@secondoftwo}%
\providecommand \bibfield  [0]{\@secondoftwo}%
\providecommand \translation [1]{[#1]}%
\providecommand \BibitemOpen [0]{}%
\providecommand \bibitemStop [0]{}%
\providecommand \bibitemNoStop [0]{.\EOS\space}%
\providecommand \EOS [0]{\spacefactor3000\relax}%
\providecommand \BibitemShut  [1]{\csname bibitem#1\endcsname}%
\let\auto@bib@innerbib\@empty
\bibitem [{\citenamefont {Lee}\ \emph {et~al.}(2025)\citenamefont {Lee}, \citenamefont {Liu}, \citenamefont {Zhang}, \citenamefont {Kim}, \citenamefont {Gong}, \citenamefont {Du}, \citenamefont {Pham}, \citenamefont {Poirier}, \citenamefont {Hao}, \citenamefont {Edgar}, \citenamefont {Kim}, \citenamefont {Zu}, \citenamefont {Davis},\ and\ \citenamefont {Yao}}]{Lee2025}%
  \BibitemOpen
  \bibfield  {author} {\bibinfo {author} {\bibfnamefont {W.}~\bibnamefont {Lee}}, \bibinfo {author} {\bibfnamefont {V.~S.}\ \bibnamefont {Liu}}, \bibinfo {author} {\bibfnamefont {Z.}~\bibnamefont {Zhang}}, \bibinfo {author} {\bibfnamefont {S.}~\bibnamefont {Kim}}, \bibinfo {author} {\bibfnamefont {R.}~\bibnamefont {Gong}}, \bibinfo {author} {\bibfnamefont {X.}~\bibnamefont {Du}}, \bibinfo {author} {\bibfnamefont {K.}~\bibnamefont {Pham}}, \bibinfo {author} {\bibfnamefont {T.}~\bibnamefont {Poirier}}, \bibinfo {author} {\bibfnamefont {Z.}~\bibnamefont {Hao}}, \bibinfo {author} {\bibfnamefont {J.~H.}\ \bibnamefont {Edgar}}, \bibinfo {author} {\bibfnamefont {P.}~\bibnamefont {Kim}}, \bibinfo {author} {\bibfnamefont {C.}~\bibnamefont {Zu}}, \bibinfo {author} {\bibfnamefont {E.~J.}\ \bibnamefont {Davis}},\ and\ \bibinfo {author} {\bibfnamefont {N.~Y.}\ \bibnamefont {Yao}},\ }\bibfield  {title} {\bibinfo {title} {Intrinsic high-fidelity spin polarization of charged vacancies in hexagonal boron nitride},\ }\href
  {https://doi.org/10.1103/PhysRevLett.134.096202} {\bibfield  {journal} {\bibinfo  {journal} {Phys. Rev. Lett.}\ }\textbf {\bibinfo {volume} {134}},\ \bibinfo {pages} {096202} (\bibinfo {year} {2025})}\BibitemShut {NoStop}%
\bibitem [{\citenamefont {Gong}\ \emph {et~al.}(2024)\citenamefont {Gong}, \citenamefont {Du}, \citenamefont {Janzen}, \citenamefont {Liu}, \citenamefont {Liu}, \citenamefont {He}, \citenamefont {Ye}, \citenamefont {Li}, \citenamefont {Yao}, \citenamefont {Edgar} \emph {et~al.}}]{gong2024}%
  \BibitemOpen
  \bibfield  {author} {\bibinfo {author} {\bibfnamefont {R.}~\bibnamefont {Gong}}, \bibinfo {author} {\bibfnamefont {X.}~\bibnamefont {Du}}, \bibinfo {author} {\bibfnamefont {E.}~\bibnamefont {Janzen}}, \bibinfo {author} {\bibfnamefont {V.}~\bibnamefont {Liu}}, \bibinfo {author} {\bibfnamefont {Z.}~\bibnamefont {Liu}}, \bibinfo {author} {\bibfnamefont {G.}~\bibnamefont {He}}, \bibinfo {author} {\bibfnamefont {B.}~\bibnamefont {Ye}}, \bibinfo {author} {\bibfnamefont {T.}~\bibnamefont {Li}}, \bibinfo {author} {\bibfnamefont {N.~Y.}\ \bibnamefont {Yao}}, \bibinfo {author} {\bibfnamefont {J.~H.}\ \bibnamefont {Edgar}}, \emph {et~al.},\ }\bibfield  {title} {\bibinfo {title} {Isotope engineering for spin defects in van der waals materials},\ }\href@noop {} {\bibfield  {journal} {\bibinfo  {journal} {Nature Communications}\ }\textbf {\bibinfo {volume} {15}},\ \bibinfo {pages} {104} (\bibinfo {year} {2024})}\BibitemShut {NoStop}%
\bibitem [{\citenamefont {Haykal}\ \emph {et~al.}(2022)\citenamefont {Haykal}, \citenamefont {Tanos}, \citenamefont {Minotto}, \citenamefont {Durand}, \citenamefont {Fabre}, \citenamefont {Li}, \citenamefont {Edgar}, \citenamefont {Ivady}, \citenamefont {Gali}, \citenamefont {Michel} \emph {et~al.}}]{haykal2022}%
  \BibitemOpen
  \bibfield  {author} {\bibinfo {author} {\bibfnamefont {A.}~\bibnamefont {Haykal}}, \bibinfo {author} {\bibfnamefont {R.}~\bibnamefont {Tanos}}, \bibinfo {author} {\bibfnamefont {N.}~\bibnamefont {Minotto}}, \bibinfo {author} {\bibfnamefont {A.}~\bibnamefont {Durand}}, \bibinfo {author} {\bibfnamefont {F.}~\bibnamefont {Fabre}}, \bibinfo {author} {\bibfnamefont {J.}~\bibnamefont {Li}}, \bibinfo {author} {\bibfnamefont {J.}~\bibnamefont {Edgar}}, \bibinfo {author} {\bibfnamefont {V.}~\bibnamefont {Ivady}}, \bibinfo {author} {\bibfnamefont {A.}~\bibnamefont {Gali}}, \bibinfo {author} {\bibfnamefont {T.}~\bibnamefont {Michel}}, \emph {et~al.},\ }\bibfield  {title} {\bibinfo {title} {Decoherence of vb- spin defects in monoisotopic hexagonal boron nitride},\ }\href {https://www.nature.com/articles/s41467-022-31743-0} {\bibfield  {journal} {\bibinfo  {journal} {Nature Communications}\ }\textbf {\bibinfo {volume} {13}},\ \bibinfo {pages} {4347} (\bibinfo {year} {2022})}\BibitemShut {NoStop}%
\bibitem [{\citenamefont {Liu}\ \emph {et~al.}(2018)\citenamefont {Liu}, \citenamefont {He}, \citenamefont {Xue}, \citenamefont {Li}, \citenamefont {Liu},\ and\ \citenamefont {Edgar}}]{liu2018}%
  \BibitemOpen
  \bibfield  {author} {\bibinfo {author} {\bibfnamefont {S.}~\bibnamefont {Liu}}, \bibinfo {author} {\bibfnamefont {R.}~\bibnamefont {He}}, \bibinfo {author} {\bibfnamefont {L.}~\bibnamefont {Xue}}, \bibinfo {author} {\bibfnamefont {J.}~\bibnamefont {Li}}, \bibinfo {author} {\bibfnamefont {B.}~\bibnamefont {Liu}},\ and\ \bibinfo {author} {\bibfnamefont {J.~H.}\ \bibnamefont {Edgar}},\ }\bibfield  {title} {\bibinfo {title} {Single crystal growth of millimeter-sized monoisotopic hexagonal boron nitride},\ }\href {https://doi.org/10.1021/acs.chemmater.8b02589} {\bibfield  {journal} {\bibinfo  {journal} {Chemistry of materials}\ }\textbf {\bibinfo {volume} {30}},\ \bibinfo {pages} {6222} (\bibinfo {year} {2018})}\BibitemShut {NoStop}%
\bibitem [{\citenamefont {Janzen}\ \emph {et~al.}(2024)\citenamefont {Janzen}, \citenamefont {Schutte}, \citenamefont {Plo}, \citenamefont {Rousseau}, \citenamefont {Michel}, \citenamefont {Desrat}, \citenamefont {Valvin}, \citenamefont {Jacques}, \citenamefont {Cassabois}, \citenamefont {Gil} \emph {et~al.}}]{janzen2024}%
  \BibitemOpen
  \bibfield  {author} {\bibinfo {author} {\bibfnamefont {E.}~\bibnamefont {Janzen}}, \bibinfo {author} {\bibfnamefont {H.}~\bibnamefont {Schutte}}, \bibinfo {author} {\bibfnamefont {J.}~\bibnamefont {Plo}}, \bibinfo {author} {\bibfnamefont {A.}~\bibnamefont {Rousseau}}, \bibinfo {author} {\bibfnamefont {T.}~\bibnamefont {Michel}}, \bibinfo {author} {\bibfnamefont {W.}~\bibnamefont {Desrat}}, \bibinfo {author} {\bibfnamefont {P.}~\bibnamefont {Valvin}}, \bibinfo {author} {\bibfnamefont {V.}~\bibnamefont {Jacques}}, \bibinfo {author} {\bibfnamefont {G.}~\bibnamefont {Cassabois}}, \bibinfo {author} {\bibfnamefont {B.}~\bibnamefont {Gil}}, \emph {et~al.},\ }\bibfield  {title} {\bibinfo {title} {Boron and nitrogen isotope effects on hexagonal boron nitride properties},\ }\href {https://doi.org/10.1002/adma.202306033} {\bibfield  {journal} {\bibinfo  {journal} {Advanced Materials}\ }\textbf {\bibinfo {volume} {36}},\ \bibinfo {pages} {2306033} (\bibinfo {year} {2024})}\BibitemShut {NoStop}%
\bibitem [{\citenamefont {Li}\ \emph {et~al.}(2021)\citenamefont {Li}, \citenamefont {Glaser}, \citenamefont {Elias}, \citenamefont {Ye}, \citenamefont {Evans}, \citenamefont {Xue}, \citenamefont {Liu}, \citenamefont {Cassabois}, \citenamefont {Gil}, \citenamefont {Valvin}, \citenamefont {Pelini}, \citenamefont {Yeats}, \citenamefont {He}, \citenamefont {Liu},\ and\ \citenamefont {Edgar}}]{Li2021}%
  \BibitemOpen
  \bibfield  {author} {\bibinfo {author} {\bibfnamefont {J.}~\bibnamefont {Li}}, \bibinfo {author} {\bibfnamefont {E.~R.}\ \bibnamefont {Glaser}}, \bibinfo {author} {\bibfnamefont {C.}~\bibnamefont {Elias}}, \bibinfo {author} {\bibfnamefont {G.}~\bibnamefont {Ye}}, \bibinfo {author} {\bibfnamefont {D.}~\bibnamefont {Evans}}, \bibinfo {author} {\bibfnamefont {L.}~\bibnamefont {Xue}}, \bibinfo {author} {\bibfnamefont {S.}~\bibnamefont {Liu}}, \bibinfo {author} {\bibfnamefont {G.}~\bibnamefont {Cassabois}}, \bibinfo {author} {\bibfnamefont {B.}~\bibnamefont {Gil}}, \bibinfo {author} {\bibfnamefont {P.}~\bibnamefont {Valvin}}, \bibinfo {author} {\bibfnamefont {T.}~\bibnamefont {Pelini}}, \bibinfo {author} {\bibfnamefont {A.~L.}\ \bibnamefont {Yeats}}, \bibinfo {author} {\bibfnamefont {R.}~\bibnamefont {He}}, \bibinfo {author} {\bibfnamefont {B.}~\bibnamefont {Liu}},\ and\ \bibinfo {author} {\bibfnamefont {J.~H.}\ \bibnamefont {Edgar}},\ }\bibfield  {title} {\bibinfo {title} {Defect engineering of monoisotopic
  hexagonal boron nitride crystals via neutron transmutation doping},\ }\href {https://doi.org/10.1021/acs.chemmater.1c02849} {\bibfield  {journal} {\bibinfo  {journal} {Chemistry of Materials}\ }\textbf {\bibinfo {volume} {33}},\ \bibinfo {pages} {9231} (\bibinfo {year} {2021})}\BibitemShut {NoStop}%
\bibitem [{\citenamefont {Gong}\ \emph {et~al.}(2023)\citenamefont {Gong}, \citenamefont {He}, \citenamefont {Gao}, \citenamefont {Ju}, \citenamefont {Liu}, \citenamefont {Ye}, \citenamefont {Henriksen}, \citenamefont {Li},\ and\ \citenamefont {Zu}}]{gong2023}%
  \BibitemOpen
  \bibfield  {author} {\bibinfo {author} {\bibfnamefont {R.}~\bibnamefont {Gong}}, \bibinfo {author} {\bibfnamefont {G.}~\bibnamefont {He}}, \bibinfo {author} {\bibfnamefont {X.}~\bibnamefont {Gao}}, \bibinfo {author} {\bibfnamefont {P.}~\bibnamefont {Ju}}, \bibinfo {author} {\bibfnamefont {Z.}~\bibnamefont {Liu}}, \bibinfo {author} {\bibfnamefont {B.}~\bibnamefont {Ye}}, \bibinfo {author} {\bibfnamefont {E.~A.}\ \bibnamefont {Henriksen}}, \bibinfo {author} {\bibfnamefont {T.}~\bibnamefont {Li}},\ and\ \bibinfo {author} {\bibfnamefont {C.}~\bibnamefont {Zu}},\ }\bibfield  {title} {\bibinfo {title} {Coherent dynamics of strongly interacting electronic spin defects in hexagonal boron nitride},\ }\href {https://www.nature.com/articles/s41467-023-39115-y} {\bibfield  {journal} {\bibinfo  {journal} {Nature Communications}\ }\textbf {\bibinfo {volume} {14}},\ \bibinfo {pages} {3299} (\bibinfo {year} {2023})}\BibitemShut {NoStop}%
\bibitem [{\citenamefont {Choi}\ \emph {et~al.}(2020)\citenamefont {Choi}, \citenamefont {Zhou}, \citenamefont {Knowles}, \citenamefont {Landig}, \citenamefont {Choi},\ and\ \citenamefont {Lukin}}]{choi2020}%
  \BibitemOpen
  \bibfield  {author} {\bibinfo {author} {\bibfnamefont {J.}~\bibnamefont {Choi}}, \bibinfo {author} {\bibfnamefont {H.}~\bibnamefont {Zhou}}, \bibinfo {author} {\bibfnamefont {H.~S.}\ \bibnamefont {Knowles}}, \bibinfo {author} {\bibfnamefont {R.}~\bibnamefont {Landig}}, \bibinfo {author} {\bibfnamefont {S.}~\bibnamefont {Choi}},\ and\ \bibinfo {author} {\bibfnamefont {M.~D.}\ \bibnamefont {Lukin}},\ }\bibfield  {title} {\bibinfo {title} {Robust dynamic hamiltonian engineering of many-body spin systems},\ }\href {https://doi.org/10.1103/PhysRevX.10.031002} {\bibfield  {journal} {\bibinfo  {journal} {Phys. Rev. X}\ }\textbf {\bibinfo {volume} {10}},\ \bibinfo {pages} {031002} (\bibinfo {year} {2020})}\BibitemShut {NoStop}%
\bibitem [{\citenamefont {Zhou}\ \emph {et~al.}(2020)\citenamefont {Zhou}, \citenamefont {Choi}, \citenamefont {Choi}, \citenamefont {Landig}, \citenamefont {Douglas}, \citenamefont {Isoya}, \citenamefont {Jelezko}, \citenamefont {Onoda}, \citenamefont {Sumiya}, \citenamefont {Cappellaro}, \citenamefont {Knowles}, \citenamefont {Park},\ and\ \citenamefont {Lukin}}]{Zhou2020}%
  \BibitemOpen
  \bibfield  {author} {\bibinfo {author} {\bibfnamefont {H.}~\bibnamefont {Zhou}}, \bibinfo {author} {\bibfnamefont {J.}~\bibnamefont {Choi}}, \bibinfo {author} {\bibfnamefont {S.}~\bibnamefont {Choi}}, \bibinfo {author} {\bibfnamefont {R.}~\bibnamefont {Landig}}, \bibinfo {author} {\bibfnamefont {A.~M.}\ \bibnamefont {Douglas}}, \bibinfo {author} {\bibfnamefont {J.}~\bibnamefont {Isoya}}, \bibinfo {author} {\bibfnamefont {F.}~\bibnamefont {Jelezko}}, \bibinfo {author} {\bibfnamefont {S.}~\bibnamefont {Onoda}}, \bibinfo {author} {\bibfnamefont {H.}~\bibnamefont {Sumiya}}, \bibinfo {author} {\bibfnamefont {P.}~\bibnamefont {Cappellaro}}, \bibinfo {author} {\bibfnamefont {H.~S.}\ \bibnamefont {Knowles}}, \bibinfo {author} {\bibfnamefont {H.}~\bibnamefont {Park}},\ and\ \bibinfo {author} {\bibfnamefont {M.~D.}\ \bibnamefont {Lukin}},\ }\bibfield  {title} {\bibinfo {title} {Quantum metrology with strongly interacting spin systems},\ }\href {https://doi.org/10.1103/PhysRevX.10.031003} {\bibfield  {journal}
  {\bibinfo  {journal} {Phys. Rev. X}\ }\textbf {\bibinfo {volume} {10}},\ \bibinfo {pages} {031003} (\bibinfo {year} {2020})}\BibitemShut {NoStop}%
\bibitem [{\citenamefont {Wu}\ \emph {et~al.}(2025)\citenamefont {Wu}, \citenamefont {Davis}, \citenamefont {Hughes}, \citenamefont {Ye}, \citenamefont {Wang}, \citenamefont {Kufel}, \citenamefont {Ono}, \citenamefont {Meynell}, \citenamefont {Block}, \citenamefont {Liu}, \citenamefont {Yang}, \citenamefont {Bleszynski~Jayich},\ and\ \citenamefont {Yao}}]{Wu2025}%
  \BibitemOpen
  \bibfield  {author} {\bibinfo {author} {\bibfnamefont {W.}~\bibnamefont {Wu}}, \bibinfo {author} {\bibfnamefont {E.~J.}\ \bibnamefont {Davis}}, \bibinfo {author} {\bibfnamefont {L.~B.}\ \bibnamefont {Hughes}}, \bibinfo {author} {\bibfnamefont {B.}~\bibnamefont {Ye}}, \bibinfo {author} {\bibfnamefont {Z.}~\bibnamefont {Wang}}, \bibinfo {author} {\bibfnamefont {D.}~\bibnamefont {Kufel}}, \bibinfo {author} {\bibfnamefont {T.}~\bibnamefont {Ono}}, \bibinfo {author} {\bibfnamefont {S.~A.}\ \bibnamefont {Meynell}}, \bibinfo {author} {\bibfnamefont {M.}~\bibnamefont {Block}}, \bibinfo {author} {\bibfnamefont {C.}~\bibnamefont {Liu}}, \bibinfo {author} {\bibfnamefont {H.}~\bibnamefont {Yang}}, \bibinfo {author} {\bibfnamefont {A.~C.}\ \bibnamefont {Bleszynski~Jayich}},\ and\ \bibinfo {author} {\bibfnamefont {N.~Y.}\ \bibnamefont {Yao}},\ }\bibfield  {title} {\bibinfo {title} {Spin squeezing in an ensemble of nitrogen--vacancy centres in diamond},\ }\href {https://doi.org/10.1038/s41586-025-09524-8} {\bibfield
  {journal} {\bibinfo  {journal} {Nature}\ }\textbf {\bibinfo {volume} {646}},\ \bibinfo {pages} {74} (\bibinfo {year} {2025})}\BibitemShut {NoStop}%
\bibitem [{\citenamefont {Kaplan-Lipkin}\ \emph {et~al.}(2025)\citenamefont {Kaplan-Lipkin}, \citenamefont {Crowley}, \citenamefont {Hallén}, \citenamefont {Wang}, \citenamefont {Wu}, \citenamefont {Chern}, \citenamefont {Laumann}, \citenamefont {Pollet},\ and\ \citenamefont {Yao}}]{Avi2025}%
  \BibitemOpen
  \bibfield  {author} {\bibinfo {author} {\bibfnamefont {A.}~\bibnamefont {Kaplan-Lipkin}}, \bibinfo {author} {\bibfnamefont {P.~J.~D.}\ \bibnamefont {Crowley}}, \bibinfo {author} {\bibfnamefont {J.~N.}\ \bibnamefont {Hallén}}, \bibinfo {author} {\bibfnamefont {Z.}~\bibnamefont {Wang}}, \bibinfo {author} {\bibfnamefont {W.}~\bibnamefont {Wu}}, \bibinfo {author} {\bibfnamefont {S.}~\bibnamefont {Chern}}, \bibinfo {author} {\bibfnamefont {C.~R.}\ \bibnamefont {Laumann}}, \bibinfo {author} {\bibfnamefont {L.}~\bibnamefont {Pollet}},\ and\ \bibinfo {author} {\bibfnamefont {N.~Y.}\ \bibnamefont {Yao}},\ }\href {https://arxiv.org/abs/2512.19781} {\bibinfo {title} {Theory of scalable spin squeezing with disordered quantum dipoles}} (\bibinfo {year} {2025}),\ \Eprint {https://arxiv.org/abs/2512.19781} {arXiv:2512.19781 [quant-ph]} \BibitemShut {NoStop}%
\bibitem [{\citenamefont {Braemer}\ \emph {et~al.}(2024)\citenamefont {Braemer}, \citenamefont {Vahedi},\ and\ \citenamefont {G\"arttner}}]{Braemer2024}%
  \BibitemOpen
  \bibfield  {author} {\bibinfo {author} {\bibfnamefont {A.}~\bibnamefont {Braemer}}, \bibinfo {author} {\bibfnamefont {J.}~\bibnamefont {Vahedi}},\ and\ \bibinfo {author} {\bibfnamefont {M.}~\bibnamefont {G\"arttner}},\ }\bibfield  {title} {\bibinfo {title} {Cluster truncated wigner approximation for bond-disordered heisenberg spin models},\ }\href {https://doi.org/10.1103/PhysRevB.110.054204} {\bibfield  {journal} {\bibinfo  {journal} {Phys. Rev. B}\ }\textbf {\bibinfo {volume} {110}},\ \bibinfo {pages} {054204} (\bibinfo {year} {2024})}\BibitemShut {NoStop}%
\bibitem [{\citenamefont {Schachenmayer}\ \emph {et~al.}(2015)\citenamefont {Schachenmayer}, \citenamefont {Pikovski},\ and\ \citenamefont {Rey}}]{Schachenmayer2015}%
  \BibitemOpen
  \bibfield  {author} {\bibinfo {author} {\bibfnamefont {J.}~\bibnamefont {Schachenmayer}}, \bibinfo {author} {\bibfnamefont {A.}~\bibnamefont {Pikovski}},\ and\ \bibinfo {author} {\bibfnamefont {A.~M.}\ \bibnamefont {Rey}},\ }\bibfield  {title} {\bibinfo {title} {Many-body quantum spin dynamics with monte carlo trajectories on a discrete phase space},\ }\href {https://doi.org/10.1103/PhysRevX.5.011022} {\bibfield  {journal} {\bibinfo  {journal} {Phys. Rev. X}\ }\textbf {\bibinfo {volume} {5}},\ \bibinfo {pages} {011022} (\bibinfo {year} {2015})}\BibitemShut {NoStop}%
\bibitem [{\citenamefont {Wurtz}\ \emph {et~al.}(2018)\citenamefont {Wurtz}, \citenamefont {Polkovnikov},\ and\ \citenamefont {Sels}}]{WURTZ2018341}%
  \BibitemOpen
  \bibfield  {author} {\bibinfo {author} {\bibfnamefont {J.}~\bibnamefont {Wurtz}}, \bibinfo {author} {\bibfnamefont {A.}~\bibnamefont {Polkovnikov}},\ and\ \bibinfo {author} {\bibfnamefont {D.}~\bibnamefont {Sels}},\ }\bibfield  {title} {\bibinfo {title} {Cluster truncated wigner approximation in strongly interacting systems},\ }\href {https://doi.org/https://doi.org/10.1016/j.aop.2018.06.001} {\bibfield  {journal} {\bibinfo  {journal} {Annals of Physics}\ }\textbf {\bibinfo {volume} {395}},\ \bibinfo {pages} {341} (\bibinfo {year} {2018})}\BibitemShut {NoStop}%
\bibitem [{\citenamefont {Carbone}\ \emph {et~al.}(2025)\citenamefont {Carbone}, \citenamefont {Breev}, \citenamefont {Figueiredo}, \citenamefont {Kretschmer}, \citenamefont {Geilen}, \citenamefont {Ben~Mhenni}, \citenamefont {Arceri}, \citenamefont {Krasheninnikov}, \citenamefont {Wubs}, \citenamefont {Holleitner}, \citenamefont {Huck}, \citenamefont {Kastl},\ and\ \citenamefont {Stenger}}]{carbone2025}%
  \BibitemOpen
  \bibfield  {author} {\bibinfo {author} {\bibfnamefont {A.}~\bibnamefont {Carbone}}, \bibinfo {author} {\bibfnamefont {I.~D.}\ \bibnamefont {Breev}}, \bibinfo {author} {\bibfnamefont {J.}~\bibnamefont {Figueiredo}}, \bibinfo {author} {\bibfnamefont {S.}~\bibnamefont {Kretschmer}}, \bibinfo {author} {\bibfnamefont {L.}~\bibnamefont {Geilen}}, \bibinfo {author} {\bibfnamefont {A.}~\bibnamefont {Ben~Mhenni}}, \bibinfo {author} {\bibfnamefont {J.}~\bibnamefont {Arceri}}, \bibinfo {author} {\bibfnamefont {A.~V.}\ \bibnamefont {Krasheninnikov}}, \bibinfo {author} {\bibfnamefont {M.}~\bibnamefont {Wubs}}, \bibinfo {author} {\bibfnamefont {A.~W.}\ \bibnamefont {Holleitner}}, \bibinfo {author} {\bibfnamefont {A.}~\bibnamefont {Huck}}, \bibinfo {author} {\bibfnamefont {C.}~\bibnamefont {Kastl}},\ and\ \bibinfo {author} {\bibfnamefont {N.}~\bibnamefont {Stenger}},\ }\bibfield  {title} {\bibinfo {title} {Quantifying the creation of negatively charged boron vacancies in he-ion irradiated hexagonal boron nitride},\ }\href
  {https://doi.org/10.1103/PhysRevMaterials.9.056203} {\bibfield  {journal} {\bibinfo  {journal} {Phys. Rev. Mater.}\ }\textbf {\bibinfo {volume} {9}},\ \bibinfo {pages} {056203} (\bibinfo {year} {2025})}\BibitemShut {NoStop}%
\bibitem [{\citenamefont {Melendez}\ \emph {et~al.}(2026)\citenamefont {Melendez}, \citenamefont {Gong}, \citenamefont {He}, \citenamefont {Wang}, \citenamefont {Wu}, \citenamefont {Poirier}, \citenamefont {Randolph}, \citenamefont {Ghosh}, \citenamefont {Liang}, \citenamefont {Jesse}, \citenamefont {Li}, \citenamefont {Damron}, \citenamefont {Lawrie}, \citenamefont {Edgar}, \citenamefont {Vlassiouk}, \citenamefont {Zu},\ and\ \citenamefont {Zhao}}]{Melendez2026}%
  \BibitemOpen
  \bibfield  {author} {\bibinfo {author} {\bibfnamefont {A.~L.}\ \bibnamefont {Melendez}}, \bibinfo {author} {\bibfnamefont {R.}~\bibnamefont {Gong}}, \bibinfo {author} {\bibfnamefont {G.}~\bibnamefont {He}}, \bibinfo {author} {\bibfnamefont {Y.}~\bibnamefont {Wang}}, \bibinfo {author} {\bibfnamefont {Y.-C.}\ \bibnamefont {Wu}}, \bibinfo {author} {\bibfnamefont {T.}~\bibnamefont {Poirier}}, \bibinfo {author} {\bibfnamefont {S.}~\bibnamefont {Randolph}}, \bibinfo {author} {\bibfnamefont {S.}~\bibnamefont {Ghosh}}, \bibinfo {author} {\bibfnamefont {L.}~\bibnamefont {Liang}}, \bibinfo {author} {\bibfnamefont {S.}~\bibnamefont {Jesse}}, \bibinfo {author} {\bibfnamefont {A.-P.}\ \bibnamefont {Li}}, \bibinfo {author} {\bibfnamefont {J.~T.}\ \bibnamefont {Damron}}, \bibinfo {author} {\bibfnamefont {B.~J.}\ \bibnamefont {Lawrie}}, \bibinfo {author} {\bibfnamefont {J.~H.}\ \bibnamefont {Edgar}}, \bibinfo {author} {\bibfnamefont {I.~V.}\ \bibnamefont {Vlassiouk}}, \bibinfo {author} {\bibfnamefont {C.}~\bibnamefont
  {Zu}},\ and\ \bibinfo {author} {\bibfnamefont {H.}~\bibnamefont {Zhao}},\ }\bibfield  {title} {\bibinfo {title} {Probing boron vacancy defects in hbn via single spin relaxometry},\ }\href {https://doi.org/10.1038/s41467-026-70545-6} {\bibfield  {journal} {\bibinfo  {journal} {Nature Communications}\ }\textbf {\bibinfo {volume} {17}},\ \bibinfo {pages} {3718} (\bibinfo {year} {2026})}\BibitemShut {NoStop}%
\bibitem [{\citenamefont {Iv{\'a}dy}\ \emph {et~al.}(2020)\citenamefont {Iv{\'a}dy}, \citenamefont {Barcza}, \citenamefont {Thiering}, \citenamefont {Li}, \citenamefont {Hamdi}, \citenamefont {Chou}, \citenamefont {Legeza},\ and\ \citenamefont {Gali}}]{ivady2020}%
  \BibitemOpen
  \bibfield  {author} {\bibinfo {author} {\bibfnamefont {V.}~\bibnamefont {Iv{\'a}dy}}, \bibinfo {author} {\bibfnamefont {G.}~\bibnamefont {Barcza}}, \bibinfo {author} {\bibfnamefont {G.}~\bibnamefont {Thiering}}, \bibinfo {author} {\bibfnamefont {S.}~\bibnamefont {Li}}, \bibinfo {author} {\bibfnamefont {H.}~\bibnamefont {Hamdi}}, \bibinfo {author} {\bibfnamefont {J.-P.}\ \bibnamefont {Chou}}, \bibinfo {author} {\bibfnamefont {{\"O}.}~\bibnamefont {Legeza}},\ and\ \bibinfo {author} {\bibfnamefont {A.}~\bibnamefont {Gali}},\ }\bibfield  {title} {\bibinfo {title} {Ab initio theory of the negatively charged boron vacancy qubit in hexagonal boron nitride},\ }\href {https://www.nature.com/articles/s41524-020-0305-x} {\bibfield  {journal} {\bibinfo  {journal} {npj Computational Materials}\ }\textbf {\bibinfo {volume} {6}},\ \bibinfo {pages} {41} (\bibinfo {year} {2020})}\BibitemShut {NoStop}%
\bibitem [{\citenamefont {Durand}\ \emph {et~al.}(2023)\citenamefont {Durand}, \citenamefont {Clua-Provost}, \citenamefont {Fabre}, \citenamefont {Kumar}, \citenamefont {Li}, \citenamefont {Edgar}, \citenamefont {Udvarhelyi}, \citenamefont {Gali}, \citenamefont {Marie}, \citenamefont {Robert}, \citenamefont {G\'erard}, \citenamefont {Gil}, \citenamefont {Cassabois},\ and\ \citenamefont {Jacques}}]{Durand2023}%
  \BibitemOpen
  \bibfield  {author} {\bibinfo {author} {\bibfnamefont {A.}~\bibnamefont {Durand}}, \bibinfo {author} {\bibfnamefont {T.}~\bibnamefont {Clua-Provost}}, \bibinfo {author} {\bibfnamefont {F.}~\bibnamefont {Fabre}}, \bibinfo {author} {\bibfnamefont {P.}~\bibnamefont {Kumar}}, \bibinfo {author} {\bibfnamefont {J.}~\bibnamefont {Li}}, \bibinfo {author} {\bibfnamefont {J.~H.}\ \bibnamefont {Edgar}}, \bibinfo {author} {\bibfnamefont {P.}~\bibnamefont {Udvarhelyi}}, \bibinfo {author} {\bibfnamefont {A.}~\bibnamefont {Gali}}, \bibinfo {author} {\bibfnamefont {X.}~\bibnamefont {Marie}}, \bibinfo {author} {\bibfnamefont {C.}~\bibnamefont {Robert}}, \bibinfo {author} {\bibfnamefont {J.~M.}\ \bibnamefont {G\'erard}}, \bibinfo {author} {\bibfnamefont {B.}~\bibnamefont {Gil}}, \bibinfo {author} {\bibfnamefont {G.}~\bibnamefont {Cassabois}},\ and\ \bibinfo {author} {\bibfnamefont {V.}~\bibnamefont {Jacques}},\ }\bibfield  {title} {\bibinfo {title} {Optically active spin defects in few-layer thick hexagonal boron nitride},\
  }\href {https://doi.org/10.1103/PhysRevLett.131.116902} {\bibfield  {journal} {\bibinfo  {journal} {Phys. Rev. Lett.}\ }\textbf {\bibinfo {volume} {131}},\ \bibinfo {pages} {116902} (\bibinfo {year} {2023})}\BibitemShut {NoStop}%
\bibitem [{\citenamefont {Sun}\ \emph {et~al.}(2025)\citenamefont {Sun}, \citenamefont {Yu}, \citenamefont {Zhou}, \citenamefont {Ye}, \citenamefont {Wang}, \citenamefont {Liu}, \citenamefont {Guo}, \citenamefont {Liu}, \citenamefont {Huang}, \citenamefont {Wang}, \citenamefont {Shi}, \citenamefont {Xia},\ and\ \citenamefont {Wang}}]{Sun2025}%
  \BibitemOpen
  \bibfield  {author} {\bibinfo {author} {\bibfnamefont {H.}~\bibnamefont {Sun}}, \bibinfo {author} {\bibfnamefont {P.}~\bibnamefont {Yu}}, \bibinfo {author} {\bibfnamefont {X.}~\bibnamefont {Zhou}}, \bibinfo {author} {\bibfnamefont {X.}~\bibnamefont {Ye}}, \bibinfo {author} {\bibfnamefont {M.}~\bibnamefont {Wang}}, \bibinfo {author} {\bibfnamefont {Z.}~\bibnamefont {Liu}}, \bibinfo {author} {\bibfnamefont {Y.}~\bibnamefont {Guo}}, \bibinfo {author} {\bibfnamefont {W.}~\bibnamefont {Liu}}, \bibinfo {author} {\bibfnamefont {Y.}~\bibnamefont {Huang}}, \bibinfo {author} {\bibfnamefont {P.}~\bibnamefont {Wang}}, \bibinfo {author} {\bibfnamefont {F.}~\bibnamefont {Shi}}, \bibinfo {author} {\bibfnamefont {K.}~\bibnamefont {Xia}},\ and\ \bibinfo {author} {\bibfnamefont {Y.}~\bibnamefont {Wang}},\ }\bibfield  {title} {\bibinfo {title} {Room-temperature hybrid 2d-3d quantum spin system for enhanced magnetic sensing and many-body dynamics},\ }\href {https://doi.org/10.1038/s41534-025-01152-4} {\bibfield  {journal}
  {\bibinfo  {journal} {npj Quantum Information}\ }\textbf {\bibinfo {volume} {12}},\ \bibinfo {pages} {10} (\bibinfo {year} {2025})}\BibitemShut {NoStop}%
\bibitem [{\citenamefont {Patra}\ \emph {et~al.}(2026)\citenamefont {Patra}, \citenamefont {Konrad}, \citenamefont {Sperlich}, \citenamefont {Biktagirov}, \citenamefont {Schmidt}, \citenamefont {Spencer}, \citenamefont {Aharonovich}, \citenamefont {Höfling},\ and\ \citenamefont {Dyakonov}}]{Patra2026}%
  \BibitemOpen
  \bibfield  {author} {\bibinfo {author} {\bibfnamefont {A.}~\bibnamefont {Patra}}, \bibinfo {author} {\bibfnamefont {P.}~\bibnamefont {Konrad}}, \bibinfo {author} {\bibfnamefont {A.}~\bibnamefont {Sperlich}}, \bibinfo {author} {\bibfnamefont {T.}~\bibnamefont {Biktagirov}}, \bibinfo {author} {\bibfnamefont {W.~G.}\ \bibnamefont {Schmidt}}, \bibinfo {author} {\bibfnamefont {L.}~\bibnamefont {Spencer}}, \bibinfo {author} {\bibfnamefont {I.}~\bibnamefont {Aharonovich}}, \bibinfo {author} {\bibfnamefont {S.}~\bibnamefont {Höfling}},\ and\ \bibinfo {author} {\bibfnamefont {V.}~\bibnamefont {Dyakonov}},\ }\bibfield  {title} {\bibinfo {title} {Quantifying spin defect density in hbn via raman and photoluminescence analysis},\ }\href {https://doi.org/10.1002/adfm.202517851} {\bibfield  {journal} {\bibinfo  {journal} {Advanced Functional Materials}\ }\textbf {\bibinfo {volume} {36}},\ \bibinfo {pages} {e17851} (\bibinfo {year} {2026})}\BibitemShut {NoStop}%
\bibitem [{\citenamefont {Clua-Provost}\ \emph {et~al.}(2023)\citenamefont {Clua-Provost}, \citenamefont {Durand}, \citenamefont {Mu}, \citenamefont {Rastoin}, \citenamefont {Frauni{\'e}}, \citenamefont {Janzen}, \citenamefont {Schutte}, \citenamefont {Edgar}, \citenamefont {Seine}, \citenamefont {Claverie}, \citenamefont {Marie}, \citenamefont {Robert}, \citenamefont {Gil}, \citenamefont {Cassabois},\ and\ \citenamefont {Jacques}}]{clua2023}%
  \BibitemOpen
  \bibfield  {author} {\bibinfo {author} {\bibfnamefont {T.}~\bibnamefont {Clua-Provost}}, \bibinfo {author} {\bibfnamefont {A.}~\bibnamefont {Durand}}, \bibinfo {author} {\bibfnamefont {Z.}~\bibnamefont {Mu}}, \bibinfo {author} {\bibfnamefont {T.}~\bibnamefont {Rastoin}}, \bibinfo {author} {\bibfnamefont {J.}~\bibnamefont {Frauni{\'e}}}, \bibinfo {author} {\bibfnamefont {E.}~\bibnamefont {Janzen}}, \bibinfo {author} {\bibfnamefont {H.}~\bibnamefont {Schutte}}, \bibinfo {author} {\bibfnamefont {J.~H.}\ \bibnamefont {Edgar}}, \bibinfo {author} {\bibfnamefont {G.}~\bibnamefont {Seine}}, \bibinfo {author} {\bibfnamefont {A.}~\bibnamefont {Claverie}}, \bibinfo {author} {\bibfnamefont {X.}~\bibnamefont {Marie}}, \bibinfo {author} {\bibfnamefont {C.}~\bibnamefont {Robert}}, \bibinfo {author} {\bibfnamefont {B.}~\bibnamefont {Gil}}, \bibinfo {author} {\bibfnamefont {G.}~\bibnamefont {Cassabois}},\ and\ \bibinfo {author} {\bibfnamefont {V.}~\bibnamefont {Jacques}},\ }\bibfield  {title} {\bibinfo {title} {Isotopic
  control of the boron-vacancy spin defect in hexagonal boron nitride},\ }\href {https://journals.aps.org/prl/abstract/10.1103/PhysRevLett.131.126901} {\bibfield  {journal} {\bibinfo  {journal} {Physical Review Letters}\ }\textbf {\bibinfo {volume} {131}},\ \bibinfo {pages} {126901} (\bibinfo {year} {2023})}\BibitemShut {NoStop}%
\bibitem [{\citenamefont {Weston}\ \emph {et~al.}(2018)\citenamefont {Weston}, \citenamefont {Wickramaratne}, \citenamefont {Mackoit}, \citenamefont {Alkauskas},\ and\ \citenamefont {Van~de Walle}}]{Weston2018}%
  \BibitemOpen
  \bibfield  {author} {\bibinfo {author} {\bibfnamefont {L.}~\bibnamefont {Weston}}, \bibinfo {author} {\bibfnamefont {D.}~\bibnamefont {Wickramaratne}}, \bibinfo {author} {\bibfnamefont {M.}~\bibnamefont {Mackoit}}, \bibinfo {author} {\bibfnamefont {A.}~\bibnamefont {Alkauskas}},\ and\ \bibinfo {author} {\bibfnamefont {C.~G.}\ \bibnamefont {Van~de Walle}},\ }\bibfield  {title} {\bibinfo {title} {Native point defects and impurities in hexagonal boron nitride},\ }\href {https://doi.org/10.1103/PhysRevB.97.214104} {\bibfield  {journal} {\bibinfo  {journal} {Phys. Rev. B}\ }\textbf {\bibinfo {volume} {97}},\ \bibinfo {pages} {214104} (\bibinfo {year} {2018})}\BibitemShut {NoStop}%
\bibitem [{\citenamefont {Udvarhelyi}\ \emph {et~al.}(2023)\citenamefont {Udvarhelyi}, \citenamefont {Clua-Provost}, \citenamefont {Durand}, \citenamefont {Li}, \citenamefont {Edgar}, \citenamefont {Gil}, \citenamefont {Cassabois}, \citenamefont {Jacques},\ and\ \citenamefont {Gali}}]{udvarhelyi2023}%
  \BibitemOpen
  \bibfield  {author} {\bibinfo {author} {\bibfnamefont {P.}~\bibnamefont {Udvarhelyi}}, \bibinfo {author} {\bibfnamefont {T.}~\bibnamefont {Clua-Provost}}, \bibinfo {author} {\bibfnamefont {A.}~\bibnamefont {Durand}}, \bibinfo {author} {\bibfnamefont {J.}~\bibnamefont {Li}}, \bibinfo {author} {\bibfnamefont {J.~H.}\ \bibnamefont {Edgar}}, \bibinfo {author} {\bibfnamefont {B.}~\bibnamefont {Gil}}, \bibinfo {author} {\bibfnamefont {G.}~\bibnamefont {Cassabois}}, \bibinfo {author} {\bibfnamefont {V.}~\bibnamefont {Jacques}},\ and\ \bibinfo {author} {\bibfnamefont {A.}~\bibnamefont {Gali}},\ }\bibfield  {title} {\bibinfo {title} {A planar defect spin sensor in a two-dimensional material susceptible to strain and electric fields},\ }\href {https://www.nature.com/articles/s41524-023-01111-7} {\bibfield  {journal} {\bibinfo  {journal} {npj Computational Materials}\ }\textbf {\bibinfo {volume} {9}},\ \bibinfo {pages} {150} (\bibinfo {year} {2023})}\BibitemShut {NoStop}%
\bibitem [{\citenamefont {Block}\ \emph {et~al.}(2021)\citenamefont {Block}, \citenamefont {Kobrin}, \citenamefont {Jarmola}, \citenamefont {Hsieh}, \citenamefont {Zu}, \citenamefont {Figueroa}, \citenamefont {Acosta}, \citenamefont {Minguzzi}, \citenamefont {Maze}, \citenamefont {Budker},\ and\ \citenamefont {Yao}}]{Block2021}%
  \BibitemOpen
  \bibfield  {author} {\bibinfo {author} {\bibfnamefont {M.}~\bibnamefont {Block}}, \bibinfo {author} {\bibfnamefont {B.}~\bibnamefont {Kobrin}}, \bibinfo {author} {\bibfnamefont {A.}~\bibnamefont {Jarmola}}, \bibinfo {author} {\bibfnamefont {S.}~\bibnamefont {Hsieh}}, \bibinfo {author} {\bibfnamefont {C.}~\bibnamefont {Zu}}, \bibinfo {author} {\bibfnamefont {N.}~\bibnamefont {Figueroa}}, \bibinfo {author} {\bibfnamefont {V.}~\bibnamefont {Acosta}}, \bibinfo {author} {\bibfnamefont {J.}~\bibnamefont {Minguzzi}}, \bibinfo {author} {\bibfnamefont {J.}~\bibnamefont {Maze}}, \bibinfo {author} {\bibfnamefont {D.}~\bibnamefont {Budker}},\ and\ \bibinfo {author} {\bibfnamefont {N.}~\bibnamefont {Yao}},\ }\bibfield  {title} {\bibinfo {title} {Optically enhanced electric field sensing using nitrogen-vacancy ensembles},\ }\href {https://doi.org/10.1103/PhysRevApplied.16.024024} {\bibfield  {journal} {\bibinfo  {journal} {Phys. Rev. Appl.}\ }\textbf {\bibinfo {volume} {16}},\ \bibinfo {pages} {024024} (\bibinfo {year}
  {2021})}\BibitemShut {NoStop}%
\bibitem [{\citenamefont {Mittiga}\ \emph {et~al.}(2018)\citenamefont {Mittiga}, \citenamefont {Hsieh}, \citenamefont {Zu}, \citenamefont {Kobrin}, \citenamefont {Machado}, \citenamefont {Bhattacharyya}, \citenamefont {Rui}, \citenamefont {Jarmola}, \citenamefont {Choi}, \citenamefont {Budker},\ and\ \citenamefont {Yao}}]{Mittiga2018}%
  \BibitemOpen
  \bibfield  {author} {\bibinfo {author} {\bibfnamefont {T.}~\bibnamefont {Mittiga}}, \bibinfo {author} {\bibfnamefont {S.}~\bibnamefont {Hsieh}}, \bibinfo {author} {\bibfnamefont {C.}~\bibnamefont {Zu}}, \bibinfo {author} {\bibfnamefont {B.}~\bibnamefont {Kobrin}}, \bibinfo {author} {\bibfnamefont {F.}~\bibnamefont {Machado}}, \bibinfo {author} {\bibfnamefont {P.}~\bibnamefont {Bhattacharyya}}, \bibinfo {author} {\bibfnamefont {N.~Z.}\ \bibnamefont {Rui}}, \bibinfo {author} {\bibfnamefont {A.}~\bibnamefont {Jarmola}}, \bibinfo {author} {\bibfnamefont {S.}~\bibnamefont {Choi}}, \bibinfo {author} {\bibfnamefont {D.}~\bibnamefont {Budker}},\ and\ \bibinfo {author} {\bibfnamefont {N.~Y.}\ \bibnamefont {Yao}},\ }\bibfield  {title} {\bibinfo {title} {Imaging the local charge environment of nitrogen-vacancy centers in diamond},\ }\href {https://doi.org/10.1103/PhysRevLett.121.246402} {\bibfield  {journal} {\bibinfo  {journal} {Phys. Rev. Lett.}\ }\textbf {\bibinfo {volume} {121}},\ \bibinfo {pages} {246402}
  (\bibinfo {year} {2018})}\BibitemShut {NoStop}%
\bibitem [{Note1()}]{Note1}%
  \BibitemOpen
  \bibinfo {note} {On the other hand, Ref.~\cite {gong2023} use a local charge environmental model to determine the electric field susceptibility $d_\perp = 40\protect \,\protect \mathrm {Hz/(V\cdot cm^{-1})}$ based on the $\protect \mathrm {V}_{\protect \mathrm {B}}^-$\protect \,\protect \, density estimated from the XY-8 measurements.}\BibitemShut {Stop}%
\bibitem [{\citenamefont {Strand}\ \emph {et~al.}(2019)\citenamefont {Strand}, \citenamefont {Larcher},\ and\ \citenamefont {Shluger}}]{strand_properties_2019}%
  \BibitemOpen
  \bibfield  {author} {\bibinfo {author} {\bibfnamefont {J.}~\bibnamefont {Strand}}, \bibinfo {author} {\bibfnamefont {L.}~\bibnamefont {Larcher}},\ and\ \bibinfo {author} {\bibfnamefont {A.~L.}\ \bibnamefont {Shluger}},\ }\bibfield  {title} {\bibinfo {title} {Properties of intrinsic point defects and dimers in hexagonal boron nitride},\ }\href {https://doi.org/10.1088/1361-648X/ab4e5d} {\bibfield  {journal} {\bibinfo  {journal} {Journal of Physics: Condensed Matter}\ }\textbf {\bibinfo {volume} {32}},\ \bibinfo {pages} {055706} (\bibinfo {year} {2019})},\ \bibinfo {note} {publisher: IOP Publishing}\BibitemShut {NoStop}%
\bibitem [{\citenamefont {Zu}\ \emph {et~al.}(2021)\citenamefont {Zu}, \citenamefont {Machado}, \citenamefont {Ye}, \citenamefont {Choi}, \citenamefont {Kobrin}, \citenamefont {Mittiga}, \citenamefont {Hsieh}, \citenamefont {Bhattacharyya}, \citenamefont {Markham}, \citenamefont {Twitchen}, \citenamefont {Jarmola}, \citenamefont {Budker}, \citenamefont {Laumann}, \citenamefont {Moore},\ and\ \citenamefont {Yao}}]{Zu2021}%
  \BibitemOpen
  \bibfield  {author} {\bibinfo {author} {\bibfnamefont {C.}~\bibnamefont {Zu}}, \bibinfo {author} {\bibfnamefont {F.}~\bibnamefont {Machado}}, \bibinfo {author} {\bibfnamefont {B.}~\bibnamefont {Ye}}, \bibinfo {author} {\bibfnamefont {S.}~\bibnamefont {Choi}}, \bibinfo {author} {\bibfnamefont {B.}~\bibnamefont {Kobrin}}, \bibinfo {author} {\bibfnamefont {T.}~\bibnamefont {Mittiga}}, \bibinfo {author} {\bibfnamefont {S.}~\bibnamefont {Hsieh}}, \bibinfo {author} {\bibfnamefont {P.}~\bibnamefont {Bhattacharyya}}, \bibinfo {author} {\bibfnamefont {M.}~\bibnamefont {Markham}}, \bibinfo {author} {\bibfnamefont {D.}~\bibnamefont {Twitchen}}, \bibinfo {author} {\bibfnamefont {A.}~\bibnamefont {Jarmola}}, \bibinfo {author} {\bibfnamefont {D.}~\bibnamefont {Budker}}, \bibinfo {author} {\bibfnamefont {C.~R.}\ \bibnamefont {Laumann}}, \bibinfo {author} {\bibfnamefont {J.~E.}\ \bibnamefont {Moore}},\ and\ \bibinfo {author} {\bibfnamefont {N.~Y.}\ \bibnamefont {Yao}},\ }\bibfield  {title} {\bibinfo {title} {Emergent
  hydrodynamics in a strongly interacting dipolar spin ensemble},\ }\href {https://doi.org/10.1038/s41586-021-03763-1} {\bibfield  {journal} {\bibinfo  {journal} {Nature}\ }\textbf {\bibinfo {volume} {597}},\ \bibinfo {pages} {45} (\bibinfo {year} {2021})}\BibitemShut {NoStop}%
\bibitem [{\citenamefont {Lucchese}\ \emph {et~al.}(2010)\citenamefont {Lucchese}, \citenamefont {Stavale}, \citenamefont {Ferreira}, \citenamefont {Vilani}, \citenamefont {Moutinho}, \citenamefont {Capaz}, \citenamefont {Achete},\ and\ \citenamefont {Jorio}}]{LUCCHESE20101592}%
  \BibitemOpen
  \bibfield  {author} {\bibinfo {author} {\bibfnamefont {M.}~\bibnamefont {Lucchese}}, \bibinfo {author} {\bibfnamefont {F.}~\bibnamefont {Stavale}}, \bibinfo {author} {\bibfnamefont {E.~M.}\ \bibnamefont {Ferreira}}, \bibinfo {author} {\bibfnamefont {C.}~\bibnamefont {Vilani}}, \bibinfo {author} {\bibfnamefont {M.}~\bibnamefont {Moutinho}}, \bibinfo {author} {\bibfnamefont {R.~B.}\ \bibnamefont {Capaz}}, \bibinfo {author} {\bibfnamefont {C.}~\bibnamefont {Achete}},\ and\ \bibinfo {author} {\bibfnamefont {A.}~\bibnamefont {Jorio}},\ }\bibfield  {title} {\bibinfo {title} {Quantifying ion-induced defects and raman relaxation length in graphene},\ }\href {https://doi.org/https://doi.org/10.1016/j.carbon.2009.12.057} {\bibfield  {journal} {\bibinfo  {journal} {Carbon}\ }\textbf {\bibinfo {volume} {48}},\ \bibinfo {pages} {1592} (\bibinfo {year} {2010})}\BibitemShut {NoStop}%
\bibitem [{\citenamefont {Martin}\ \emph {et~al.}(2023)\citenamefont {Martin}, \citenamefont {Zhou}, \citenamefont {Leitao}, \citenamefont {Maskara}, \citenamefont {Makarova}, \citenamefont {Gao}, \citenamefont {Zhu}, \citenamefont {Park}, \citenamefont {Tyler}, \citenamefont {Park}, \citenamefont {Choi},\ and\ \citenamefont {Lukin}}]{Martin2023}%
  \BibitemOpen
  \bibfield  {author} {\bibinfo {author} {\bibfnamefont {L.~S.}\ \bibnamefont {Martin}}, \bibinfo {author} {\bibfnamefont {H.}~\bibnamefont {Zhou}}, \bibinfo {author} {\bibfnamefont {N.~T.}\ \bibnamefont {Leitao}}, \bibinfo {author} {\bibfnamefont {N.}~\bibnamefont {Maskara}}, \bibinfo {author} {\bibfnamefont {O.}~\bibnamefont {Makarova}}, \bibinfo {author} {\bibfnamefont {H.}~\bibnamefont {Gao}}, \bibinfo {author} {\bibfnamefont {Q.-Z.}\ \bibnamefont {Zhu}}, \bibinfo {author} {\bibfnamefont {M.}~\bibnamefont {Park}}, \bibinfo {author} {\bibfnamefont {M.}~\bibnamefont {Tyler}}, \bibinfo {author} {\bibfnamefont {H.}~\bibnamefont {Park}}, \bibinfo {author} {\bibfnamefont {S.}~\bibnamefont {Choi}},\ and\ \bibinfo {author} {\bibfnamefont {M.~D.}\ \bibnamefont {Lukin}},\ }\bibfield  {title} {\bibinfo {title} {Controlling local thermalization dynamics in a floquet-engineered dipolar ensemble},\ }\href {https://doi.org/10.1103/PhysRevLett.130.210403} {\bibfield  {journal} {\bibinfo  {journal} {Phys. Rev. Lett.}\
  }\textbf {\bibinfo {volume} {130}},\ \bibinfo {pages} {210403} (\bibinfo {year} {2023})}\BibitemShut {NoStop}%
\bibitem [{\citenamefont {Peng}\ \emph {et~al.}(2023)\citenamefont {Peng}, \citenamefont {Ye}, \citenamefont {Yao},\ and\ \citenamefont {Cappellaro}}]{Peng2023}%
  \BibitemOpen
  \bibfield  {author} {\bibinfo {author} {\bibfnamefont {P.}~\bibnamefont {Peng}}, \bibinfo {author} {\bibfnamefont {B.}~\bibnamefont {Ye}}, \bibinfo {author} {\bibfnamefont {N.~Y.}\ \bibnamefont {Yao}},\ and\ \bibinfo {author} {\bibfnamefont {P.}~\bibnamefont {Cappellaro}},\ }\bibfield  {title} {\bibinfo {title} {Exploiting disorder to probe spin and energy hydrodynamics},\ }\href {https://doi.org/10.1038/s41567-023-02024-4} {\bibfield  {journal} {\bibinfo  {journal} {Nature Physics}\ }\textbf {\bibinfo {volume} {19}},\ \bibinfo {pages} {1027} (\bibinfo {year} {2023})}\BibitemShut {NoStop}%
\bibitem [{\citenamefont {Rizzato}\ \emph {et~al.}(2023)\citenamefont {Rizzato}, \citenamefont {Schalk}, \citenamefont {Mohr}, \citenamefont {Hermann}, \citenamefont {Leibold}, \citenamefont {Bruckmaier}, \citenamefont {Salvitti}, \citenamefont {Qian}, \citenamefont {Ji}, \citenamefont {Astakhov}, \citenamefont {Kentsch}, \citenamefont {Helm}, \citenamefont {Stier}, \citenamefont {Finley},\ and\ \citenamefont {Bucher}}]{Rizzato2023}%
  \BibitemOpen
  \bibfield  {author} {\bibinfo {author} {\bibfnamefont {R.}~\bibnamefont {Rizzato}}, \bibinfo {author} {\bibfnamefont {M.}~\bibnamefont {Schalk}}, \bibinfo {author} {\bibfnamefont {S.}~\bibnamefont {Mohr}}, \bibinfo {author} {\bibfnamefont {J.~C.}\ \bibnamefont {Hermann}}, \bibinfo {author} {\bibfnamefont {J.~P.}\ \bibnamefont {Leibold}}, \bibinfo {author} {\bibfnamefont {F.}~\bibnamefont {Bruckmaier}}, \bibinfo {author} {\bibfnamefont {G.}~\bibnamefont {Salvitti}}, \bibinfo {author} {\bibfnamefont {C.}~\bibnamefont {Qian}}, \bibinfo {author} {\bibfnamefont {P.}~\bibnamefont {Ji}}, \bibinfo {author} {\bibfnamefont {G.~V.}\ \bibnamefont {Astakhov}}, \bibinfo {author} {\bibfnamefont {U.}~\bibnamefont {Kentsch}}, \bibinfo {author} {\bibfnamefont {M.}~\bibnamefont {Helm}}, \bibinfo {author} {\bibfnamefont {A.~V.}\ \bibnamefont {Stier}}, \bibinfo {author} {\bibfnamefont {J.~J.}\ \bibnamefont {Finley}},\ and\ \bibinfo {author} {\bibfnamefont {D.~B.}\ \bibnamefont {Bucher}},\ }\bibfield  {title} {\bibinfo {title}
  {Extending the coherence of spin defects in hbn enables advanced qubit control and quantum sensing},\ }\href {https://doi.org/10.1038/s41467-023-40473-w} {\bibfield  {journal} {\bibinfo  {journal} {Nature Communications}\ }\textbf {\bibinfo {volume} {14}},\ \bibinfo {pages} {5089} (\bibinfo {year} {2023})}\BibitemShut {NoStop}%
\end{thebibliography}%

\end{document}


\title{Supplemental Material for Infinite-temperature Spin Transport in a Strongly-interacting Two-dimensional Ensemble of Color Centers in Hexagonal Boron Nitride}
\date{\today}
\maketitle

\tableofcontents
\clearpage

\section{hBN Sample Fabrication and Experimental Setup}
\subsection{Sample fabrication: isotopic purification of hBN crystals and \vbm defect engineering}\label{supp_sec1_v0}

We use isotopically engineered \(\mathrm{h}^{10}\mathrm{B}^{15}\mathrm{N}\) crystals rather than naturally abundant \(\mathrm{hBN}_{\mathrm{nat}}\). This reduces the number of hyperfine-splitting of \vbm transitions arising from coupling to the three nearest-neighbor nitrogen nuclei, because \(^{15}\mathrm{N}\) has a smaller nuclear spin (\(I=1/2\)) than naturally abundant \(^{14}\mathrm{N}\) (\(I=1\))~\cite{Lee2025,gong2024,haykal2022}.
Naturally abundant $\mathrm{hBN}_\mathrm{nat}$ contains 99.6\%/0.4\% \nfour/\nfive~and 20\%/80\% ${}^{10}\mathrm{B}/{}^{11}\mathrm{B}$.
The $\mathrm{h}^{10}\mathrm{B}^{15}\mathrm{N}$ crystals were synthesized from a molten mixture consisting of 48 wt.\% nickel (99.99\%), 48 wt.\% chromium (99.99\%), and 4 wt.\% isotopically enriched boron-10 (98\% ${}^{10}\mathrm{B}$, 99.999\% purity). The mixture was heated to a maximum temperature of 1550\,°C in a horizontal alumina tube furnace. Crystal growth was carried out under 860 torr of static ultra-high-purity hydrogen gas (99.999\%) and isotopically enriched nitrogen gas (97\% ${}^{15}\mathrm{N}_2$, 99.999\% purity). The melt was subsequently cooled slowly at a rate of 1\,°C/h from 1500\,°C to promote crystal formation. 
After cooling to room temperature, the ingot was removed from the furnace and separated from the crucible. hBN crystals were removed from the ingot using thermal release tape, followed by transfer using acetone and a paint brush after thermal deactivation of the adhesive. Additional details regarding the growth of isotope-engineered hBN crystals can be found in Refs.~\cite{liu2018,janzen2024}.

To create the \vbm defects, neutron irradiation was performed at the Ohio State University Research Reactor on bulk $\mathrm{h}^{10}\mathrm{B}^{15}\mathrm{N}$ crystals with thicknesses of several tens of µm. The flakes were pressed between 1/16” quartz plates and wrapped in aluminum foil before being loaded into an aluminum frame for irradiation. 
The thermal neutron flux was approximately $10^{12}\,\mathrm{neutrons}\cdot\mathrm{cm}^{-2}\cdot\mathrm{s}^{-1}$, and the irradiation duration was varied between 1\,hr (sample L3), 10\,hrs (M3), and 60\,hrs (H3), corresponding to total fluences of $1.4\times10^{16}$, $1.4\times10^{17}$, and $8.4\times10^{17}\,\mathrm{neutrons}\cdot\mathrm{cm}^{-2}$, respectively.
Neutron irradiation generates boron vacancies through lattice damage induced by neutron scattering, as well as through neutron absorption followed by nuclear transmutation doping~\cite{Li2021}. In particular, the large thermal neutron capture cross-section of $^{10}\mathrm{B}$ enables efficient formation of \vbm defects in $\mathrm{h}^{10}\mathrm{B}^{15}\mathrm{N}$ crystals using this approach. 

The irradiated hBN crystals were subsequently exfoliated using adhesive tape and transferred onto $\mathrm{Si}\mathrm{O}_2/\mathrm{Si}$ substrates.
The flake thicknesses are then characterized using atomic force microscopy (AFM) [Fig.~1(e,f) in the main text]. The samples used in our measurements span thickness ranging from approximately 3\,nm to 70\,nm.  
Table~\ref{tab:sample_parameters} summarizes the neutron irradiation fluences and measured hBN thicknesses of the samples used in this work.

\begin{table}[H]
\begin{center}
\begin{tabular}{|c || c | c | c| c | c |c |} 
 \hline
   Sample name & L3 & M3 & H3 & L2 & M2 & H2 \\
   \hline
   Irradiation fluence ($\mathrm{cm}^{-2}$) & $1.4\times10^{16}$ & $1.4\times10^{17}$ & 
   $8.4\times10^{17}$ & $1.4\times10^{16}$ & $1.4\times10^{17}$ & $8.4\times10^{17}$ \\ 
   \hline
   Thickness (nm) & 50 & 30 & 70 & 3 & 3 & 3 \\
 \hline
\end{tabular}
\end{center}
\caption{Neutron irradiation fluences and measured hBN thicknesses for the samples listed in Table~1 of the main text. 
\label{tab:sample_parameters}}
\end{table}

\subsection{Confocal microscopy setup}

In our experiments, we use a home-built confocal microscope for optical initialization, control, and readout of \vbm defects. A 532\,nm laser (Lighthouse Photonics Sprout-H) is focused through a objective (Olympus LCPLN50XIR, NA = 0.65) to a diffraction-limited spot  approximately 1 µm in diameter, with an optical intensity of approximately $10\,\mathrm{mW/\mu m^2}$.
Vertical positioning is controlled by a piezo stage (Edmund Optics 85-008), while lateral scanning is performed using an XY galvanometer (Thorlabs GVS212). The excitation laser is pulsed using a double-pass configuration with a acousto-optic modulator (G\&H AOMO 3110-120), providing an on/off extinction ratio exceeding $10^4$. Photoluminescence (PL) from \vbm defects is separated from the excitation path using a dichroic mirror (Semrock LM01-552-25) and filtered by a 950\,nm short-pass (Semrock FF01-950/SP) and 633\,nm long-pass filter pair (Semrock BLP01-633R). The PL signal is detected using a single-photon counting module (Excelitas SPCM-AQRH-63-FC).

A magnetic field $B_z$ is applied perpendicular to the hBN plane using an electromagnet coil to lift the degeneracy of the $|m_s=\pm1\rangle$ spin states. Microwave control is implemented using a microwave source (Stanford Research SG386) and an arbitrary waveform generator (Chase Scientific Wavepond DAx22000), which are combined through IQ modulation to generate resonant microwave pulses. The AWG operates at a 2\,GHz sampling rate, providing 0.5\,ns timing resolution for high-fidelity pulse generation. Microwave pulses are gated by a switch (Mini-Circuits ZASWA-2-50DRA+) to suppress leakage and amplified by a microwave amplifier (Mini-Circuits ZHL-50W-63+) before delivery to the sample. Timing control of the laser, microwave pulses, and photon-counting gates is provided by a multi-channel pulse generator (SpinCore PulseBlasterESR-PRO 500).
Microwave fields are delivered through a coplanar $\Omega$-shaped waveguide with a 50\,µm-wide central gold line, with the hBN sample positioned nearby for strong microwave driving.

\section{Conventional Approaches to Identifying the Interaction-Limited Regime}\label{supp_sec2_v0}

As discussed in the main text, two conventional approaches are commonly used to identify the dipolar interaction-limited regime: (i) saturation of $T_2$ with decreasing XY-8 interpulse spacing and (ii) further enhancement of the saturated $T_2$ by suppressing dipolar interactions using the DROID sequence. 
Here, we examine both approaches and discuss their limitations in \vbm ensembles, motivating our use of XY-8 many-body noise spectroscopy to identify the interaction-limited regime.

\subsection{$T_2^\mathrm{XY8}$ as a function of XY-8 interpulse spacing}
XY-8 dynamical decoupling sequence [Fig.~2(a) in the main text] aims to suppress on-site disorder and enable access to the interaction-limited regime~\cite{gong2023,choi2020}. 
Each coherence measurement under this protocol uses a fixed interpulse spacing $\tau_0$ while varying the number of pulses to extend the measurement time. 
This keeps the effective filter function of the dynamical decoupling fixed throughout each measurement.

\begin{figure}[H]
    \centering
    \includegraphics[width=0.4\textwidth]{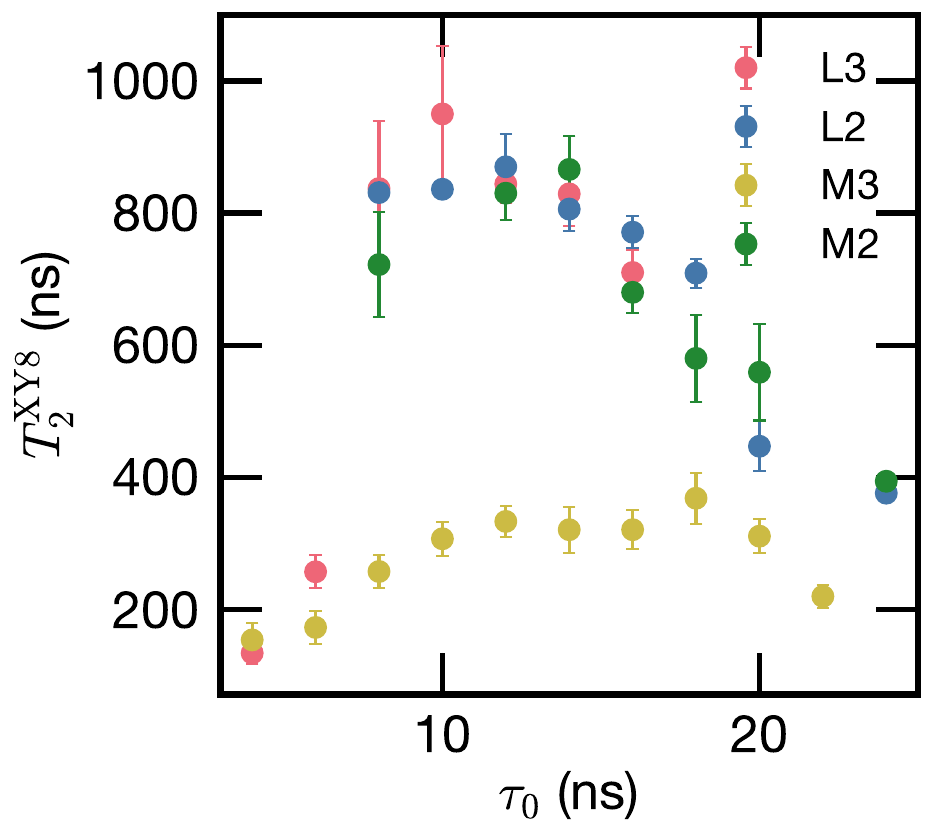}
    \caption{XY-8 coherence time $T_2^{\mathrm{XY8}}$ as a function of interpulse spacing $\tau_0$ for samples L3,L2,M3,and M2 [Table~1 in the main text]. The values of $T_2^{\mathrm{XY8}}$ are extracted from exponential fits to the measured XY-8 decay curves [Fig.~2(c,d) in the main text].}
    \label{fig:XY-8_T2_taup_s1s2}
\end{figure}

Here we measure the XY-8 coherence time $T_2^{\mathrm{XY8}}$ as a function of the interpulse spacing $\tau_0$ [Fig.~\ref{fig:XY-8_T2_taup_s1s2}].
As $\tau_0$ decreases, the dynamical decoupling sequence suppresses noise over an increasingly broad frequency range, leading to an increase in the measured coherence time.
At sufficiently short $\tau_0$, the coherence time is expected to saturate as on-site disorder becomes effectively suppressed, often indicating that dipolar interactions between spins dominate the remaining decoherence. This is because dipolar interactions are the only interactions that remain unfiltered as $\tau_0$ decreases.

However, in \vbm\ ensembles, the saturation of $T_2^{\mathrm{XY8}}$ does not necessarily indicate an interaction-limited regime.
In particular, as describe in the main text, strong hyperfine couplings can induce nuclear-spin dynamics that contribute additional decoherence under XY-8.
This effect is particularly pronounced due to partial microwave driving of the \vbm\ ensemble, arising from the finite Rabi frequency and hyperfine-broadened spin transitions.

Indeed, the samples L3, L2, and M2 exhibit a saturated coherence time of $T_2^{\mathrm{XY8}}\sim850$\,ns, followed by a decrease at $\tau_0<8$\,ns due to pulse errors.
We therefore choose $8\leq\tau_0\leq16$\,ns as the optimal operating range, where $T_2^{\mathrm{XY8}}$ is maximized.
Since the observed saturation at $\sim850$\,ns is attributed to nuclear-spin-induced decoherence [Fig.~2(b) in the main text], the saturation of $T_2^{\mathrm{XY8}}$ alone cannot establish that the system has reached the dipolar-interaction-limited regime.
Similarly, although the denser sample M3 also exhibit saturation of $T_2^{\mathrm{XY8}}$ within $8\leq\tau_0\leq16$\,ns, the residual nuclear-spin-induced decoherence must be accounted for to isolate the contribution from \vbm dipolar interactions.

\subsection{Comparison of XY-8 and DROID-12 dynamical decoupling sequences}

To further assess the interaction-limited regime identified through XY-8 noise spectroscopy [Fig.~2 in the main text], we compare the coherence times measured under XY-8 and DROID-12 dynamical decoupling sequences.
While XY-8 primarily suppresses on-site disorder, DROID is designed to suppress both the on-site disorder and dipolar-induced decoherence. It symmetrizes the dipolar \vbm-\vbm interaction into an effective Heisenberg interaction, under which the initial $x$-polarized state we prepare is an approximate eigenstate of the Hamiltonian, resulting in a slower coherence decay~\cite{Zhou2020}.
Therefore, an extension of $T_2$ under DROID relative to XY-8 can provide additional evidence of interaction-limited decoherence.

\begin{figure}[H]
    \centering
    \includegraphics[width=0.75\columnwidth]{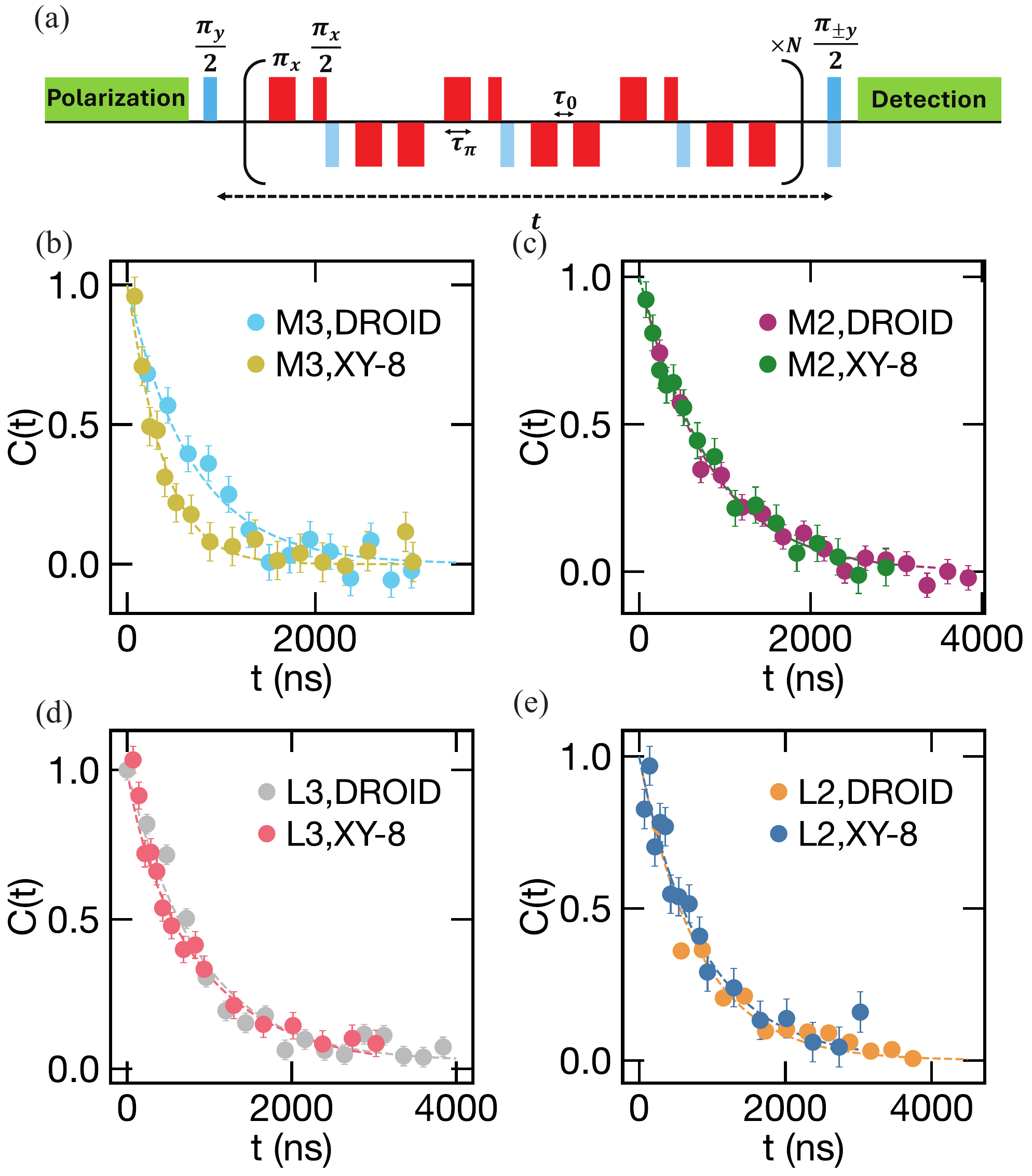}
    \caption{(a) Pulse sequence schematic of DROID-12, a truncated version of the full DROID-60 sequence~\cite{gong2023,Zhou2020}. The interpulse spacing is fixed at $\tau_0=4$\,ns. (b-e) Comparison of the XY-8 and DROID-12 coherence profiles for samples M3, M2, L3, and L2.}
    \label{fig:s2_s5_DROID_XY-8.pdf}
\end{figure}

Figure~\ref{fig:s2_s5_DROID_XY-8.pdf}(a) illustrates the DROID-12 pulse sequence.
Owing to the short coherence times of \vbm\ ensembles, we implement the first 12 pulses of the conventional DROID-60 sequence and repeat this block cyclically~\cite{gong2023,Zhou2020}.
In the ideal-pulse limit, the sequence suppresses on-site disorder and symmetrizes the dipolar interactions, while finite pulse durations and rotation errors can introduce residual terms that are not fully canceled.

We compare the XY-8 and DROID-12 coherence profiles for samples L3, L2, M3, and M2 [Table 1 in the main text].
For sample M3, DROID-12 extends the coherence time ($T_2^\mathrm{DROID}=683(44)$\,ns) relative to XY-8 ($T_2^\mathrm{XY8}=388(28)$\,ns)[Fig.~\ref{fig:s2_s5_DROID_XY-8.pdf}(b)]. This result supports the conclusion from XY8 noise spectroscopy that the XY8 coherence is limited by dipolar interactions.
In contrast, samples L3, L2, and M2 exhibit no significant coherence enhancement under DROID-12, with $T_2\sim850$\,ns for both sequences [Fig.~\ref{fig:s2_s5_DROID_XY-8.pdf}(c-e)].
This observation is consistent with the nuclear-spin-limited decoherence, where dipolar interactions contribute only weakly to the observed XY-8 decoherence.
Furthermore, they exhibit saturation of $T_2^\mathrm{XY8}$ with decreasing $\tau_0$ [Fig.~\ref{fig:XY-8_T2_taup_s1s2}], but no coherence enhancement under DROID, highlighting the limitations of using $T_2^\mathrm{XY8}$ saturation alone to identify the interaction-limited regime.
Together, these results provide independent support for XY-8 noise spectroscopy to observe the interaction-induced spin dynamics.

\section{Estimation of \vbm Ensemble Density}\label{supp_sec4_v0}

We estimate the \vbm ensemble density using XY-8 many-body noise spectroscopy, exploiting the density dependence of the coherence time. However, accurate density estimation requires accounting for several factors. 
First, the hyperfine-broadened ODMR spectrum and limited Rabi frequency restrict microwave driving to address a fraction of the \vbm spins. We therefore account for the fraction of driven spins to estimate the total  density. In addition, pulse-error-induced decoherence must be distinguished from interaction-induced decay to accurately extract the density. 
Second, as discussed in the main text, nuclear-spin dynamics combined with partial microwave driving induce time-dependent microwave detuning and associated pulse errors. This additional decoherence imposes an upper bound on the measurable XY-8 coherence time, thereby setting a lower bound on the \vbm density accessible through this method. 
Finally, we rely on numerical simulations of spin dynamics using the cluster discrete truncated Wigner approximation (DTWA) to establish the quantitative relationship between \vbm density and XY-8 coherence time in the interaction-limited regime.

\subsection{Partial microwave driving of \vbm spins}
\begin{figure}[H]
    \centering
    \includegraphics[width=0.45\textwidth]{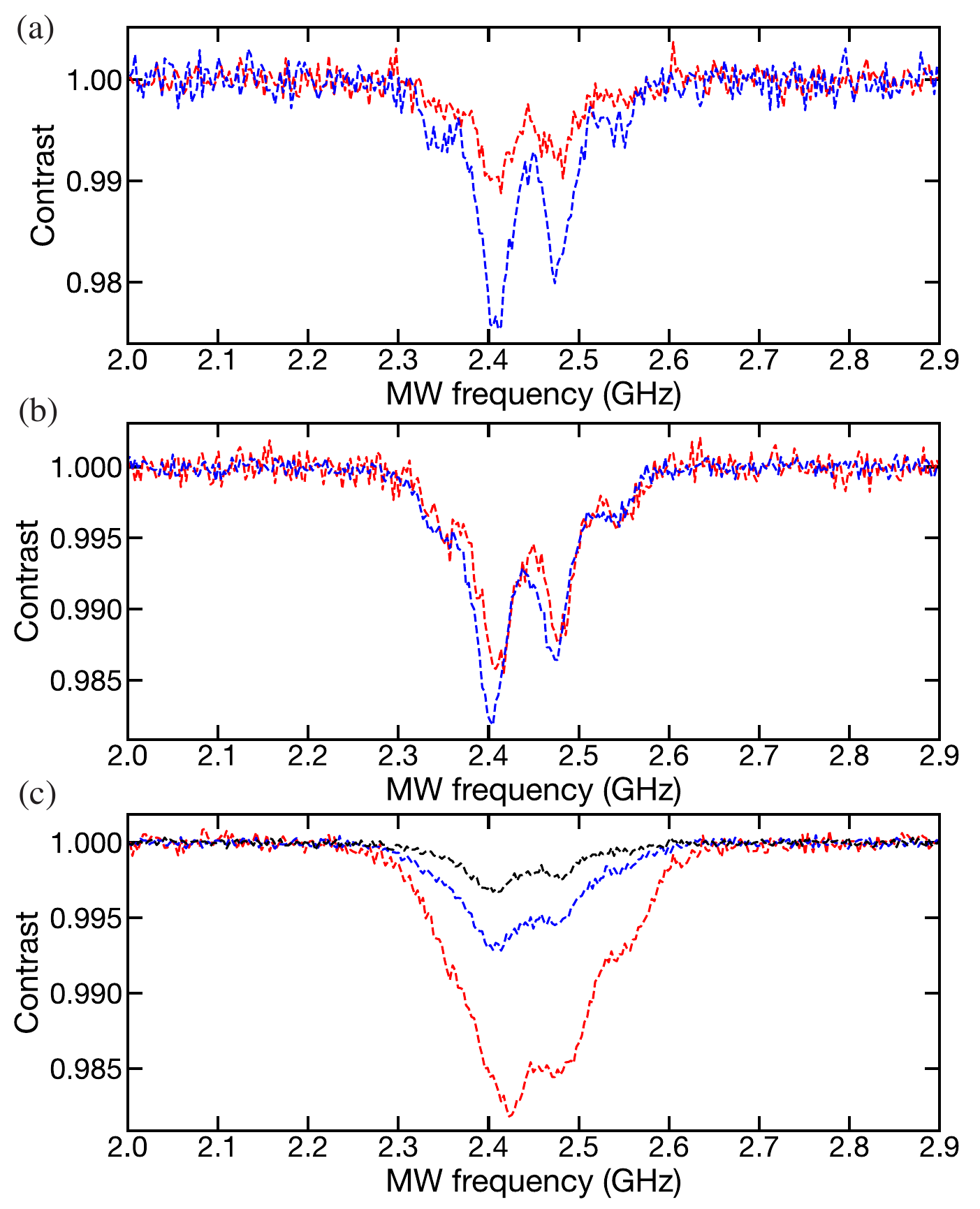}
    \caption{ODMR spectra of samples with different thicknesses and irradiation fluences: (a) L3 ($d = 50$\,nm, blue) and L2 ($d = 3$\,nm, red), both irradiated with a neutron fluence of $1.4 \times 10^{16}\,\mathrm{cm}^{-2}$, (b) M3 ($d = 30$\,nm, blue) and M2 ($d = 3$\,nm, red), both irradiated with a neutron fluence of $1.4 \times 10^{17}\,\mathrm{cm}^{-2}$, (c)  H3 ($d = 70$\,nm, black), H2 ($d = 3$\,nm, red), and H23 ($d = 10$\,nm, blue), all irradiated with a neutron fluence of $8.4 \times 10^{17}\,\mathrm{cm}^{-2}$.}
    \label{fig:ODMR_1h_10h_60h.pdf}
\end{figure}

\begin{figure}[H]
    \centering
    \includegraphics[width=0.8\linewidth]{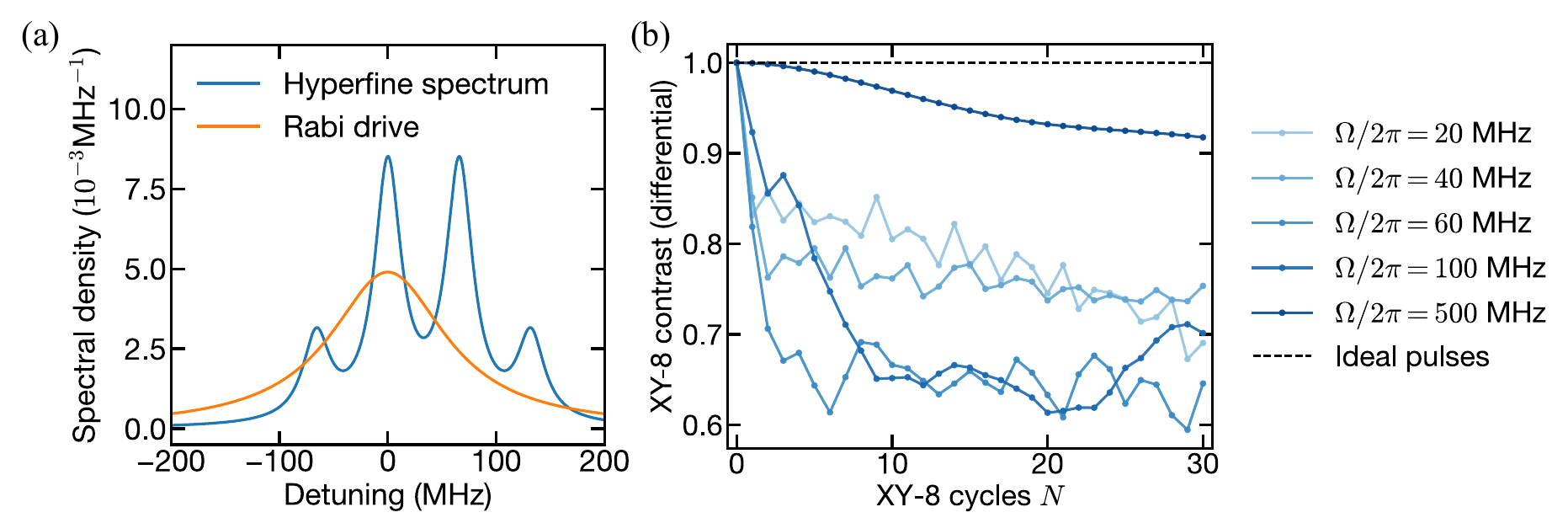}
    \caption{(a) Hyperfine-induced on-site disorder spectrum, and the microwave excitation bandwidth determined by a Rabi drive of $\Omega = (2\pi)\,65$\,MHz ($\pi$-pulse of 8\,ns) addressing a single hyperfine resonance. (b) Numerical simulation of normalized differential contrast for XY-8 measurements at different Rabi frequencies. Here, each XY-8 cycle consists of eight \(\pi\) pulses [see Fig.~2(a) of the main text].}
\label{fig:ODMR_MW_bw}
\end{figure}

Our typical Rabi frequency is $\Omega = (2\pi) 60\text{–}80\,\mathrm{MHz}$, corresponding to a $\pi$-pulse duration of $\tau_\pi = 6\text{–}8\,\mathrm{ns}$. 
The optically detected magnetic resonance (ODMR) linewidth of the \vbm\, ensemble is substantially broader [Fig.~\ref{fig:ODMR_1h_10h_60h.pdf}], primarily due to the hyperfine splitting ($A_{zz} = (2\pi)66$\,MHz with the three nearest $^{15}\mathrm{N}$ nuclei), and therefore exceeds the achievable microwave excitation bandwidth. 
As a result, although the microwave frequency is tuned to resonantly address one of the hyperfine transitions in the measured ODMR spectra, the microwave field does not uniformly address the entire spin ensemble [Fig.~\ref{fig:ODMR_MW_bw}(a)]. 

Spins that are off-resonant experience both axis and angle errors during the microwave pulses.
Denote the rotation of the Bloch vector by an angle $\theta$ about a unit axis $\hat{n}$ as $R(\hat{n},\theta)$. 
An ideal microwave pulse of duration $t_p$ implements $R(\hat{n}_0,\theta_0)$, where $\theta_0=\Omega t_p$ and the transverse axis $\hat{n}_0\in\{\pm\hat{x},\pm\hat{y}\}$ is determined by the microwave phase. 
For the $i$-th spin with detuning $\Delta_i=\omega_i-\omega_{\mathrm{MW}}$, the actual pulse implements $R(\hat{n}_i,\theta_i)$, with
\begin{equation}\label{eq:detuned_rabi}
    \hat{n}_i=\frac{\Omega\hat{n}_0+\Delta_i\hat{z}}{\sqrt{\Omega^2+\Delta_i^2}}, ~ \theta_i=t_p\sqrt{\Omega^2+\Delta_i^2}=\theta_0\sqrt{1+\left(\frac{\Delta_i}{\Omega}\right)^2}.
\end{equation}
Thus, detuning tilts the rotation axis away from the intended transverse direction and changes the rotation angle. As multiple pulses are repeated throughout the sequence, such as in XY-8 or the winding--unwinding protocol, these imperfect rotations produce detuning-dependent spin trajectories, leading to additional decay of the ensemble-averaged signals.

We quantify this effect by simulating the ensemble-averaged differential signal under the XY-8 pulse sequence. Each hyperfine peak is modeled by a Lorentzian with a linewidth of $\Gamma=(2\pi)15$\,MHz, taken from the experimentally measured ODMR spectrum [Fig.~\ref{fig:ODMR_1h_10h_60h.pdf}]. The four hyperfine peaks have relative weights $1:3:3:1$, from the degeneracy of three nearest \nfive\, nuclear spin configurations for total nuclear spin number $\sum m_I = {-3/2,-1/2,1/2,3/2}$. The normalized distribution of transition frequencies is
\begin{equation}
    p(\omega)=\sum_{j=1}^{4}c_j L_\Gamma(\omega-\omega_j), ~ L_\Gamma(x)=\frac{\Gamma}{\pi(x^2+\Gamma^2)},
\end{equation}
where $(c_1,c_2,c_3,c_4)=(1,3,3,1)/8$ and $(\omega_1,\omega_2,\omega_3,\omega_4)=(-3,-1,1,3)A_{zz}/2$. 

Taking the center of the hyperfine spectrum, the microwave frequency is set to $\omega_{\mathrm{MW}}=-A_{zz}/2$, resonant with one of the two central hyperfine transitions.
Each spin is initialized along $+z$ and evolves under an initial $(\pi/2)_y$ preparation pulse, $N\times$XY-8 blocks, and a final $\pm(\pi/2)_y$ readout pulse. For a spin with transition frequency $\omega$, the detuning $\Delta=\omega-\omega_{\mathrm{MW}}$ is held fixed throughout the sequence. All pulse rotations are calculated using Eq.~\eqref{eq:detuned_rabi}, including the detuning-induced changes in both rotation axis and rotation angle. During the free-evolution intervals, spins precess about $z$-axis. Spin--spin interactions and intrinsic relaxation are neglected in this calculation to isolate the effect of pulse errors. The two ensemble-averaged readout signals are

\begin{equation}
	S_\pm(N)=\int_{-\infty}^{\infty}p(\omega)\left[R\!\left(\hat{n}_\pm(\omega),\theta_{\pi/2}(\omega)\right)\mathcal{U}_{\mathrm{XY8}}^N(\omega)R\!\left(\hat{n}_+(\omega),\theta_{\pi/2}(\omega)\right)\hat{z}\right]_z\,\mathrm{d}\omega,
\end{equation}
where the detuned preparation and readout rotations are specified by
\begin{equation}
	\hat{n}_\pm(\omega)=\frac{\pm\Omega\hat{y}+\Delta(\omega)\hat{z}}{\sqrt{\Omega^2+\Delta^2(\omega)}}, \qquad \theta_{\pi/2}(\omega)=\frac{\pi}{2}\sqrt{1+\left[\frac{\Delta(\omega)}{\Omega}\right]^2},
\end{equation}
with $\Delta(\omega)=\omega-\omega_{\mathrm{MW}}$. The propagator $\mathcal{U}_{\mathrm{XY8}}(\omega)$ includes the eight detuned $\pi$ rotations in each XY-8 block and the intervening free evolution. Finally we construct the normalized differential contrast,
\begin{equation}
C_{\mathrm{XY8}}(N)=\frac{S_-(N)-S_+(N)}{S_-(0)-S_+(0)}.
\end{equation}
We find that the off-resonantly driven spins contribute to a rapid initial decay, most evident within the first $N = 2$–3 cycles of the XY-8 sequence [Fig.~\ref{fig:ODMR_MW_bw}(b)]. This effect reduces the apparent plateau value to approximately $\sim 0.7$ for our Rabi drive of $\Omega = (2\pi)\,65$\,MHz. To avoid this effect, we therefore exclude the first $N = 2$ points when fitting the XY-8 measurements [Fig.~2(c-e) in the main text].

\begin{figure}[H]
    \centering
    \includegraphics[width=0.35\linewidth]{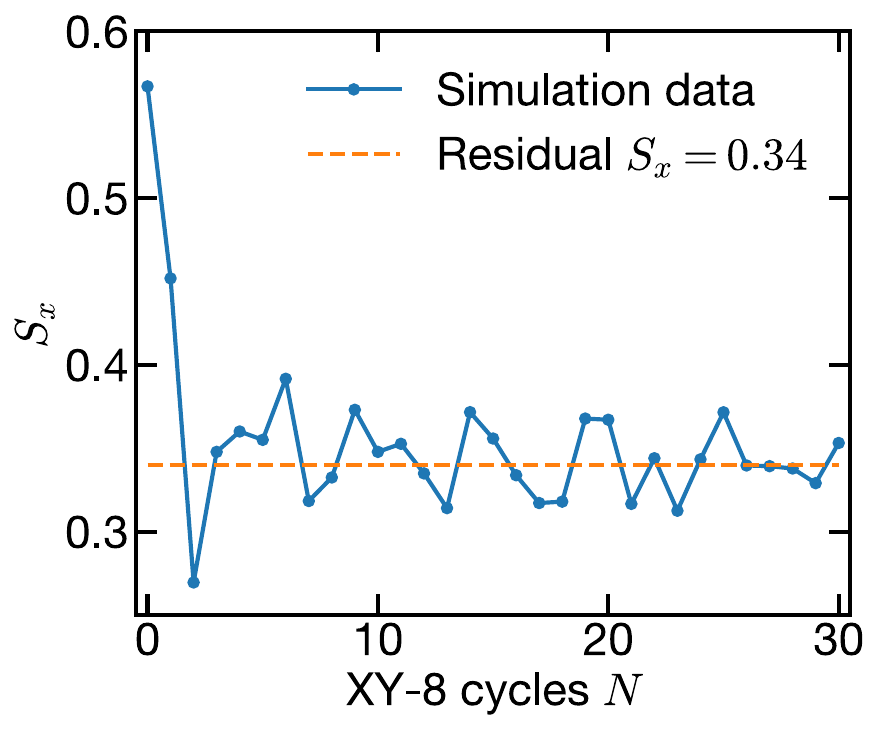}
    \caption{Numerically simulated transverse spin polarization following the XY-8 sequence and before the final readout $\pi/2$ pulse.}
    \label{fig:supp_driven_fraction}
\end{figure}

Due to this partial driving issue, even when a single hyperfine transition is fully driven, only approximately 3/8 of the total \vbm spins are addressed (recall the degeneracy $\{1:3:3:1\}$). Consequently, the density extracted from the XY-8 measurements reflects the density of \emph{driven} \vbm spins. Determining the total density therefore requires an estimate of the fraction of driven spins within the ensemble, which is directly related to the pulse fidelity.
For this, we use the single-spin model introduced above to calculate the transverse polarization retained after repeated XY-8 blocks. The ensemble-averaged transverse polarization before the final $(\pi/2)_{\pm y}$ pulses is
\begin{equation}
	S_x(N)=\int_{-\infty}^{\infty}p(\omega)\left[\mathcal{U}_{\mathrm{XY8}}^N(\omega)R\!\left(\hat{n}_+(\omega),\theta_{\pi/2}(\omega)\right)\hat{z}\right]_x\,\mathrm{d}\omega,
\end{equation}
where $R(\hat{n}_+(\omega),\theta_{\pi/2}(\omega))$ denotes the $(\pi/2)_y$ preparation pulse. Here, $S_x$ is normalized relative to the total ensemble, such that $S_x=1$ corresponds to all spins being fully polarized along $+x$. For $\Omega=(2\pi)\,65$\,MHz, the initial transverse polarization is $S_x(0)\approx0.57$ [Fig.~\ref{fig:supp_driven_fraction}]. Following the rapid initial transient, the signal fluctuates around a residual value, $S_x\approx0.34$. 

Based on this analysis, we estimate ratio of $\tilde{\rho}/\rho \approx 0.34$ at $\Omega = (2\pi)\,65$\,MHz where \(\tilde{\rho}\) denotes the density of \emph{driven} spins, while \(\rho\) denotes the total density. 
This value is consistent with the expectation that the microwave drive predominantly addresses a single hyperfine manifold, corresponding to approximately 3/8 of total spins. 
We therefore incorporate this correction when estimating the total \vbm density, as described in the following section.

\subsection{Cluster discrete truncated Wigner approximation}

To simulate the XY-8 decoherence dynamics, we employ the cluster discrete truncated Wigner approximation (DTWA). 
In this section, we describe the numerical methods used to simulate the dynamics of our system, the disordered dipolar XXZ Hamiltonian: 
\begin{equation}
    H = \sum_{i<j} J_{ij}(\mathbf{r}_{ij})
    \left(
     S_i^x S_j^x
    + S_i^y S_j^y
    - S_i^z S_j^z
    \right).
    \label{eq:dtwa_hamiltonian}
\end{equation}
Here, $J_{ij}(\mathbf{r}_{ij}) = J_0 A_{ij}/r_{ij}^3$, where $J_0 = 2\pi \times 52~\mathrm{MHz}\cdot\mathrm{nm}^3$, $r_{ij} = |\mathbf{r}_i - \mathbf{r}_j|$ is the distance between spins $i$ and $j$, and $A_{ij} = 3\cos^2\theta_{ij} - 1$ is the angular factor ($\theta_{ij}$ represents the angle between the interspin displacement vector $\mathbf{r}_{ij} = \mathbf{r}_i - \mathbf{r}_j$ and the out-of-plane quantization axis $\hat{\mathbf{z}}$).

The spin positions are sampled independently from a uniform distribution at fixed density $\rho$ in a finite simulation box.
All observables are averaged over $100$ random spatial configurations, and $100$ stochastic phase-space trajectories are simulated for each spatial configurations. 
Our implementation of CDWTA mianly follows Refs.~\cite{Wu2025,Avi2025,Braemer2024,Schachenmayer2015,WURTZ2018341}.
The initial quantum state is sampled from 
\begin{equation}
    (s_x,s_y,s_z) \in \{(1,1,1),(1,1,-1),(1,-1,1),(1,-1,-1)\};
\end{equation}
for XY8 simulations and from
\begin{equation}
    (s_x,s_y,s_z) \in \{(1,1,1),(1,-1,-1),(-1,-1,1),(-1,1,-1)\};
\end{equation}
for the infinite temperature correlation function simulations. Each sample is evolved as a classical trajectory under the equations of motion generated by 
Eq.~\eqref{eq:dtwa_hamiltonian}. 
This method captures the mean-field dynamics of one- and two-point observables and allows access to system sizes much larger than exact diagonalization approach.

To reduce finite-size effects, we impose periodic boundary conditions on the simulation cell. 
For each pair of spins $i,j$, the effective dipolar coupling is evaluated by summing over periodic images,
\begin{equation}
J_{ij}^{\mathrm{PBC}}=\sum_{\mathbf{n}}J\!\left(\mathbf{r}_{ij}+n_x L_x \hat{x}+n_y L_y \hat{y}+n_z L_z \hat{z}\right),
\label{eq:ewald_sum}
\end{equation}
where $\mathbf{r}_{ij}=\mathbf{r}_i-\mathbf{r}_j$, and $\mathbf{n}=(n_x,n_y,n_z)$ labels the periodic images. 
In our simulations, we include the nearest periodic images with $n_x,n_y,n_z\in\{-1,0,1\}$, corresponding to $27$ total images including the central simulation cell. 
The self-interaction term for $i=j$ in the central cell is excluded.

We tested finite-size convergence by comparing simulations with $N\approx 50$, $100$, and $200$ spins at fixed density and with the same periodic-image summation. Within the statistical uncertainty, the $N\approx100$ and $N\approx 200$ results agree for both the coherence decay and the local correlation functions over the time window relevant to the experiment (about $4\,\mathrm{\mu s}$). We therefore use $N\approx 100$ for the main numerical results.

For a three-dimensional spin ensemble with dipolar interactions $J(r)=J_0/r^3$, the typical interspin separation scales as $r_{\mathrm{typ}}\propto\tilde{\rho}^{-1/3}$, giving a characteristic interaction strength $J_{\mathrm{typ}}\sim J_0/r_{\mathrm{typ}}^3\propto\tilde{\rho}$. Provided that the short-distance cutoff is much smaller than $r_{\mathrm{typ}}$, the interaction-limited coherence time therefore scales as $T_{\mathrm{2,V_B^-}}^{\mathrm{XY8}}\sim1/J_{\mathrm{typ}}\propto1/\tilde{\rho}$. Our cDTWA simulations yield $T_{\mathrm{2,V_B^-}}^{\mathrm{XY8}}\approx3.8\times10^2\,\mathrm{ns}$ at a defect density of $\tilde{\rho}\approx17\,\mathrm{ppm}$.

We therefore use this result a reference to estimate the \vbm density from the measured $T_2^\mathrm{XY8}$. 
The simulations predict interaction-induced coherence time $T_\mathrm{2,V_B^-}(\mathrm{ns}) = A/\tilde{\rho}$ where $A = 6.5\times 10^3\,(\mathrm{ns\cdot ppm})$. Here $\tilde{\rho}$ is the density of \emph{driven} spins (in ppm), which we estimate to be approximately 34\% of the total defect density, due to the aforementioned partial driving.
Combining this with the observed nuclear spin-induced decoherence (samples L2, L3, and M2), we predict 
\begin{equation}
T_2^\mathrm{XY8} = 1/(T_\mathrm{2,V_B^-}^\mathrm{-1}+T_\mathrm{2,nuc}^\mathrm{-1})=1/(\tilde{\rho}/A+1/850\,\mathrm{ns})\, . 
\end{equation}
Fig.~2(b) in the main text shows the relationship between $T_2^\mathrm{XY8}$ and $\rho\approx \tilde{\rho}/0.34$, illustrating that the nuclear-spin-induced coherence baseline obscures density estimation in the dilute regime below a few ppm.
Applying this calibration yields $\rho=27$\,ppm for M3 and 68\,ppm for H3, corresponding to average inter-defect spacing of $\langle r \rangle_\mathrm{3D}=7\,\mathrm{nm}$ and 5\,nm, respectively [Table.~1 in the main text]. 
Notably, the extracted density does not scale linearly with neutron irradiation fluence, suggesting that a substantial fraction of the created boron vacancies possibly remain in charge states other than \vbm, consistent with previous reports~\cite{gong2023,carbone2025,Melendez2026}.

\subsection{XY-8 decoherence induced by nuclear-spin dynamics}\label{sec:nuclear_spin_limited_xy8}
The dilute \vbm samples exhibit an approximately density-independent XY-8 coherence time of $T_2^{\mathrm{XY8}}\approx850\,\mathrm{ns}$ [Fig.~\ref{fig:s2_s5_DROID_XY-8.pdf}], suggesting a residual decoherence mechanism associated with the nuclear-spin environment. Nuclear-spin dynamics generate a fluctuating hyperfine field and therefore a time-dependent detuning of the \vbm electronic transition. This detuning affects both free evolution and microwave rotations, producing residual decoherence. We investigate this mechanism using an analytical stochastic-noise model and an exact-diagonalization simulation of one \vbm spin coupled to the first two nuclear coordination shells.

\subsubsection{Theoretical estimation on electron-mediated nuclear spin dynamics}

The first thing to note is that the direct dipolar interactions between nuclear spins are weak. 
For nearest-neighbor nuclear pairs \nfive-\nfive, \nfive-\bten, and \bten-\bten, the dipolar interactions are only $|d_{\mathrm{NN}}|/(2\pi)\approx70\,\mathrm{Hz}$, $|d_{\mathrm{NB}}|/(2\pi)\approx480\,\mathrm{Hz}$, and $|d_{\mathrm{BB}}|/(2\pi)\approx90\,\mathrm{Hz}$.  
Dynamics generated by these interactions are negligible on the sub-microsecond timescales of our \vbm decoherence measurements.
However, the hyperfine couplings to the electronic spin state of the \vbm are orders of magnitude stronger and generate nuclear spin dynamics on the relevant timescales.

To unpack this, consider the Hamiltonian of a single \vbm spin and its surrounding nuclear spin environment
\begin{equation}
    H = D_\mathrm{gs}\left(S^z \right)^2 + \gamma_e B^z S^z + \sum_j \gamma_{n,j} B^z I_j^z + \mathbf{S}\cdot \mathbf{b}
    \, ,
    \label{eq:Ham_VB_Nuc}
\end{equation}
where $\gamma_e$ and $\gamma_{n,j}$ are the gyromagnetic ratios of the electron and of the two species of nuclei [$\gamma_e /(2\pi) \approx 176$~GHz T$^{-1}$, $\gamma_n/(2\pi) \approx 4.32$~MHz T$^{-1}$ for \nfive and $\gamma_n/(2\pi) \approx 4.57$~MHz T$^{-1}$ for \bten].
The final term in the Hamiltonian encodes the hyperfine coupling through
\begin{equation}
    b^\alpha = \sum_j\sum_{\beta = x, y, z} A_j^{\alpha \beta} I_j^\beta 
    \, ,
\end{equation}
The hyperfine interaction strengths [Table~\ref{tab:hyperfine}] are taken from Ref.~\cite{ivady2020}, where they were estimated using density functional theory for the 36 nuclei closest to the vacancy.
The hyperfine detuning of the electron spin is captured by the term $S^z b^z$, and our object of interest is therefore the time-evolution of the operator $b^z$.

The large ground-state zero-field splitting $D_\mathrm{gs}/(2\pi)\approx 3.48\ {\rm GHz} \gg \vert A_j^{\alpha\beta}\vert$ suppresses direct spin exchange between the electron spin of the \vbm and the nuclear spins, but the electron spin still mediates interactions between nuclear spins. 
This is captured by an effective nuclear Hamiltonian, obtained at second order in perturbation theory
\begin{equation}
    H_{\rm eff}^{(0)} = -\frac{\lambda}{2} \left[\left(b^x\right)^2 + \left(b^y\right)^2 \right] - \frac{i \eta}{2} \left[b^x, b^y \right] + {\cal O}(\vert A^{\alpha\beta}\vert^3/D^2)
    \, ,
    \label{eq:eff_nuc_Ham}
\end{equation}
with $\lambda = \left[D-\gamma_eB^z \right]^{-1} + \left[D+\gamma_eB^z \right]^{-1}$ and $\eta = \left[D-\gamma_eB^z \right]^{-1} - \left[D+\gamma_eB^z \right]^{-1}$.
The commutator $\left[b^x, b^y\right]$ only contributes to self-interactions, whereas the quadratic terms $\left(b^{x,y} \right)^2$ encode interactions between nuclear spins. 
We have dropped the Zeeman term of the nuclear spins as the splitting it generates between nuclear spins is small.

$H_{\rm eff}^{(0)}$ is the effective nuclear spin Hamiltonian when the electron spin is in the $m_s=0$ state. 
If the electron spin is instead initialized in $m_s=\pm 1$, the effective Hamiltonian includes a first-order term $\pm b^z$ that directly suppresses the dynamics of the hyperfine detuning (which is exactly $b^z$).
To characterize the fluctuations of the hyperfine detuning we therefore only consider $H_{\rm eff}^{(0)}$ and estimate the infinite-temperature autocorrelation function $C_{b^z}(t)=\langle b^z(t) b^z(0)\rangle_\infty$. 
A short-time expansion of the autocorrelation function gives
\begin{equation}
	C_b(t) =C_0-\frac{\mu_2 t^2}{2}+O(t^4) \approx C_0 \left(1- \frac{t^2}{\tau_g^2} \right)
    \, .
    \label{eq:HypDetExp}
\end{equation}
The first term is the variance of the hyperfine detuning,
\begin{equation}
    C_0= \left\langle \left(b^z\right)^2\right\rangle_\infty = \sum_j\sum_{\beta=x,y,z} \frac{I_j(I_j + 1)}{3} A_j^{z\beta}
    \, ,
\end{equation}
and the second spectral moment is 
\begin{equation}
    \mu_2=\left\langle\ddot b^z b^z\right\rangle_\infty=-\left\langle\left[H_{\mathrm{eff}}^{(0)},b^z\right]^2\right\rangle_\infty = \frac{{\rm Tr}\left(\left[H_{\rm eff}^{(0)}, b^z \right]^\dagger \left[H_{\rm eff}^{(0)}, b^z \right] \right)}{\prod_j (2I_j + 1)} 
    \, ,
\end{equation}
where we make use of the infinite-temperature trace property 
\begin{equation}
    {\rm Tr} \left(I^\alpha_j I^\beta_k \right) = \frac{(2I_j + 1) I_j (I_j+1)}{3} \delta_{jk} \delta_{\alpha \beta}
    \, .
\end{equation}
$I_j$ is the nuclear spin length (1/2 or 3 for \nfive and \bten respectively). 
Evaluating these expressions using hyperfine interactions computed through DFT~\cite{ivady2020}, we find $\sqrt{C_0}\approx 58$~MHz and $\tau_g=\sqrt{2C_0/\mu_2}\approx 0.5$~µs.
Our experimental Rabi frequency is $\Omega\approx 60$~MHz. 
In other words, the hyperfine detuning typically changes by an amount of order $\Omega$ in a time of approximately 0.5~µs. 
The microwave driving is only efficient for detunings $\lesssim \Omega$, and this thus immediately provides an estimate for the nuclear limited coherence time: $T_2\approx 0.5$~µs.

To complement this simple estimate we now turn to exact numerical time evolution of one \vbm and its nine strongest coupled nuclear spins, with dynamics described by the Hamiltonian in Eq.~\eqref{eq:Ham_VB_Nuc}. 
We note that including only the nine nuclei that are closest to the \vbm defect and ignoring couplings to farther nuclei changes $C_0$ and $\mu_2$ [as defined in Eq.~\eqref{eq:HypDetExp}] by less than 10\% each. 
This motivates our decision to only consider two shells of nuclei in the ensuing numerical simulations.

\begin{table}[]
    \centering
    \begin{tabular}{|c|c|c|c|c|c|c|c|}
     \hline
       \, Shell \, & \, Species \, & \, Number \, & \, Distance (nm) \, & \, $\left\vert A^{\pm \pm}\right\vert$ (MHz) \, & \, $\left\vert A^{+-}\right\vert $ (MHz) \, & \, $\left\vert A^{zz}\right\vert$  (MHz) \,  \\
       \hline
       \hline
        1 & \nfive & 3 & 1.51 & 15.9 & 48.2 & 67.1 \\
        \hline
        2 & \bten & 6 & 2.48 & 0.61 & 0.27 & 1.54 \\
        \hline
        3 & \nfive & 3 & 2.90 & 0.23 & 0.36 & 0.59 \\
        \hline
        4 & \nfive & 6 & 3.82 & 0.87 & 4.00  & 6.28 \\
        \hline
        5 & \bten & 3 & 4.32 & 0.11 & 0.09  & 0.58 \\ 
        \hline
        6 & \bten & 3 & 4.32 & 0.06 & 0.10 & 0.42 \\
        \hline
        7 & \bten & 6 & 4.99 & 0.10 & 0.42 & 0.57 \\
        \hline
        8 & \nfive & 6 & 6.29 & 0.07 & 0.25 & 0.35 \\
        \hline

    \end{tabular}
    \caption{The hyperfine interaction strengths of a \vbm center to the 36 closest nuclei, here separated into 8 groups based on lattice symmetry. Only nuclei in the same layer as the \vbm are included. Data from Ref.~\cite{ivady2020}. }
    \label{tab:hyperfine}
\end{table}

\subsubsection{Exact-diagonalization numerical simulation}

We simulate the coupled electronic and nuclear dynamics generated by Eq.~\eqref{eq:Ham_VB_Nuc}, retaining three first-shell $^{15}\mathrm{N}$ and six second-shell $^{10}\mathrm{B}$ nuclei. 
We use Krylov subspace method build in numpy to evaluate the free evolution part. The electronic spin is initially in $|m_s=0\rangle$, and the nuclear bath is maximally mixed; numerically, we evaluate this bath average using random-oriented nuclear spin coherent states.

To include finite-bandwidth pulse errors, we construct a separate electronic rotation for every nuclear computational basis state $|\mathbf{m}\rangle=|m_1,\ldots,m_9\rangle$. 
The microwave carrier frequency, \(\nu_{\mathrm{MW}}\), is set to the center of the driven hyperfine peak arising from coupling to the first-shell \nfive nuclei. 
The detuning assigned to each basis state is
\begin{equation}
	\Delta_{\mathbf{m}}=D_\mathrm{gs}-\gamma_e B^z-\sum_{i=1}^{9}A_i^{zz}m_i-\nu_{\mathrm{MW}}+\xi_{\mathbf{m}}.
\end{equation}
The additional offsets $\xi_{\mathbf{m}}$ phenomenologically represent unresolved static broadening from nuclei outside the simulated shells and smooth the discrete cluster spectrum. We sample them independently from a Lorentzian distribution $p(\xi)=\Gamma_{\mathrm{out}}/[\pi(\xi^2+\Gamma_{\mathrm{out}}^2)]$, with half width at half maximum $\Gamma_{\mathrm{out}}=12\,\mathrm{MHz}$. Together with the second-shell hyperfine distribution, this gives a selected-line half width of approximately $20\,\mathrm{MHz}$. Those offsets are totally static. Each offset is sampled once per realization and reused in the preparation pulse, every XY-8 pulse cycle, and both readout branches (i.e., bright and dark signals). These offsets enter only the pulse matrices; free evolution is generated by the explicit two-shell Hamiltonian. This construction retains quantum dynamics within the first two shells while modeling the additional spectral broadening through the control pulses.

For a nominal rotation angle $\theta$ and Rabi-frequency $\Omega$, the pulse duration is $t_\theta=\theta/\Omega)$. In each nuclear configuration, the pulse matrix is

\begin{equation}\label{eq:supp_nuclear_detuned_pulse}
	U_{\phi,\mathbf{m}}(\theta)=\exp\left[-\frac{i\theta}{2}\left(\sigma_\phi+\frac{\Delta_{\mathbf{m}}}{\Omega}\sigma_z\right)\right]={
\begin{pmatrix}c_{\mathbf{m}}-id_{\mathbf{m}}s_{\mathbf{m}}/q_{\mathbf{m}}&-ie^{-i\phi}s_{\mathbf{m}}/q_{\mathbf{m}}\\-ie^{i\phi}s_{\mathbf{m}}/q_{\mathbf{m}}&c_{\mathbf{m}}+id_{\mathbf{m}}s_{\mathbf{m}}/q_{\mathbf{m}}\end{pmatrix}}.
\end{equation}
Here, $d_{\mathbf{m}}=\Delta_{\mathbf{m}}/\Omega$, $q_{\mathbf{m}}=\sqrt{1+d_{\mathbf{m}}^2}$, $c_{\mathbf{m}}=\cos(\theta q_{\mathbf{m}}/2)$, and $s_{\mathbf{m}}=\sin(\theta q_{\mathbf{m}}/2)$. The full \vbm--nuclear pulse operator is $R_\phi(\theta)=\sum_{\mathbf{m}}U_{\phi,\mathbf{m}}(\theta)\otimes|\mathbf{m}\rangle\langle\mathbf{m}|$, extended by the identity on $|m_s=+1\rangle$. Equation~\eqref{eq:supp_nuclear_detuned_pulse} includes both the detuning-induced tilt of the rotation axis and the change in rotation angle. It is applied to all nuclear configurations, so off-resonant hyperfine manifolds contribute according to their detuning.

To be explicit, let's lay out our pulse sequence. An initial $R_y(\pi/2)$ pulse prepares the electronic coherence. We then apply repeated XY-8 blocks with pulse ordering $X,Y,X,Y,Y,X,Y,X$, free intervals $\tau$ between pulses, and half intervals $\tau/2$ at the beginning and end of each block. The nuclear configuration is held fixed during each analytic pulse, while the coupled electronic and nuclear dynamics are propagated during every free interval. In the calculation, the evolution time is $t=8N\tau$, where $N$ is the number of XY-8 blocks. For simulation, we use $\tau=18\,\mathrm{ns}$ -- the sum of finite pulse duration $\tau_\pi=8\,\mathrm{ns}$ and inter-pulse duration $\tau_0=10\,\mathrm{ns}$, based on the experimental pulse settings.

We calculate the differential signal using two final $\pi/2$ pulses with opposite microwave phases. Define $R_{\pm y}=R_{\phi=\pm\pi/2}(\pi/2)$ and the electronic population-difference operator $Z=|0\rangle\langle0|-|-1\rangle\langle-1|$, with zero weight on $|+1\rangle$. For the joint state $\rho(t)$ immediately before readout, the measured branches and their difference are
\begin{equation}
	S_\pm(t)=\overline{\operatorname{Tr}\left[Z R_{\pm y}\rho(t)R_{\pm y}^\dagger\right]},~ S_{\mathrm{diff}}(t)=S_-(t)-S_+(t).
\end{equation}
The overline denotes averaging over the nuclear states and static pulse-detuning realizations. Reversing the microwave phase reverses the transverse drive while keeping the detuning term unchanged. Consequently, the two detuned readout pulses are generally not mutual inverses, and their configuration-dependent response is retained in the differential observable. For ideal selective preparation and readout, $S_{\mathrm{diff}}(0)=2f_{\mathrm{sel}}$, where $f_{\mathrm{sel}}=3/8$ is the selected hyperfine manifold fraction of microwave driving. With detuned pulses, the raw differential signal need not begin at this value.

\begin{figure}[H]
    \centering
    \includegraphics[width=0.67\linewidth]{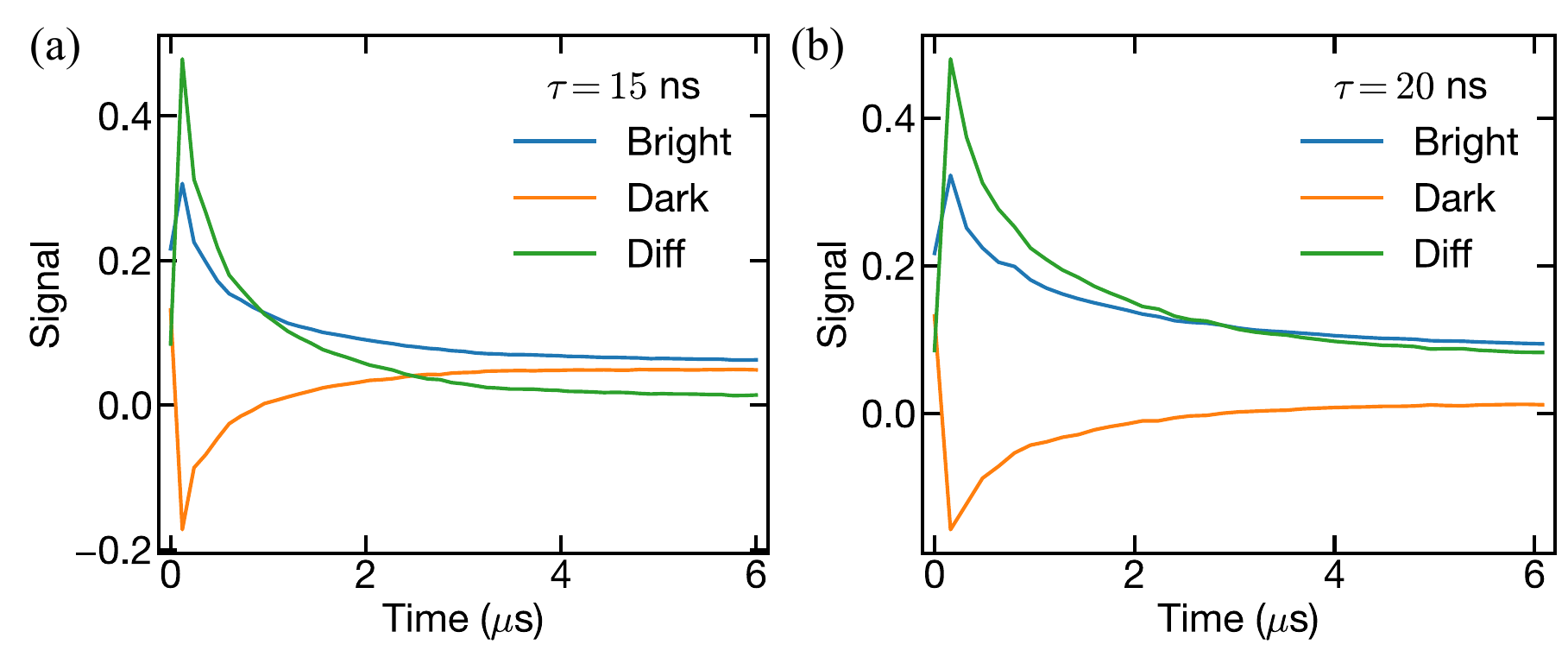}
    \caption{Exact-diagonalization simulations of XY-8 decay for a coupled electron–nuclear spin system including first-shell \nfive and second-shell \bten nuclear spins, with a Rabi frequency of $\Omega=65$\,MHz and (a) $\tau=15$\,ns and (b) $\tau=20$\,ns. Here, $\tau=\tau_{\pi}+\tau_0$, where $\tau_{\pi}=8$\,ns is the $\pi$-pulse duration and $\tau_0$ is the interpulse spacing.}
    \label{fig:supp_T2nuc}
\end{figure}

The simulated differential signals are shown in Fig.~\ref{fig:supp_T2nuc}(a,b). They exhibit an initial overshoot followed by slower decay. At long times, the bright- and dark-state readout signals retain a small but finite separation, which we interpret as a finite-size effect of the restricted nuclear spin cluster. The decay is not strictly exponential. We therefore characterize it by the time at which the signal falls to its plateau value plus $1/e$ of the difference between its maximum and plateau values. The raw simulation data give $T_{1/e}\approx0.6\,\mu\mathrm{s}$ for $\tau=15\,\mathrm{ns}$ and approximately $0.9\,\mu\mathrm{s}$ for $\tau=20\,\mathrm{ns}$. These results establish a characteristic nuclear-spin-induced decay scale of order $1\,\mu\mathrm{s}$ within the two-shell model.

\subsection{Comparison of Density Estimation Methods}\label{supp_sec3_v0}

Estimating the density of \vbm ensembles has remained challenging due to the lack of direct characterization methods and the absence of single-defect observations. 
Both defect generation technique and density-estimation method differ from study to study~\cite{gong2023,Durand2023,carbone2025,Melendez2026,Sun2025,Patra2026}. As a result, direct comparison between reported densities is nontrivial. 
Table~\ref{tab:density_estimate_comparison} summarizes the key parameters and density estimates reported in previous works.
Notably, many previous studies report densities exceeding hundreds of ppm, whereas our estimates indicate much lower densities on the order of tens of ppm. 
Here, we compare our approach with existing density estimate methods to better understand the origin of this discrepancy. 
In particular, we discuss possible limitations of each approach and show that the resulting density estimates cannot be directly compared.

\begin{table}[hbtp]
\centering
\small
\begin{tabularx}{\textwidth}{c|c|c|c|c}

\hline
Ref. & Defect fabrication method & Density (ppm) & Estimation method & Assumption\\
\hline

\multirow{3}{*}{This work}
& \multirow{2}{*}{h\bten\nfive, Neutron, $1400\,\mathrm{nm}^{-2}$}
& \multirow{2}{*}{27}
& \multirow{2}{*}{XY-8 measurements}
& Accounts for the $T_2^\mathrm{XY8}\sim1$\,µs limit\\
& \multirow{2.5}{*}{h\bten\nfive, Neutron, $8400\,\mathrm{nm}^{-2}$}
& \multirow{2.5}{*}{68}
& \multirow{2.5}{*}{Cluster DTWA simulation}
& imposed by hyperfine-mediated \\
& 
& 
& 
& nuclear-spin dynamics. \\

\hline

\multirow{3}{*}{\cite{gong2023}}
& $\mathrm{hBN_\mathrm{nat}}$, He$^+$, 3\,keV, 0.3\,$\mathrm{ion}\cdot\mathrm{nm}^{-2}$
& $123^{+8}_{-8}$
& \multirow{2}{*}{XY-8 measurements}
& Assumes that $T_2^\mathrm{XY8}$ is limited by \\
& $\mathrm{hBN_\mathrm{nat}}$, He$^+$, 3\,keV, 1.1\,$\mathrm{ion}\cdot\mathrm{nm}^{-2}$
& $149^{+25}_{-21}$
& \multirow{2.5}{*}{Krylov-subspace method} 
& \vbm-\vbm dipolar interactions in the \\
& $\mathrm{hBN_\mathrm{nat}}$, He$^+$, 3\,keV, 10\,$\mathrm{ion}\cdot\mathrm{nm}^{-2}$
& $236^{+35}_{-31}$
&  
& presence of static disorder. \\
\hline

\multirow{3}{*}{\cite{Durand2023}}
& \multirow{3}{*}{h\bten{N}, Neutron, $260\,\mathrm{nm}^{-2}$}
& \multirow{3}{*}{500}
& \multirow{3}{*}{ODMR $E$-splitting}
& Neglects other charged defects. \\
&
&
&
& Assumes a random spatial \\
&
&
&
& distribution of charges.\\
\hline

\multirow{4}{*}{\cite{carbone2025}}
& $\mathrm{hBN_\mathrm{nat}}$, He$^+$, 30\,keV, 312\,$\mathrm{ion}\cdot\mathrm{nm}^{-2}$
& 53
& 
& {Assumes that background charge} \\
& $\mathrm{hBN_\mathrm{nat}}$, He$^+$, 30\,keV, 62.4\,$\mathrm{ion}\cdot\mathrm{nm}^{-2}$
& 11
& ODMR $E$-splitting 
& {density is independent of} \\
& $\mathrm{hBN_\mathrm{nat}}$, He$^+$, 30\,keV, 31.2\,$\mathrm{ion}\cdot\mathrm{nm}^{-2}$
& 5.4
& (with background charges) 
& {irradiation dose. Assumes a random} \\
& $\mathrm{hBN_\mathrm{nat}}$, He$^+$, 30\,keV, 12.5\,$\mathrm{ion}\cdot\mathrm{nm}^{-2}$
& 1.8
& 
& spatial distribution of charges.\\
\hline

\cite{Melendez2026}
& $\mathrm{hBN_\mathrm{nat}}$, He$^+$, 30\,keV, 50\,$\mathrm{ion}\cdot\mathrm{nm}^{-2}$
& 220
& \nvm-\vbm cross-relaxation
& Cross-relaxation arises solely from $\mathrm{V_B^-}$. \\
\hline

\cite{Sun2025}
& $\mathrm{hBN_\mathrm{nat}}$, N$^+$, 2.5\,keV, 0.5\,$\mathrm{ion}\cdot\mathrm{nm}^{-2}$
& $487\pm54$
& \nvm-\vbm cross-relaxation
& Cross-relaxation arises solely from $\mathrm{V_B^-}$. \\
\hline

\multirow{2}{*}{\cite{Patra2026}}
& \multirow{2}{*}{$\mathrm{hBN_\mathrm{nat}}$, N$^+$, 30\,keV, 0.01--11.5\,$\mathrm{ion}\cdot\mathrm{nm}^{-2}$}
& \multirow{2}{*}{0.01--2200}
& \multirow{2}{*}{Raman and PL spectra}
& Does not consider high-dose ion \\
& 
& 
& 
& implantation or neutron irradiation.
\\
\hline

\end{tabularx}

\caption{Comparison of three-dimensional \vbm density estimates reported in the literature~\cite{gong2023,Durand2023,carbone2025,Melendez2026,Sun2025,Patra2026}.}

\label{tab:density_estimate_comparison}

\end{table}

\subsubsection{XY-8 coherence measurements}
Similar to our work, Ref.~\cite{gong2023} used the XY-8 coherence time of \vbm\, ensembles to estimate their density. A direct comparison, however, is complicated by the different defect-generation methods employed. While our samples were created via neutron irradiation, Ref.~\cite{gong2023} used 3\,keV $\mathrm{He}^{+}$ ion implantation with varying implantation doses. Despite observing comparable values of $T_2^\mathrm{XY8}$, the reported \vbm\, densities are still generally much higher than those obtained in our work (Table~\ref{tab:density_estimate_comparison}).

A key source of this discrepancy is the treatment of nuclear spin noise. In our analysis, we explicitly account for the residual decoherence arising from the nuclear spin dynamics, which we calibrate as $T_{2,\mathrm{nuc}}^\mathrm{XY8}\approx850$\,ns [Fig.~2(c) in the main text; Sec.~\ref{supp_sec4_v0}]. We then isolate the interaction-induced contribution from \vbm\, spins through
$T_{2,\mathrm{VB^-}}^\mathrm{XY8}
=
\left(
{1}/{T_2^\mathrm{XY8}}
-
{1}/{T_{2,\mathrm{nuc}}^\mathrm{XY8}}
\right)^{-1}$,
and estimate the \vbm density using
$\rho={A}/{T_{2,\mathrm{VB^-}}^\mathrm{XY8}}$ with $A = 6500/0.34\,(\mathrm{ppm \cdot ns})$ [see Sec.~\ref{supp_sec4_v0}]. 
In contrast, Ref.~\cite{gong2023} estimates the \vbm density by assuming that the measured XY8 coherence time is limited by \vbm--\vbm dipolar interactions, while treating the nuclear-spin-induced disorder as static and accounting for finite-pulse effects. This approach therefore neglects decoherence arising from nuclear-spin dynamics.

A subsequent study on isotopically purified samples reported substantially longer XY-8 coherence times in $\mathrm{h}^{10}\mathrm{B}^{15}\mathrm{N}$ than in natural hBN for comparable $\mathrm{He}^{+}$ implantation parameters~\cite{gong2024}. 
The spin coherence of \vbm defects is known to be limited by magnetic fluctuations arising from the surrounding nuclear spin bath, motivating the use of isotopic engineering. 
In particular, compared to naturally abundant hBN, isotopically enriched $\mathrm{h}^{10}\mathrm{B}^{15}\mathrm{N}$ often exhibits reduced hyperfine-induced spectral broadening and improved spin coherence properties including XY-8 measurements~\cite{gong2024,clua2023}.
This observation further supports our conclusion that nuclear-spin dynamics contribute to the measured XY-8 decay and needs be accounted for when extracting \vbm densities.
Additional differences may arise from the numerical methods used to relate coherence times to spin densities, as well as from pulse imperfections in the experiments. 

Notably, Ref.~\cite{gong2023} also estimated a relatively low fraction of negatively charged \vbm\ defects relative to the total boron-vacancy population, $\eta=\rho_{\mathrm{V_B^-}}/\rho_{\mathrm{V_B}}$, with $\eta$ decreasing to below a few percent at higher implantation doses. This trend is consistent with our observation that the density of negatively charged \vbm\ defects does not scale linearly with irradiation fluence and suggests that \vbm\ may not be the dominant charge state~\cite{Weston2018}.

\subsubsection{ODMR E-splitting measurements}

\begin{figure}[h]
    \centering
    \includegraphics[width=1.0\textwidth]{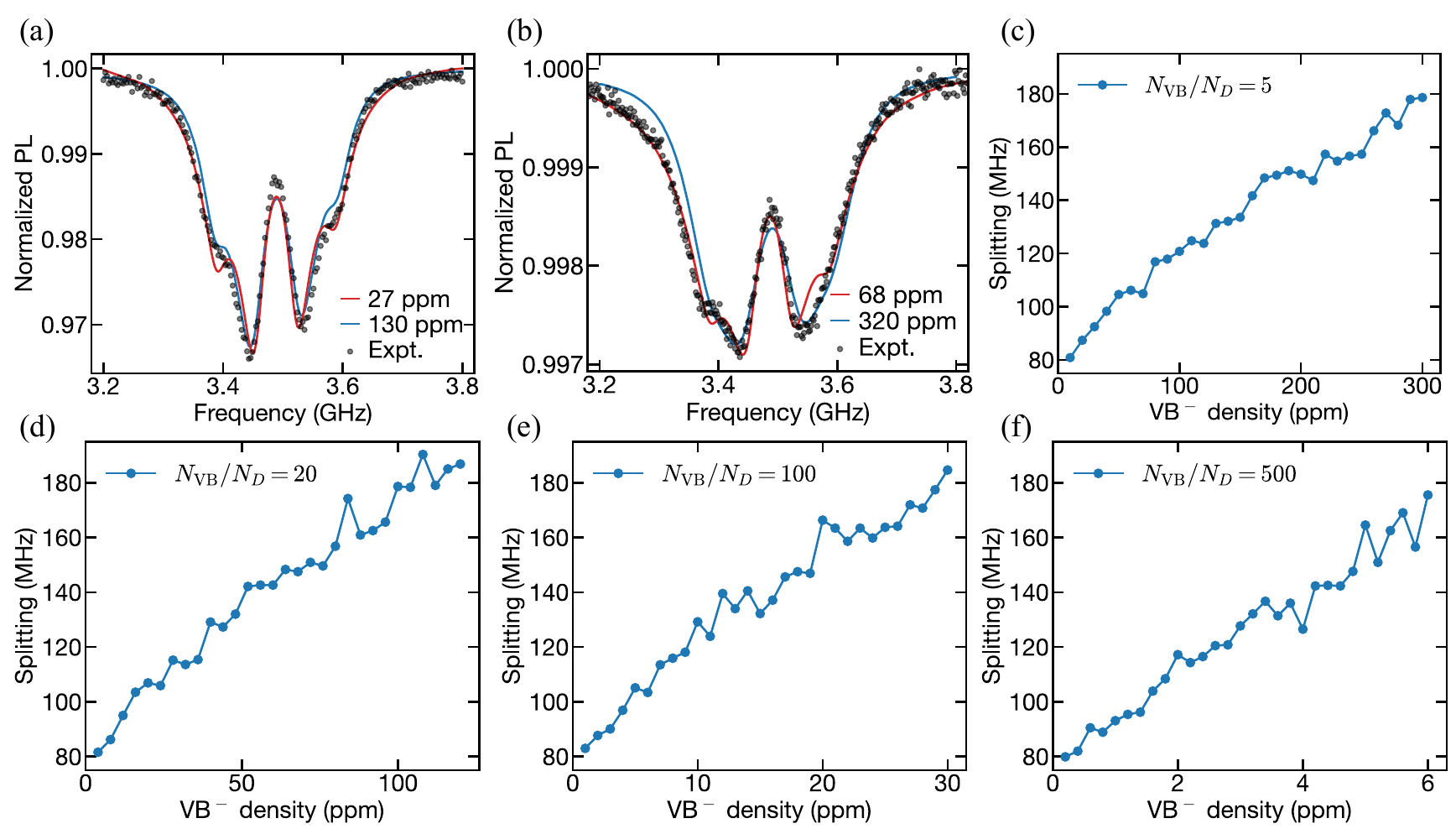}
    \caption{Estimation of \vbm density from ODMR $E$-splitting measurements: (a,b) Measured zero-field ODMR spectra of samples M3 and H3, together with simulated spectra obtained using our model with donor-to-vacancy ratios of 20 and 30, respectively, corresponding to \vbm densities of 27 and 68 ppm (red lines). For comparison, the conventional model assuming a donor-to-vacancy ratio of unity yields substantially higher densities of 130 and 320 ppm, respectively (blue lines). (c–f) Simulated $E$-splitting as a function of \vbm density obtained from Monte Carlo calculations for different donor-to-vacancy ratios $N_D/N_{\mathrm{V_B}}$.}\label{supp_ESR}
\end{figure}

Another widely used approach estimates the \vbm\ density from the ODMR $E$-splitting, which is assumed to arise from local electric fields generated by nearby charged defects~\cite{gong2023,Durand2023,carbone2025,udvarhelyi2023}. As in analogous methods for \nvm\ centers in diamond~\cite{Block2021,Mittiga2018}, converting the measured splitting into a defect density requires a microscopic model of the local charge distribution.

To extract defect densities, Ref.~\cite{Durand2023} models the local charge environment by distributing positive and negative charges randomly around a central \vbm\ defect~\footnote{On the other hand, Ref.~\cite{gong2023} use a local charge environmental model to determine the electric field susceptibility $d_\perp = 40\,\mathrm{Hz/(V\cdot cm^{-1})}$ based on the \vbm\, density estimated from the XY-8 measurements.}. 
For each realization, the resulting electric field is calculated and the corresponding spin Hamiltonian is solved (see below); and finally averaging the Lorentzian broadened spectra over many charge realizations then yields the ensemble ODMR spectrum. The \vbm-defect density $\rho_c$ obtained from fitting the measured ODMR spectrum is then converted into an estimate of the \vbm density.

There are two major assumptions involved: Firstly, this is primarily an estimate of the density of negatively charged defects. Mapping this to the \vbm density assumes that those are the dominant negative defect species. Secondly, it is assumed that positive and negative charges are uniformly distributed in space. 
However, charge neutrality does not necessarily imply spatial independence.
In the language of solid-state defects there are donor defects which can donate electrons and become positively charged, and acceptor defects that receive those electrons and become negatively charged. 
If the density of donors is greater than the density of acceptors, $\rho_D > \rho_A$, only a fraction $\rho_A/\rho_D$ of donors will become positively charged. 
Equivalently, if $\rho_A>\rho_D$, not all acceptors will receive an extra electron. 
In either case, Coulomb interactions favor charge configurations in which negatively charged defects are located closer to positively charged donors, leading to spatial correlations between the two charge species.
Importantly, Coulomb interactions between charged defects can be significant at nanometer separations. For example, the electrostatic interaction energy between two unit charges separated by $5$~nm corresponds to approximately $700$~K for a relative dielectric constant of $\epsilon_r\sim5$, exceeding the thermal energy at room temperature.
The independent random-charge model is only recovered in the case $\rho_{A}=\rho_D$. This distinction is particularly relevant for \vbm\ defects in hBN, where the charge-state distribution and the microscopic origins of donor defects remain poorly understood~\cite{Weston2018,strand_properties_2019}.

At zero magnetic field, the \vbm\ ground-state Hamiltonian reads
\begin{equation}
    H = D_\mathrm{gs}(S^z)^2 + \Pi_x((S^y)^2-(S^x)^2) + \Pi_y(S^xS^y+S^yS^x) + \sum_{i=1}^{3} A^{zz}I_i^zS^z,
\end{equation}
where $\Pi_{x,y}=d_\perp E_{x,y}$ describe the coupling to the local transverse electric field, with susceptibility $d_\perp = 4.0\times 10^{-7}\,\mathrm{MHz/(V/m)}
$~\cite{gong2023}. For simplicity, we only retain the secular hyperfine coupling to the three nearest-neighbor $^{15}\mathrm{N}$ nuclear spins to compute the ODMR spectrum. One can assign a Lorentzian broadening to each hyperfine-resolved transition (defined by three $^{15}\mathrm{N}$'s total $m_I$), without explicitly diagonalizing the full nuclear spin bath.
One remark: owing to the mirror symmetry of the defect about the $xy$-plane, the longitudinal electric-field susceptibility vanishes ($d_\parallel=0$), such that only the transverse electric-field components contribute to the electric-field-induced splitting.

The transverse electric field mixes the $|m_s=\pm1\rangle$ states into eigenstates $|+\rangle$ and $|-\rangle$, giving two transition frequencies $\nu_\pm=D_\mathrm{gs}\pm E$, where $E=\sqrt{\Pi_x^2+\Pi_y^2}=d_\perp E_\perp$. Furthermore, hyperfine coupling introduces additional structure within these two branches, and the broadened transitions together produce the characteristic zero-field ODMR spectrum [Fig.~\ref{supp_ESR}(a,b)].

To incorporate this effect, we first generate random positions $\{\mathbf{R}_j\}_{j=1}^{N_D}$ for the donors and $\{\mathbf{v}_a\}_{a=1}^{N_{\mathrm{V_B}}}$ for all boron vacancies, and hold both sets of positions fixed. A charge configuration $\mathcal{C}=\{\mathbf{r}_i\}_{i=1}^{N_D}$ specifies the subset of vacancy sites that are negatively charged, with $\mathcal{C}\subset\{\mathbf{v}_a\}$; the remaining vacancies are neutral. We assume that these charge occupations follow the conditional Boltzmann distribution
\begin{equation}
    P\!\left(\mathcal{C}\mid\{\mathbf{R}_j\},\{\mathbf{v}_a\}\right) = \frac{1}{Z}\exp\!\left[-\frac{U(\mathcal{C})}{k_BT}\right],
\end{equation}
where $Z$ normalizes the distribution over all allowed occupations and the configuration-dependent electrostatic energy is
\begin{equation}
    U(\mathcal{C}) = \frac{e^2}{4\pi\epsilon_0\epsilon_r}\left[\sum_{1\leq i<j\leq N_D}\frac{1}{|\mathbf{r}_i-\mathbf{r}_j|} - \sum_{i=1}^{N_D}\sum_{j=1}^{N_D}\frac{1}{|\mathbf{r}_i-\mathbf{R}_j|}\right].
\end{equation}
The first term describes repulsion between negatively charged vacancies, and the second includes attraction between every negatively charged vacancy and every ionized donor. 
$\epsilon_r=6.93$ is the relative dielectric constant of hBN~\cite{gong2023}.
The donor--donor interaction is constant for fixed donor positions and therefore does not affect the relative probabilities of the charge configurations. In simulation, we sample this distribution using Metropolis Monte Carlo simulations at $T=300\,\mathrm{K}$. We vary the donor-to-vacancy ratio $N_D/N_{\mathrm{V_B}}$ while keeping the total number of donors fixed to $\sim900$. For each sampled charge configuration, we approximate the local electric field at each occupied vacancy by the contributions from its ten nearest ionized donors~\cite{gong2023}. We then follow the same procedure as in Refs.~\cite{gong2023,Durand2023} to calculate the ensemble ODMR spectrum, averaging the simulated spectra over $100$ donor--vacancy configurations. The resulting spectra are then broadened by a Lorentzian to extract the ODMR $E$-splitting as a function of the \vbm\ density and the donor-to-vacancy ratio $N_D/N_{\mathrm{V_B}}$.

We find that for $N_D/N_{\mathrm{V_B}}\sim 0.04$ (corresponding $N_{\mathrm{V_B}}/N_D\sim 25$), the \vbm densities extracted from the $E$-splittings are in good agreement with those independently obtained from XY-8 many-body noise spectroscopy [Fig.~\ref{supp_ESR}]. This donor fraction is consistent with previous reports that estimated relatively low charge-state efficiencies, $N_{\mathrm{V_B^-}}/N_{\mathrm{V_B}}\sim 0.002 - 0.1$~\cite{gong2023,carbone2025,Melendez2026}, suggesting that the assumption is physically reasonable.

Although the charge-state distribution of boron vacancies and the microscopic origin of donor defects remain incompletely understood, this analysis provides a plausible explanation for the discrepancy between density estimates obtained from ODMR $E$-splitting measurements and those extracted from XY-8 noise spectroscopy. In particular, it suggests that assuming a random charge distribution can lead ODMR-based approaches to systematically overestimate the \vbm density.

\subsubsection{\nvm-\vbm cross-relaxation measurements}

While XY-8 noise spectroscopy and ODMR $E$-splitting measurements are the standard approaches for spin-density estimation in systems such as \nvm centers, several alternative methods have been employed for \vbm\, ensembles.
One notable example is \nvm–\vbm cross-relaxation measurements, which estimate the \vbm density through \nvm-based $T_1$ relaxometry~\cite{Melendez2026,Sun2025}. 
In these experiments, a hybrid \nvm–\vbm system is created by bringing the \nvm sensor into direct contact with the hBN sample—either by transferring an hBN flake onto diamond or by positioning an \nvm scanning tip above the hBN—enabling the characterization of the local \vbm environment.
In this integrated \nvm–\vbm system, cross-relaxation occurs when the electronic transition frequencies of the two spin species become resonant. The measured relaxation rate of the \nvm center can then be expressed as
\begin{equation}
\frac{1}{T_1}
=
\frac{1}{T_1^{\mathrm{other}}}
+
\frac{1}{T_1^{\mathrm{CR}}},
\end{equation}
where $T_1^{\mathrm{other}}$ includes the intrinsic relaxation of the \nvm center as well as relaxation induced by ambient magnetic noise from the hBN environment, and $T_1^{\mathrm{CR}}$ denotes the cross-relaxation contribution arising from coupling to the \vbm\, ensemble.

Assuming dipole–dipole interactions between the \nvm probe and the \vbm bath as the dominant interaction, the ensemble-averaged cross-relaxation rate is given by~\cite{Zu2021,Melendez2026}
\begin{equation}
\frac{1}{T_1^{\mathrm{CR}}}
=
\left\langle
\left(\frac{J_0 A_j}{r_j^3}\right)^2
\frac{2}{\gamma+\Gamma_2^{\mathrm{NV}^-}+\Gamma_2^{\mathrm{V}_\mathrm{B}^-}}
\right\rangle,
\end{equation}
where $A_j$ is the angular factor between the \nvm center and the $j$-th \vbm\, spin, $\Gamma_2^{\mathrm{NV}^-}$ and $\Gamma_2^{\mathrm{V}_\mathrm{B}^-}$ are the transition linewidths, and $\gamma$ denotes the interaction-induced linewidth.

However, this approach relies on an indirect measurement of the \vbm ensemble through the \nvm probe and is therefore subject to several intrinsic limitations. First, the background contribution $T_1^{\mathrm{other}}$ must be carefully calibrated and separated from the cross-relaxation signal under varying experimental conditions. Second, converting $T_1^{\mathrm{CR}}$ into a \vbm\,density requires knowledge of the spatial distribution and distances between the \nvm\,probe and the \vbm\,spins, which are generally difficult to determine accurately.
Moreover, mechanisms other than \nvm–\vbm dipolar interactions can contribute to the observed \nvm relaxation. For example, fluctuating magnetic fields generated by surface charge traps, paramagnetic impurities, or other defect charge states (e.g., $\mathrm{V}_\mathrm{B}^{2-}$) may also enhance the measured relaxation rate, complicating the extraction of the intrinsic \vbm\, density.

\subsubsection{Raman spectroscopy}

Similar to the use of Raman spectroscopy in graphene to characterize crystal structure and defect densities~\cite{LUCCHESE20101592}, Ref.~\cite{Patra2026} investigated Raman signatures associated with \vbm defects in hBN. In addition to the well-known hBN Raman mode ($E_{2g}$), the study identified two defect-related peaks ($D1$ and $D2$) that were attributed to the presence of \vbm defects. This assignment was further supported by density functional theory (DFT) calculations and polarization-dependent Raman measurements, which linked these modes to the symmetry and vibrational characteristics of \vbm defects.
To estimate defect densities, Ref.~\cite{Patra2026} adopted a phenomenological model based on the evolution of irradiation-induced damaged regions, analogous to models developed for defect characterization in graphene~\cite{LUCCHESE20101592}. The density was inferred from the intensities of the $D1$ Raman mode and the measured PL signal.

However, this approach may not be generalized. First, the phenomenological model is expected to lose accuracy at high irradiation doses ($\gtrsim 1\,\mathrm{ion}/\mathrm{nm}^2$ for nitrogen ion implantation case), where increased lattice damage can lead to significant Raman peak broadening and PL saturation. Consequently, the extracted density may become unreliable in the high-density regime. 
Second, the method does not differentiate between distinct irradiation-induced defect species. In particular, its applicability to neutron-irradiated samples is limited, as neutron irradiation produces vacancies through mechanisms that differ fundamentally from those associated with ion implantation. 
Since multiple defect types can produce similar local lattice distortions and vibrational modes, they may produce similar Raman signatures, complicating the interpretation of the measured defect density.

\section{XY-8 Coherence Dependence on Effective Spin Dimensionality}\label{supp_sec5_v0}

\begin{figure}[hbtp]
    \centering
    \includegraphics[width=1.0\textwidth]{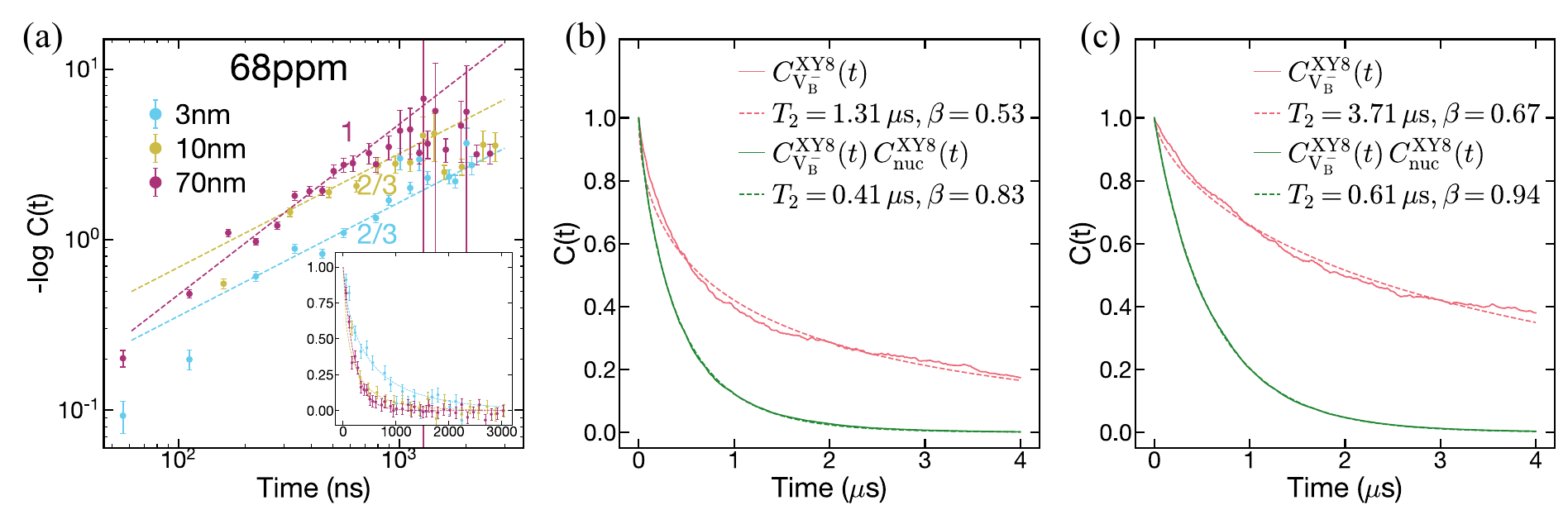}
    \caption{(a) Contrast measurements under XY-8 dynamical decoupling for our most irradiated sample, with estimated density $\rho=68$~ppm. We exfoliate flakes of varying thickness. The thin $d = 3$~nm sample (cyan) displays clear two-dimensional behavior and the thick $d = 70$~nm sample (purple) clear three-dimensional behavior, with stretch powers consistent with the predicted $D/3$. The contrast of the intermediate thickness $d = 10$~nm sample (mustard) initially drops rapidly, similar to the thick three-dimensional sample, but then slows down and the late time decay appears more consistent with a two-dimensional ensemble. (b) DTWA-simulated XY-8 coherence profiles for sample H2 ($\rho=68$\,ppm, $d=3$\,nm): the interaction-induced decay $C_{\mathrm{V_B^-}}^{\mathrm{XY8}}(t)$ (pink) and the total decay $C_{\mathrm{tot}}^{\mathrm{XY8}}(t)=C_{\mathrm{V_B^-}}^{\mathrm{XY8}}(t)\,C_{\mathrm{nuc}}^{\mathrm{XY8}}(t)$ including nuclear-spin-induced decoherence (green). The curves are fit to the stretched-exponential form $C(t)=\exp[-(t/T_2)^\beta]$. (c) DTWA-simulated XY-8 coherence profiles for sample M2 ($\rho = 27$\,ppm, $d=3$\,nm).
    }\label{fig:XY8_60h_10nm_included.pdf}
\end{figure}

In the main text we discussed dimensionality as a discrete property, contrasting two-dimensional and three-dimensional samples with each other. 
In reality, we can exfoliate samples with a range of thicknesses, allowing us to tune continuously between the thin two-dimensional limit and the bulk three-dimensional limit.
As the thickness of the sample decreases, the decoherence profile transitions between the three-dimensional $e^{-t/T_2}$ form and the two-dimensional $e^{-(t/T_2)^{2/3}}$ form. 
The effective spin volume is also reduced, leading to a weaker \emph{net} dipolar field on each \vbm defect and an increased $T_2$ decoherence time. 
These effects are captured in experiments using samples with intermediate thickness [Fig.~\ref{fig:XY8_60h_10nm_included.pdf}].
In the experimental system, the reduction of the net \vbm-\vbm interactions with decreasing sample thickness also means that at the same defect density the $T_2^{XY8}$ time may be interaction-limited in three dimensions while nuclear-spin limited in two dimension.
This is demonstrated by our intermediate density samples M2 and M3.
In fact, the impact of coherence decay due to nuclear spin dynamics is not negligible even in our most irradiated sample, where we estimate the \vbm density to be 68~ppm. 
In Fig.~\ref{fig:XY8_60h_10nm_included.pdf} we combine the coherence decay due to \vbm-\vbm interactions, computed with DTWA, with the estimated nuclear-spin induced decay and show that these processes are both important in our two-dimensional interacting ensemble. 

\section{Disorder Winding Pulse Sequence}\label{supp_sec7_v0}

We describe the disorder winding pulse sequence in detail and derive the expressions for the $C^{XY}$ and $C^{XZ}$ signals [Fig.~3(a) in the main text]. 
Here, $C^{XY}(t)$ signal is a linear combination of $S^x$ autocorrelations,  $\sum_i \langle S^x_i (t) S^x_i (0) \rangle$, and $S^y$ autocorrelations, $\sum_i \langle S^y_i (t) S^y_i (0) \rangle$, 
where $\langle \cdot \rangle$ denotes an infinite temperature average. Similarly, $C^{XZ}(t)$ signal is a linear combination of $S^x$ autocorrelations,  $\sum_i \langle S^x_i (t) S^x_i (0) \rangle$, and $S^z$ autocorrelations, $\sum_i \langle S^z_i (t) S^z_i (0) \rangle$.

For derivation, we decompose the sequence into two conceptual steps: (i) preparation of a randomized product states via the unitary operator $U$, and (ii) backward evolution of observable via the unitary operator $V^{\dagger}$. For sequential unitaries $U$ and $V$ acting on a density matrix $\rho$, the expectation of an observable $O$ becomes 
\begin{align}
    \mathrm{Tr}[\rho_\mathrm{final} O] = \mathrm{Tr}[VU \rho (VU)^\dagger O] = \mathrm{Tr}[VU \rho U^\dagger V^\dagger O] = \mathrm{Tr}[U\rho U^\dagger V^\dagger O V] = \mathrm{Tr}[\mathcal{U}(\rho) \mathcal{V}^{-1}(O)]
\end{align}
where we have used the cyclic property of trace. Here we define $\mathcal{U}(\rho) = U \rho U^\dagger$, and correspondingly (by definition $\mathcal{V}^{-1}(O) = V^\dagger O V$ since $V^{-1}=V^\dagger$).

\subsection{$C^{XY}$ measurement pulse sequence}

Pulse sequence proceeds as follows [top, Fig.~3(a) in the main text]: 
(1) prepare the spins polarized state along $y$; 
(2) apply disorder winding for a duration $\tau_\mathrm{wind}$; 
(3) evolve under the engineered $H_{XXZ}$ Hamiltonian via XY8 for time $t$; 
(4) apply a $\pi_x$ pulse; 
(5) perform disorder unwinding for the same duration $\tau_\mathrm{wind}$; 
(6) measure the $\sum_i S^y_i$ component.
Experimentally, step (1) is implemented by optical initialization with a green laser followed by a $(\pi/2)_x$ pulse. For step (6), an additional $(\pi/2)_{\pm x}$ pulse is applied for differential measurements, after which the PL is processed as 
\begin{equation}
C(t) = \frac{\mathrm{PL}(t)_\textrm{b,sig} - \mathrm{PL}(t)_\textrm{d,sig}}{\mathrm{PL}(t)_\textrm{b,ref} + \mathrm{PL}(t)_\textrm{d,ref}}
\end{equation}
where $\mathrm{PL_{sig}}$ denotes the photoluminescence signal acquired after the pulse sequences and $\mathrm{PL_{ref}}$ corresponds to the reference signal (i.e., maximum PL signal) obtained when the spins are polarized in the $m_s = 0$ state [Fig.~3(a) in the main text]. $\mathrm{PL_b}$ and $\mathrm{PL_d}$ represent the bright and dark PL signals, acquired with the last $(\pi/2)_\pm{x}$ pulses respectively.

First, we describe the preparation of the randomized state: $\mathcal{U}(\rho) = U\rho U^\dagger$,

1. Initialization: optical polarization initializes each spin along $+z$-axis, followed by a $\pi_x/2$ pulse, preparing the polarized state:
\begin{equation}
    \rho = \bigotimes_i \frac{1}{2}(I - S^y_i)
\end{equation}

2. Disorder winding: Under the on-site disorder $H_\textrm{dis} = \sum_i h_i S^z_i$, each spin gains a phase $\theta_i = h_i \tau_\mathrm{wind}$ during the winding time $\tau_\mathrm{wind}$. The density matrix becomes
\begin{equation}
    \rho = \bigotimes_i \frac{1}{2}(I + S^x_i(0) \sin\theta_i - S^y_i(0) \cos\theta_i),~\theta_i ~\mathrm{iid} \sim \mathrm{Uniform}[0, 2\pi]
\end{equation}
Thus, disorder winding prepares a randomized product state. 

3. Evolution under under $H_{XXZ}$: during the XY8 block,
\begin{equation}
    \rho(t) = \bigotimes_i \frac{1}{2}(I + S^x_i(t) \sin\theta_i - S^y_i(t) \cos\theta_i),~\theta_i ~\mathrm{iid} \sim \mathrm{Uniform}[0, 2\pi]
\end{equation}

We now describe the backward evolution of the observable: $\mathcal{V}^{-1}(O) = V^\dagger O V$, 

1. initial observable before the final readout pulse $(\pi/2)_{\pm x}$:
\begin{equation}
    O = \sum_i S^y_i(0)
\end{equation}

2. disorder unwinding:
\begin{equation}
    O = \sum_i S^x_i(0) \sin\theta_i + S^y_i(0) \cos\theta_i
\end{equation}

3. $\pi_x$ pulse: 
\begin{equation}
    O = \sum_i S^x_i(0) \sin\theta_i - S^y_i(0) \cos\theta_i
\end{equation}

Measurement outcome: the signal is 
\begin{equation}
    S(t) = \mathrm{Tr}[\rho(t)O]=\mathrm{Tr}\left[\bigotimes_i \frac{1}{2}(I + S^x_i(t) \sin\theta_i - S^y_i(t) \cos\theta_i) \sum_j (S^x_j(0) \sin\theta_j - S^y_j(0) \cos\theta_j)\right]
\end{equation}

Averaging over disorder $\{\theta_i\}$:
\begin{equation}
    =\left\langle\mathrm{Tr}\left[\bigotimes_i \frac{1}{2}(I + S^x_i(t) \sin\theta_i - S^y_i(t) \cos\theta_i) \sum_j (S^x_j(0) \sin\theta_j - S^y_j(0) \cos\theta_j)\right]\right\rangle
\end{equation}
\begin{equation}
    =\sum_j \left\langle\mathrm{Tr}\left[\bigotimes_i \frac{1}{2}(I + S^x_i(t) \sin\theta_i - S^y_i(t) \cos\theta_i) (S^x_j(0) \sin\theta_j - S^y_j(0) \cos\theta_j)\right]\right\rangle
\end{equation}

For $i\neq j$, independence of $\theta_i$ implies $\langle \sin\theta_i \rangle = \langle\cos\theta_i \rangle =  0$:
so these terms reduce to the trace of identity:
\begin{equation}
    \mathrm{Tr}\Bigg[\bigotimes_{i\neq j} \Bigg\langle\frac{1}{2}(I + S^x_i(t) \sin\theta_i - S^y_i(t) \cos\theta_i)\Bigg\rangle\Bigg] = \frac{1}{2^{N-1}}\mathrm{Tr}[I] = 2
\end{equation}

For $i=j$, using $\langle\cos^2\theta_j\rangle = \langle\sin^2\theta_j\rangle = {1}/{2}$, and $\langle\cos\theta_j \sin\theta_j\rangle = 0$, we obtain
\begin{align}
    &\mathrm{Tr}\Bigg[\Bigg\langle\frac{1}{2}(I + S^x_j(t) \sin\theta_j - S^y_j(t) \cos\theta_j)(S^x_j(0) \sin\theta_j - S^y_j(0) \cos\theta_j)\Bigg\rangle\Bigg] 
    =\frac{1}{4}\mathrm{Tr}[S^x_j(t)S^x_j(0) + S^y_j(t)S^y_j(0)].
\end{align}

Combining all contributions, the final measurement outcome after disorder averaging is
\begin{equation}
    C^{XY}(t) = \frac{1}{2} \sum_j [\langle S^x_j(t)S^x_j(0)\rangle + \langle S^y_j(t)S^y_j(0)\rangle]
\end{equation}
which corresponds to the desired local infinite-temperature autocorrelations.

\subsection{$C^{XZ}$ measurement pulse sequence}

The pulse sequence proceeds as follows [bottom, Fig.~3(a) in the main text]: (1) prepare the spins polarized along $y$; (2) apply disorder winding for a duration $\tau_\mathrm{wind}$; (3) apply a $(\pi/2)_x$ pulse (4) evolve under the engineered $H_{XXZ}$ via XY8 for time $t$; (5) apply a second $(\pi/2)_x$ pulse; (6) perform disorder unwinding for time $\tau_\mathrm{wind}$; (6) measure $\sum_i S^y_i$.

Below, we describe the preparation of the randomized state: $\mathcal{U}(\rho) = U\rho U^\dagger$,

1. initial state:
\begin{equation}
    \rho = \bigotimes_i \frac{1}{2}(I - S^y_i)
\end{equation}

2. disorder winding: under the on-site disorder $H_\textrm{dis} = \sum_i h_i S^z_i$, each spin precess by an angle $\theta_i = h_i \tau_\mathrm{wind}$.
The density matrix becomes 
\begin{equation}
    \rho = \bigotimes_i \frac{1}{2}(I + S^x_i(0) \sin\theta_i - S^y_i(0) \cos\theta_i),~\theta_i ~\mathrm{iid} \sim \mathrm{Uniform}[0, 2\pi]
\end{equation}

3. $(\pi/2)_x$ pulse : $S^x_i,S^y_i,S^z_i \mapsto S^x_i, S^z_i, -S^y_i$
\begin{equation}
    \rho = \bigotimes_i \frac{1}{2}(I + S^x_i(0) \sin\theta_i - S^y_i(0) \cos\theta_i) \mapsto \bigotimes_i \frac{1}{2}(I + S^x_i(0) \sin\theta_i - S^z_i(0) \cos\theta_i)
\end{equation}

4. Evolution under under $H_{XXZ}$: during the XY8 block,
\begin{equation}
    \rho (t)= \bigotimes_i \frac{1}{2}(I + S^x_i(t) \sin\theta_i - S^z_i(t) \cos\theta_i)
\end{equation}

Backward evolution of the observable becomes
\begin{equation}
    O =  \sum_i S^y_i(0) \mapsto \sum_i S^x_i(0) \sin\theta_i + S^y_i(0) \cos\theta_i \mapsto \sum_i S^x_i(0) \sin\theta_i- S^z_i(0) \cos\theta_i
\end{equation}
The backward $(\pi/2)_x$ pulse is equal to the $(-\pi/2)_{x}$ pulse, which maps $S^x_i,S^y_i,S^z_i \mapsto S^x_i, -S^z_i, S^y_i$.

Following similar procedure above, the final measurement outcome after disorder averaging is therefore
\begin{equation}
    C^{XZ}(t) = \frac{1}{2} \sum_j [\langle S^x_j(t)S^x_j(0)\rangle + \langle S^z_j(t)S^z_j(0)\rangle]
\end{equation}

\section{Experimental Imperfections in the Disorder Winding Protocol}\label{supp_sec8_v0}

In experiments of the disorder winding protocol, additional sources of decay may contribute to the measured local autocorrelation signals. It is therefore essential to quantify these experimental imperfections, either through separate experiments or by incorporating them into numerical simulations, to accurately extract the intrinsic spin transport dynamics.

In the following sections, we examine the primary extrinsic noise mechanisms in detail.
First, imperfect random-state preparation during the disorder-winding step can leave residual cross-terms between spin components, leading to incomplete suppression of nonlocal correlations. We have addressed this issue by carefully optimizing the winding time, based on the estimated strength of the on-site disorder. 
Second, the dynamic noise of the on-site disorder--particularly arising from nuclear spin dynamics--can cause imperfect time-correlations of the disorder field between the winding and unwinding intervals. This non-ideal unwinding also generates additional decay in the measured signal.
Third, the pulse-induced errors must be carefully considered. In our setup, the typical Rabi frequency ($\Omega \sim 60 - 80$\,MHz) provides insufficient microwave bandwidth compared to the broad ODMR linewidth ($\sim 200$\,MHz) [Fig.~\ref{fig:ODMR_1h_10h_60h.pdf}]. As a result, off-resonant spins experience rotation errors. These imperfect rotations can generate unintended spin components and residual cross-terms, producing additional decay. Notably, these errors accumulate with the number of applied pulses, potentially obscuring the intrinsic late-time spin dynamics.

To characterize these additional decoherence mechanisms, we focus on the dilute \vbm\ sample L3 ($\rho <1$ ppm), where the \vbm–\vbm dipolar interactions are much weaker than the nuclear-spin-induced decoherence. Consequently, interaction-driven spin dynamics can be ignored, as demonstrated with the XY-8 measurements [Fig.~2(c) in the main text].

\subsection{Optimization of the winding time for random state preparation}

For the spin-autocorrelation measurements, we exploit the strong on-site disorder fields to prepare a random initial spin state~\cite{Martin2023, Peng2023} [Fig.~3(a) in the main text]. 
The on-site disorder term $H_\textrm{dis} = \sum_i h_i S^z_i$ randomizes the spin configuration by inducing site-dependent dephasing, with each spin acquiring a phase $\theta_i = h_i \tau_\mathrm{wind}$ during the winding interval $\tau_\mathrm{wind}$. 
The disorder satisfies $\bar{h}_i = 0$ and $\overline{h_i h_j} = \delta_{ij} W^2$, where $W = 2\pi \delta$ characterizes the bandwidth of the normally-distributed disorder. 
In the \vbm system, the on-site disorder primarily originates from surrounding nuclear spins and additional paramagnetic defects. The disorder strength $W$ can be estimated from the inhomogeneous broadening of ODMR linewidth [Fig.~\ref{fig:ODMR_1h_10h_60h.pdf}].
Consequently, during the free-evolution periods of the winding and unwinding steps, the disorder strength dominates over dipolar interactions.

To fully randomize effective infinite-temperature state preparation, the winding time $\tau_\mathrm{wind}$ must be carefully optimized. 
In particular, it should satisfy $W \tau_\mathrm{wind} \gtrsim \pi$ for sufficient winding angle, and $ T_2^*< \tau_\mathrm{wind} < T_2$. The condition $T_2^*< \tau_\mathrm{wind}$ ensures that static disorder sufficiently randomizes the transverse polarization, and $\tau_\mathrm{wind} < T_2$ minimizes the influence of dynamic disorder that would otherwise degrade the subsequent unwinding.

\begin{figure}[H]
    \centering
    \includegraphics[width=0.65\linewidth]{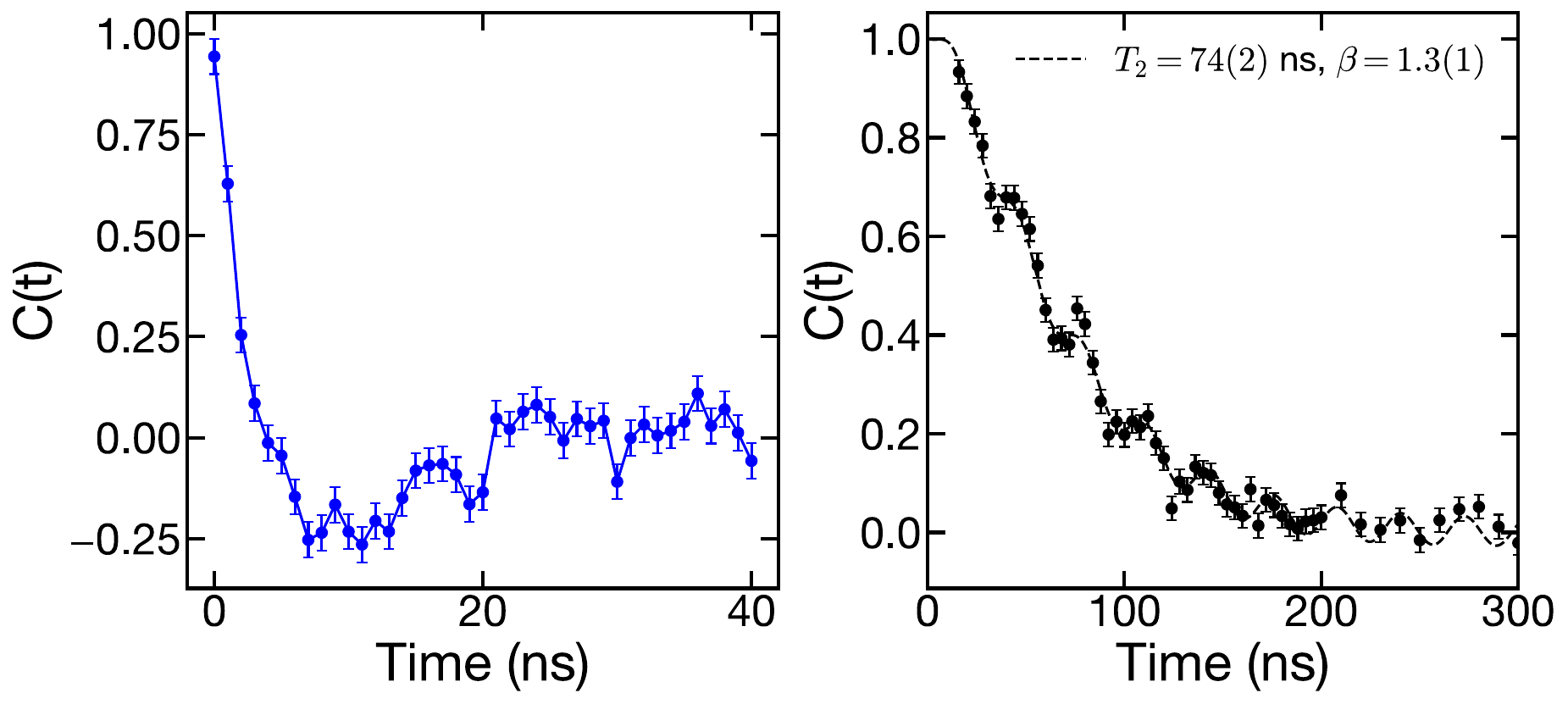}
    \caption{(a) Ramsey and (b) Spin-echo measurements of sample H3. The data are fit using a model that accounts for the electron spin echo envelope modulation (ESEEM)~\cite{haykal2022,Rizzato2023}: $C(t) = a\,\mathrm{exp}[-(t/T_2)^\beta]+b\,\mathrm{exp}[-t/(2T_2)^\beta]\,\mathrm{cos}(\pi f t + \phi)$.}
    \label{fig:Ramsey_echo_60h3D}
\end{figure}

For sample H3 ($\rho = 68\,$ppm, $d = 70$\,nm),
the extracted disorder strength of $W \approx (2 \pi) 25$\,MHz implies $\tau_\mathrm{wind} \gtrsim 20$\,ns. 
Ramsey measurements yield $T_2^* \sim 10$\,ns, with pronounced oscillations likely arising from hyperfine fields of surrounding nuclear spins [Fig.~\ref{fig:Ramsey_echo_60h3D}(a)]. 
Spin-echo measurements give $T_2 \sim 70$\,ns [Fig.~\ref{fig:Ramsey_echo_60h3D}(b)]. Consequently, the winding time must satisfy $20\,\textrm{ns} \lesssim \tau_\mathrm{wind} \lesssim 70\,\textrm{ns}$. 
To identify the optimal $\tau_\mathrm{wind}$, we performed disorder wind–unwind XY-8 measurements for a range of winding times. 
Increasing the winding time improves the characteristic features of $C^{XZ}(t)$, including higher level of long-term plateau. The plateau behavior saturates for $\tau_\mathrm{wind} \gtrsim 35$\,ns, indicating the random-state preparation. Based on this observation, we choose $\tau_\mathrm{wind} = 35$\,ns for all subsequent measurements. 

\subsection{Effects of dynamic disorder: disorder winding spin-locking measurements}

\begin{figure}[H]
    \centering
    \includegraphics[width=0.5\textwidth]{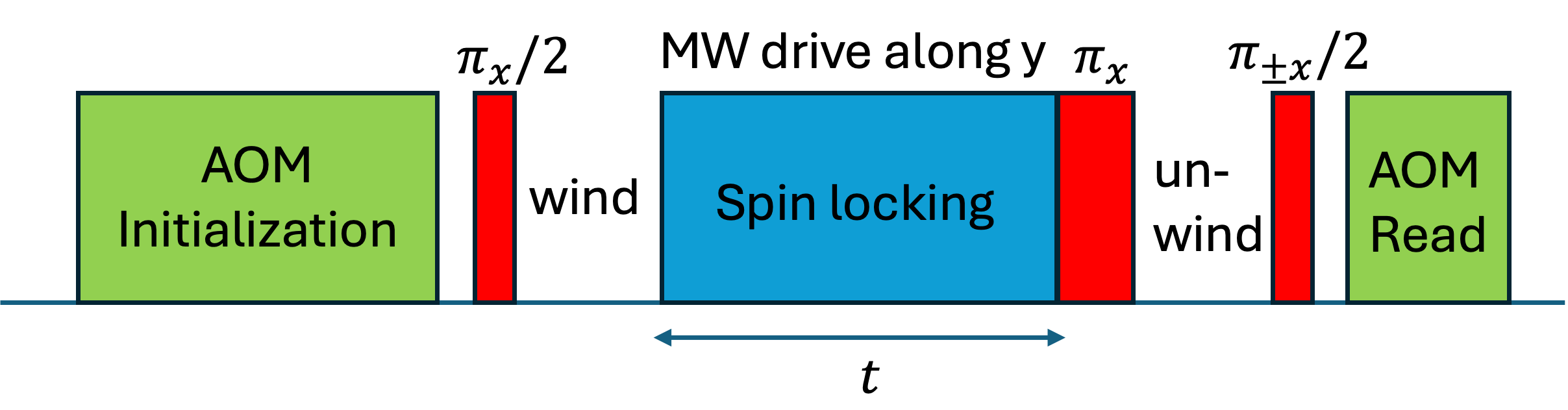}
    \caption{Pulse sequence of disorder winding spin-locking protocol to measure the contribution from dynamic disorder.}
    \label{fig:DWW_spin_locking_pulse}
\end{figure}

The disorder wind–unwind protocol assumes that the on-site disorder is static, such that the local fields experienced during the winding and unwinding intervals are identical. Under this assumption, the unwinding step ideally refocuses the disorder-induced phases, realigning the spins with their initial orientations and enabling measurement of the local autocorrelations of individual spin components.
In the \vbm system, however, the surrounding nuclear spin bath introduces dynamic fluctuations in the local fields. This dynamic disorder cannot be completely suppressed by the XY-8 sequence and therefore contribute additional decoherence (see Sec.~\ref{supp_sec4_v0}). 

It is therefore essential to quantify the impact of dynamic disorder on the measured local autocorrelation signals. Experimentally, this contribution can be measured using a spin-locking protocol [Fig.~\ref{fig:DWW_spin_locking_pulse}]. The sequence follows the same structure as the disorder wind–unwind protocol [Fig.~3(a) in the main text], but with the XY-8 block replaced by continuous microwave driving along the $y$-axis~\cite{Martin2023}.
The strong continuous microwave drive effectively acts as a pinning field along the $y$-axis. Consequently,
transverse spin dynamics are suppressed, stabilizing the initial spin polarization prepared along the $y$-axis.
Under this condition, any residual decay in the measured signal can be attributed primarily to imperfect disorder unwinding, arising from dynamic fluctuations of the on-site disorder during the winding and unwinding intervals.

More specifically, the disorder winding spin-locking sequence proceeds as follows. The initial $(\pi/2)_x$ pulse prepares the spins polarized along the $y$-direction. 
During the winding interval, each spin acquires a disorder-induced phase $\theta^i_\mathrm{wind}$ in the $xy$-plane, such that the $y$-component becomes $S_i^y = \cos \theta^i_\mathrm{wind}$. 
Next, a continuous microwave drive is applied along the 
$y$-axis (spin locking). This strong drive acts as an effective pinning field along $y$-axis with strength $\Omega S^y$, conserving the $S_i^y$ component in the rotating frame. 

In contrast, $S_i^x$ component is not protected and decoheres over time.
In the regime $t < T_2$, residual $S_i^x$ signals can be removed by averaging the signal over a Rabi period $\Delta T = 2\pi/\Omega$, as described in the next section.
During the subsequent unwinding interval, each spin acquires a second phase $\theta^i_\mathrm{unwind}$, yielding a final $y$-component $S_i^y = \cos \theta^i_\mathrm{wind} \cos \theta^i_\mathrm{unwind}$. 
Averaging over $\theta^i$, the final measured signal becomes~\cite{Martin2023}
\begin{equation}
S_\textrm{DWW+SL}(t) = \overline{\cos \theta^i_\mathrm{wind} \cos \theta^i_\mathrm{unwind}} = \frac{1}{2} \overline{\cos (\theta^i_\mathrm{wind} - \theta^i_\mathrm{unwind})} + \frac{1}{2} \overline{\cos (\theta^i_\mathrm{wind} + \theta^i_\mathrm{unwind})}.
\end{equation}
The first term captures imperfect unwinding arising from dynamic fluctuations of the on-site disorder that cause $\theta^i_\mathrm{wind} \neq \theta^i_\mathrm{unwind}$. 
The second term can be ignored, provided the winding and unwinding durations are long compared to $T_2^*$, ensuring complete phase randomization. Accordingly, the disorder winding XY-8 measurements can be normalized by $2 S_\textrm{DWW+SL}(t)$ to isolate the contribution from imperfect unwinding. 

To more accurately predict the signal, we first consider the dynamics of a single spin under disorder winding spin-locking protocol.
The spin is initially prepared along $+z$ via the optical polarization. After a $(\pi/2)_x$-pulse, it points along $-y$, corresponding to the Bloch vector: $ (0, -1, 0)$.
The disorder-induced winding corresponds to a rotation about the $z$-axis by angle $\theta^i_\mathrm{wind}$.
After winding step, the Bloch vector becomes $ (\sin\theta^i_\mathrm{wind}, -\cos\theta^i_\mathrm{wind}, 0) $.

During spin-locking, a continuous microwave drive is applied along $+y$ with strength $\Omega$. In the rotating frame, this corresponds to a rotation about the $y$-axis.
After time $t$, the Bloch vector evolves to
\begin{equation}
(\sin\theta^i_\mathrm{wind} \cos\Omega t, -\cos\theta^i_\mathrm{wind}, -\sin\theta^i_\mathrm{wind} \sin\Omega t).
\end{equation}
Here, the $y$-component remains constant, reflecting the pinning effect of the strong microwave drive.

Applying a $\pi_x$-pulse flips the $y$- and $z$-components:
\begin{equation}
(\sin\theta^i_\mathrm{wind} \cos\Omega t, \cos\theta^i_\mathrm{wind}, \sin\theta^i_\mathrm{wind} \sin\Omega t).
\end{equation}

After unwinding, the Bloch vector becomes 
\begin{equation}
\left(\cos\theta^i_\mathrm{unwind} \sin\theta^i_\mathrm{wind} \cos\Omega t - \sin\theta^i_\mathrm{unwind} \cos\theta^i_\mathrm{wind}, \sin\theta^i_\mathrm{unwind} \sin\theta^i_\mathrm{wind} \cos\Omega t + \cos\theta^i_\mathrm{unwind} \cos\theta^i_\mathrm{wind}, \sin\theta^i_\mathrm{wind} \sin\Omega t \right).
\end{equation}

The final $ (+\pi/2)_x $ pulse maps the $y$-component onto $+z$, and we measure the $S_z$ component. The measured signal is 
\begin{equation}
S_\textrm{DWW+SL} (t) = \sin\theta^i_\mathrm{unwind} \sin\theta^i_\mathrm{wind} \cos\Omega t + \cos\theta^i_\mathrm{unwind} \cos\theta^i_\mathrm{wind}.
\end{equation}
Averaging over disorder $\theta_i$, the signal becomes
\begin{align}
S_\textrm{DWW+SL} (t) & = \overline{\sin\theta^i_\mathrm{unwind} \sin\theta^i_\mathrm{wind}} \cos\Omega t + \overline{\cos\theta^i_\mathrm{unwind} \cos\theta^i_\mathrm{wind}} \\
& = \frac{1}{2}\left[ \overline{\cos(\theta^i_\mathrm{unwind} - \theta^i_\mathrm{wind})} - \overline{\cos(\theta^i_\mathrm{unwind} + \theta^i_\mathrm{wind})} \right] \cos\Omega t + \frac{1}{2} \left[ \overline{\cos(\theta^i_\mathrm{unwind} - \theta^i_\mathrm{wind})} + \overline{\cos(\theta^i_\mathrm{unwind} - \theta^i_\mathrm{wind})} \right] \\
& \simeq \frac{1}{2} \overline{\cos(\theta^i_\mathrm{unwind} - \theta^i_\mathrm{wind})} \cos\Omega t + \frac{1}{2} \overline{\cos(\theta^i_\mathrm{unwind} - \theta^i_\mathrm{wind})}
\end{align}
where we assume that $\overline{\cos(\theta^i_\mathrm{unwind} + \theta^i_\mathrm{wind})} = 0$ for independent random $\theta_i$ distributions, provided that the winding and unwinding durations are sufficiently long. 
Therefore, the first term captures the initial Rabi oscillations arising from the transverse $x$-components generated during the winding step, while the second term accounts for additional decay due to dynamic disorder, which leads to imperfect refocusing such that $\theta^i_\mathrm{unwind} \neq \theta^i_\mathrm{wind}$. 

Accounting for intrinsic depopulation time $T_1$ and Rabi decay $T_2^\textrm{Rabi}$, the experimentally observed signal becomes 
\begin{equation}\label{eq:DWW_SL}
S_\textrm{DWW+SL} (t) = \left[ \frac{1}{2} \overline{\cos(\theta^i_\mathrm{unwind} - \theta^i_\mathrm{wind})} \exp(-t/T_2^\textrm{Rabi}) \cos\Omega t + \frac{1}{2} \overline{\cos(\theta^i_\mathrm{unwind} - \theta^i_\mathrm{wind})} \right] \exp(-t/T_1). 
\end{equation}
Here, $ T_2^{*\textrm{Ramsey}} < T_2^{\textrm{Rabi}} < T_2^\textrm{Echo}$, since spin locking partially suppresses inhomogeneous dephasing but remains sensitive to residual magnetic dynamic fluctuations.

In the ideal unwinding limit, where $\theta^i_\mathrm{unwind} = \theta^i_\mathrm{wind} = \theta_i$, the signal reduces to
\begin{align}\label{eq:DWW_SL_ideal}
S_\textrm{DWW+SL} (t) & = \left[ \overline{\cos^2\theta_i} + \overline{\sin^2\theta_i} \cos\Omega t \right] \exp(-t/T_1) \\
& = \left[\frac{1}{2} + \frac{1}{2} \exp(-t/T_2^{\textrm{Rabi}})\cos\Omega t\right] \exp(-t/T_1).
\end{align}
Thus, in the absence of winding and unwinding, the ideal spin-locking signal would remain unity (up to $T_1$ relaxation), and the oscillatory structure arises purely from the winding-induced transverse spin components.

\begin{figure}[H]
    \centering
    \includegraphics[width=0.7\textwidth]{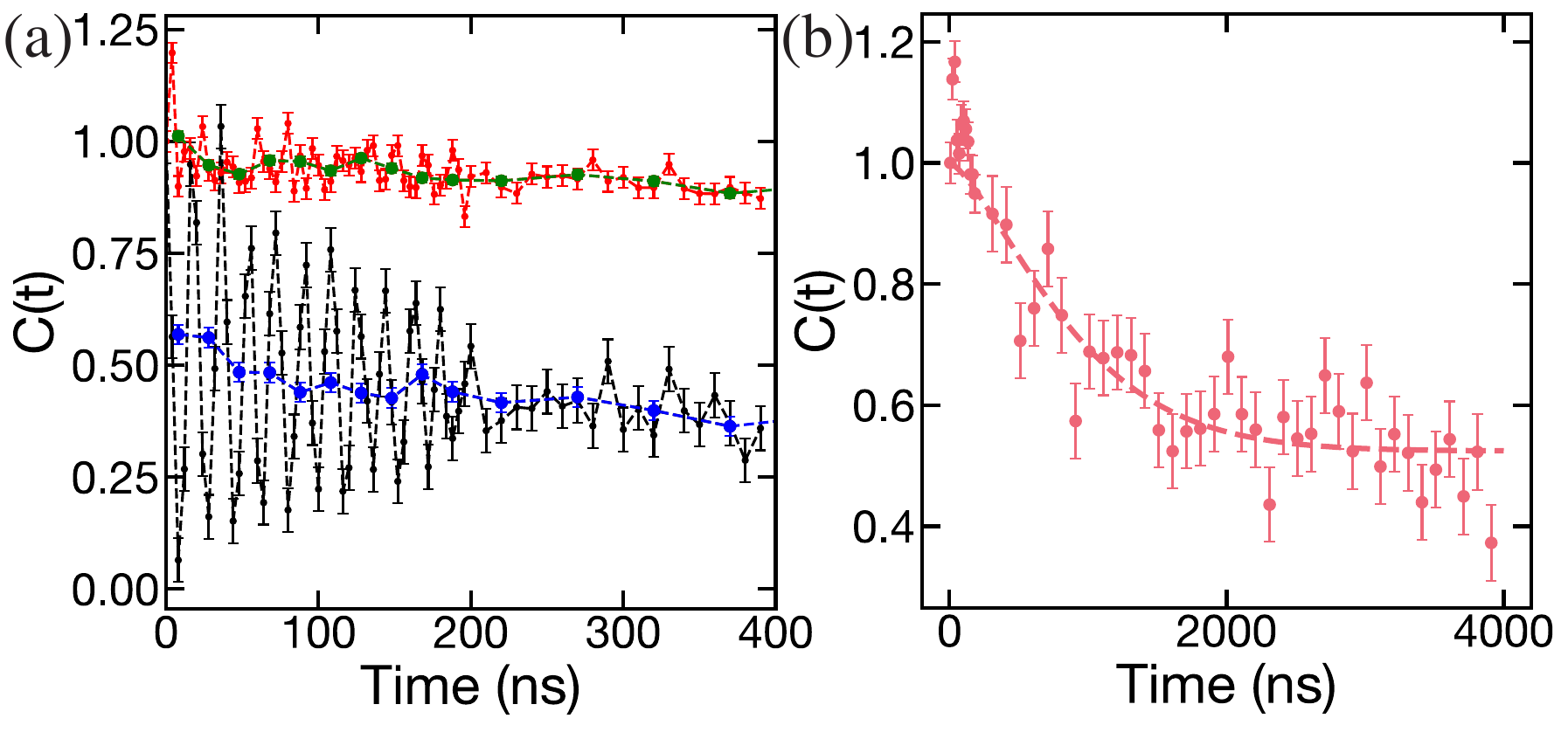}
    \caption{(a) Early-time disorder wind–unwind spin-locking measurements of sample L3 (black). Averaging over one Rabi period removes the residual $S_x$ oscillations, revealing the underlying spin decay $S_\mathrm{DWW+SL}$ (blue). Reference measurements without the winding and unwinding steps are shown for background calibration $S_\mathrm{SL}$ (red and green). (b) Normalized signal of $2S_\mathrm{DWW+SL}/S_\mathrm{SL}$.}
\label{fig:DWW_spin_locking_wt45ns.png}
\end{figure}

Fig.~\ref{fig:DWW_spin_locking_wt45ns.png} shows the experimental result for sample L3. 
Fig.~\ref{fig:DWW_spin_locking_wt45ns.png}(a) shows the early-time dynamics of the spin-locking measurements. In addition to the disorder wind–unwind spin-locking signal $S_{\mathrm{DWW+SL}}$, we also measure the conventional spin-locking response without the winding step, denoted $S_{\mathrm{SL}}$, which isolates the decay occurring solely during the spin-locking interval. To identify the contribution from dynamic disorder, we normalize the data as $2S_{\mathrm{DWW+SL}} / S_{\mathrm{SL}}$, thereby removing decay unrelated to imperfect unwinding.

As predicted by Eq.~\eqref{eq:DWW_SL}, it shows clear initial Rabi oscillations. 
To suppress these oscillations, we average the signal over the Rabi period.
Moreover, both the oscillation offset and initial amplitude are close to 0.5, consistent with the ideal unwinding limit $\theta_\mathrm{unwind}^i \approx \theta_\mathrm{wind}^i$ [Eq.~\eqref{eq:DWW_SL_ideal}]. This agreement suggests that dynamic disorder contributes only weakly to imperfect unwinding.

Fig.~\ref{fig:DWW_spin_locking_wt45ns.png}(b) shows the fully normalized signal $2S_{\mathrm{DWW+SL}} / S_{\mathrm{SL}}$, which retains a substantial fraction of its amplitude up to $\sim 4$\,µs. This observation indicates that dynamic fluctuations induce only minor additional decay, supporting the assumption that the disorder is predominantly quasi-static on the timescale of the experiment.

\subsection{Pulse errors from off-resonantly driven spins}

As discussed in Sec.~\ref{supp_sec2_v0}, the broad ODMR linewidth prevents our Rabi drive from uniformly addressing the entire \vbm ensemble [Fig.~\ref{fig:ODMR_MW_bw}]. Consequently, off-resonantly driven spins experience both rotation-angle and rotation-axis errors during the microwave pulses.
Importantly, pulse imperfections during the winding step can tilt the effective rotation axis away from the intended $XZ$ plane, causing the measured signal to acquire additional contributions involving $S_i^y$ components. To accurately extract the local autocorrelators $C^{ZZ}$ and $C^{XX}$, these unwanted contributions must be decoupled from the measured $C^{XZ}$ and $C^{XY}$ signals.

To accurately account for pulse-induced rotational errors, we derive analytical expressions for the measured $C^{XZ}$ and $C^{XY}$ signals. 
These expressions determine the appropriate weighting coefficients relating the measured observables to the local autocorrelators $C^{ZZ}$ and $C^{XX}$:
\begin{align}\label{eq:Cxy_Cxz}
C^{XY}(t) &=
a \sum_i \langle S_i^x(t) S_i^x(0) \rangle_{T=\infty}
+
b \sum_i \langle S_i^y(t) S_i^y(0) \rangle_{T=\infty}
+
c \sum_i \langle S_i^z(t) S_i^z(0) \rangle_{T=\infty}
, \\
C^{XZ}(t) &=
d \sum_i \langle S_i^x(t) S_i^x(0) \rangle_{T=\infty} \nonumber
+
e \sum_i \langle S_i^z(t) S_i^z(0) \rangle_{T=\infty}
+ 
f \sum_i \langle S_i^y(t) S_i^y(0) \rangle_{T=\infty}.
\end{align}
Here, $\langle \cdots \rangle_{T=\infty}$ denotes an average over the infinite-temperature ensemble. The coefficients $a-f$ quantify the relative contributions of autocorrelators along different spin component axes and are determined by the pulse conditions and on-site disorder distribution, as described below.

\subsubsection{Extraction of $C^{XX}$ and $C^{ZZ}$ local autocorrelation functions}

To account for pulse imperfections in the disorder wind--unwind measurements, we treat each transition frequency component of the hyperfine-broadened \vbm ensemble as an independent Bloch vector. For a spin with microwave detuning $\Delta_i$, the nominal rotation about the $x$ axis is instead performed about the tilted axis $\hat{n}_i\propto(\Omega,0,\Delta_i)$, where $\Omega$ is the Rabi frequency. The corresponding effective Rabi frequency is $\Omega_{\mathrm{eff},i}=\sqrt{\Omega^2+\Delta_i^2}$, such that a nominal $(\pi/2)_x$ pulse produces an actual rotation angle $\theta_i=(\Omega_{\mathrm{eff},i}/\Omega)\pi/2$. During the disorder winding and unwinding periods, the same on-site disorder produces an additional rotation by $\phi_i$ about the $z$-axis. Each step of the pulse sequence can therefore be represented by the Bloch-vector rotation operator $R(\hat{n},\theta)$ around an axis $\hat{n}$ with an angle of $\theta$.

For the $C^{XZ}$ sequence [bottom, Fig.~3(a) in the main text], the forward evolution up to the beginning of the XY-8 sequence gives
\begin{equation}\vec{\rho}_i=R(\hat{n}_i,\theta_i)R(\hat{z},\phi_i)R(\hat{n}_i,\theta_i)(0,0,1).\end{equation}
The corresponding bright and dark readout observables are propagated backward from the end of the sequence to the XY-8 evolution. Their Bloch vectors are
\begin{equation}\vec{O}_{i,\textrm{bright}}=R(\hat{n}_i,-\theta_i)R(\hat{z},-\phi_i)R(\hat{n}_i,-\theta_i)(0,0,1),\end{equation}
and
\begin{equation}\vec{O}_{i,\mathrm{dark}}=R(\hat{n}_i,-\theta_i)R(\hat{z},-\phi_i)R(\hat{n}_i,+\theta_i)(0,0,1),\end{equation}
where the sign difference in the last rotation results from the opposite phase of the final readout pulse.

For the $C^{XY}$ sequence [top, Fig.~3(a) in the main text], the corresponding forward Bloch vector is
\begin{equation}\vec{\rho}_i=R(\hat{z},\phi_i)R(\hat{n}_i,\theta_i)(0,0,1),\end{equation}
while the bright and dark observables propagated backward to the XY-8 evolution are
\begin{equation}\vec{O}_{i,\mathrm{bright}}=R(\hat{n}_i,-2\theta_i)R(\hat{z},-\phi_i)R(\hat{n}_i,-\theta_i)(0,0,1),\end{equation}
and
\begin{equation}\vec{O}_{i,\mathrm{dark}}=R(\hat{n}_i,-2\theta_i)R(\hat{z},-\phi_i)R(\hat{n}_i,+\theta_i)(0,0,1).\end{equation}
Here, the rotation by $2\theta_i$ corresponds to the nominal $\pi_x$ pulse.

For each mirowave detuning component, these rotations determine the coefficients multiplying $S_i^x$, $S_i^y$, and $S_i^z$ before and after the XY-8 evolution. The differential signal can therefore be expressed as a linear combination of the single-spin expectation values $\langle S_i^\alpha(t)\rangle$ and local correlation functions $\langle S_i^\alpha(t)S_i^\beta(0)\rangle$, with $\alpha,\beta=x,y,z$. Cross-terms between different spins $i\neq j$ vanish upon averaging over the disorder wind--unwind sequence.

We numerically evaluate these coefficients for each component of the hyperfine spectrum and then perform a discrete average over the hyperfine-induced distributions of $\Delta_i$ and $\phi_i$. We use the experimental Rabi frequency, \(\Omega=60\,\mathrm{MHz}\), and model the broadening of each hyperfine peak using a Gaussian distribution extracted from the measured ODMR spectra for sample L3 and H3 [Fig.~\ref{fig:ODMR_1h_10h_60h.pdf}]. Writing the coefficients for $\langle S_i^\alpha(t)\rangle$ and $\langle S_i^\alpha(t)S^\beta_i(0)\rangle$ in the order $(X,Y,Z,XY,XZ,YZ,XX,YY,ZZ)$, we obtain:
\begin{align}
C^{XZ}(t),\,\mathrm{sample\,L3}: \quad
& (0.001,-0.005,-0.015,-0.075,-0.093,0.029,0.367,-0.107,0.451)
\label{eq:coeff_1h_Cxz}\\
C^{XZ}(t),\,\mathrm{sample\,H3}: \quad
& (0.000,-0.001,-0.001,-0.065,-0.081,0.029,0.345,-0.108,0.430)
\label{eq:coeff_60h_Cxz}\\
C^{XY}(t),\,\mathrm{sample\,L3}: \quad
& (-0.004,-0.013,0.006,-0.048,0.120,0.028,0.214,0.498,0.001)
\label{eq:coeff_1h_Cxy}\\
C^{XY}(t),\,\mathrm{sample\,H3}: \quad
& (-0.001,0.000,0.000,-0.044,0.111,0.028,0.193,0.474,0.000)
\label{eq:coeff_60h_Cxy}
\end{align}

For $C^{XZ}$, the dominant diagonal contributions are the $XX$ and $ZZ$ autocorrelations. For $C^{XY}$, the coefficient of the $ZZ$ autocorrelation is negligible, and the signal is dominated by the transverse $XX$ and $YY$ autocorrelations, as expected. These coefficients are used to extract $C^{XX}$ and $C^{ZZ}$ from the measured $C^{XZ}$ and $C^{XY}$ signals.
For a single spin, the additional cross-terms involving different spin components, $\sum_j \langle S_j^\mu (t) S_j^\nu \rangle$ with $\mu \neq \nu$, are negligible compared to the autocorrelation terms $C^{\mu\mu} = \sum_j \langle S_j^\mu (t) S_j^\mu \rangle$ (Eqs.~\eqref{eq:coeff_1h_Cxz}–\eqref{eq:coeff_60h_Cxy}). 
Consequently, we retain only the $C^{\mu\mu}$ contributions in the analysis. Using the derived coefficients and assuming $C^{XX} = C^{YY}$, we can extract the local correlators $C^{XX}$ and $C^{ZZ}$ (Eq.~\eqref{eq:Cxy_Cxz}).

\subsubsection{$C^{XX}$ and $C^{ZZ}$ for dilute \vbm ensemble}

\begin{figure}[H]
    \centering
    \includegraphics[width=0.63\textwidth]{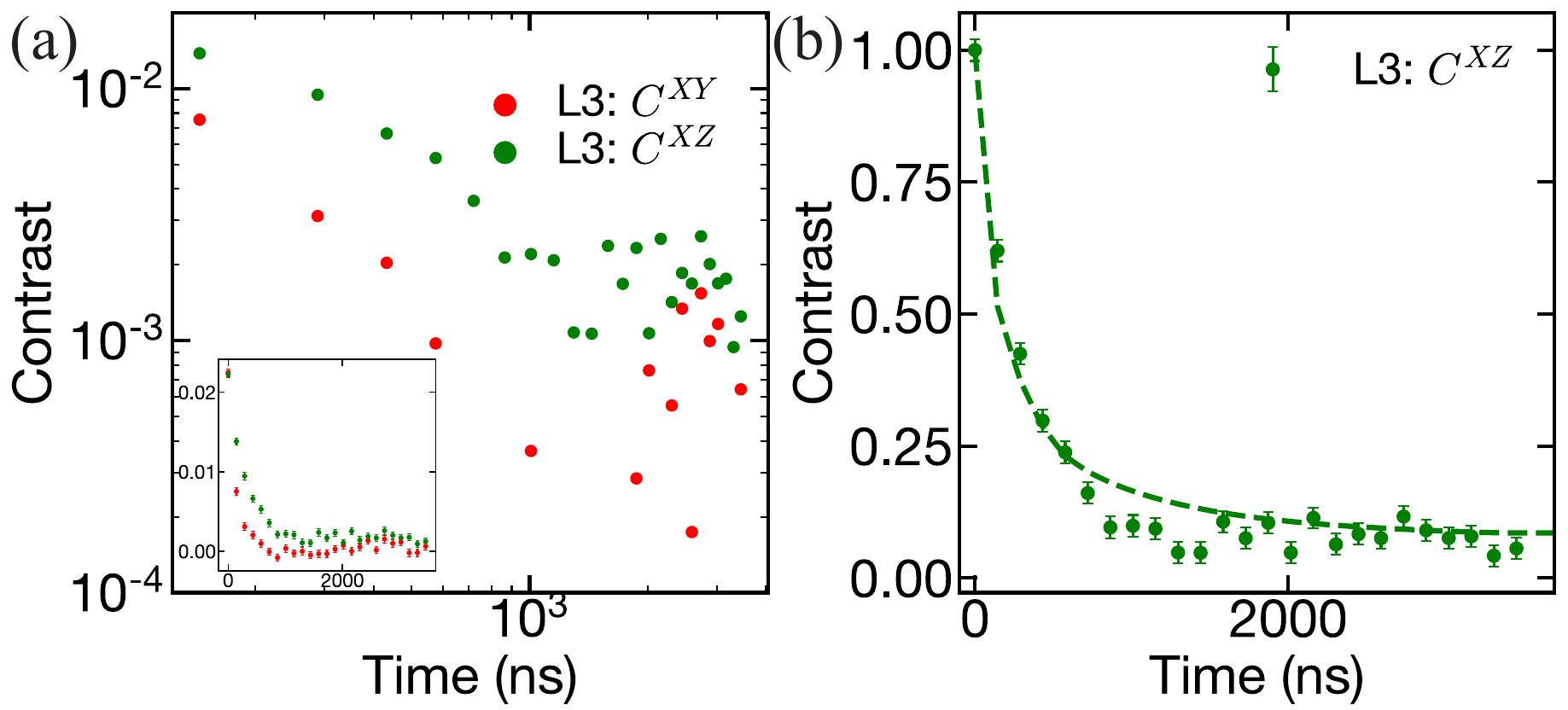}
    \caption{(a) Disorder winding measurements of the sample L3. (b) Numerical simulations and experimental measurements of the $C^{XZ}_{DO}$ signal for sample L3.}
    \label{fig:DWW_XY8_1h_50nm_wt45ns}
\end{figure}

\begin{figure}[H]
    \centering
    \includegraphics[width=0.6\textwidth]{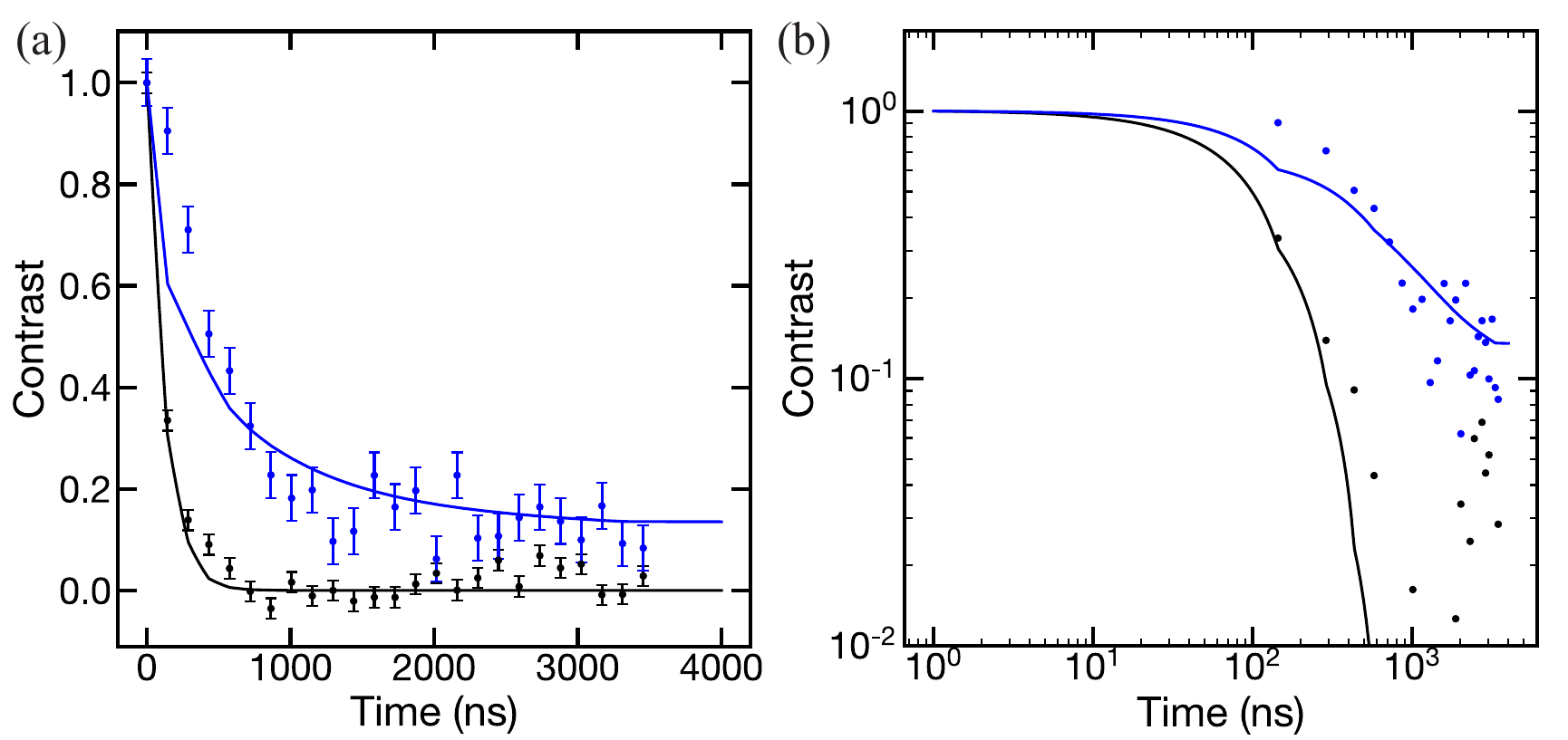}
    \caption{Extracted $C^{XX}$ (black) and $C^{ZZ}$ (blue) autocorrelations for sample L3, obtained from the measured $C^{XZ}$ and $C^{XY}$ signals [Fig.\ref{fig:DWW_XY8_1h_50nm_wt45ns}] using the coefficients determined from Eqs.~\eqref{eq:Cxy_Cxz}, \eqref{eq:coeff_1h_Cxz}, and \eqref{eq:coeff_1h_Cxy}. The theoretical model (solid lines) includes decoherence arising from pulse imperfections due to off-resonantly driven spins, as well as dynamic disorder generated by the nuclear-spin bath, whose properties are independently characterized through disorder wind–unwind spin-locking measurements [Fig.~\ref{fig:DWW_spin_locking_wt45ns.png}].}
    \label{fig:1h3D_XX_ZZ_numerics_comparison}
\end{figure}

Figure~\ref{fig:1h3D_XX_ZZ_numerics_comparison} shows the extracted $C^{XX}$ and $C^{ZZ}$ autocorrelations for sample L3, obtained from the measured $C^{XZ}$ and $C^{XY}$ signals [Fig.~\ref{fig:DWW_XY8_1h_50nm_wt45ns}] using the coefficients determined from Eqs.~\eqref{eq:coeff_1h_Cxz} and \eqref{eq:coeff_1h_Cxy}.
For sample L3, the \vbm\ ensemble is sufficiently dilute that interaction-driven dynamics are negligible. Consequently, the decay of $C^{ZZ}$ is dominated by pulse imperfections and dynamic on-site disorder, both of which are incorporated into the numerical simulation: 
(1) $C_1(t)$: pulse-error effects arising from off-resonantly driven spins, which can be modeled by a simple Hamiltonian evolution in the presence of on-site disorder that produces microwave detuning (see Sec.~\ref{supp_sec4_v0});
(2) $C_2(t)$: dynamic on-site disorder that leads to imperfect wind–unwind steps due to finite time correlations of the disorder fields. This contribution is characterized using disorder wind–unwind spin-locking measurements [Fig.~\ref{fig:DWW_spin_locking_1h_60h_3D}]. The spin-locking signal is fitted with a stretched-exponential decay, and the resulting envelope is used for modeling.
The decay profile is modeled as $C(t) = C_1(t)\,C_2(t)$,
which shows good agreement with the measured data, confirming the negligible role of interaction-induced spin dynamics in this dilute regime. 

\subsubsection{$C^{XX}$ and $C^{ZZ}$ for dense \vbm ensemble}

With the dilute sample L3 ($<1\,\mathrm{ppm}$), we have characterized additional decay mechanisms in the disorder wind–unwind measurements, including pulse errors and dynamic noise effects.
We now turn to denser \vbm ensembles in order to observe local autocorrelators arising from intrinsic \vbm-\vbm\, dipolar interactions. To this end, we use the samples H3 and H2 (68\,ppm, $\langle r \rangle \sim 5\, \textrm{nm}$), which exhibits dipolar interaction–limited behavior as demonstrated by the XY8 measurements [Fig.~2(e) in the main text].

\begin{figure}[H]
    \centering
\includegraphics[width=0.63\textwidth]{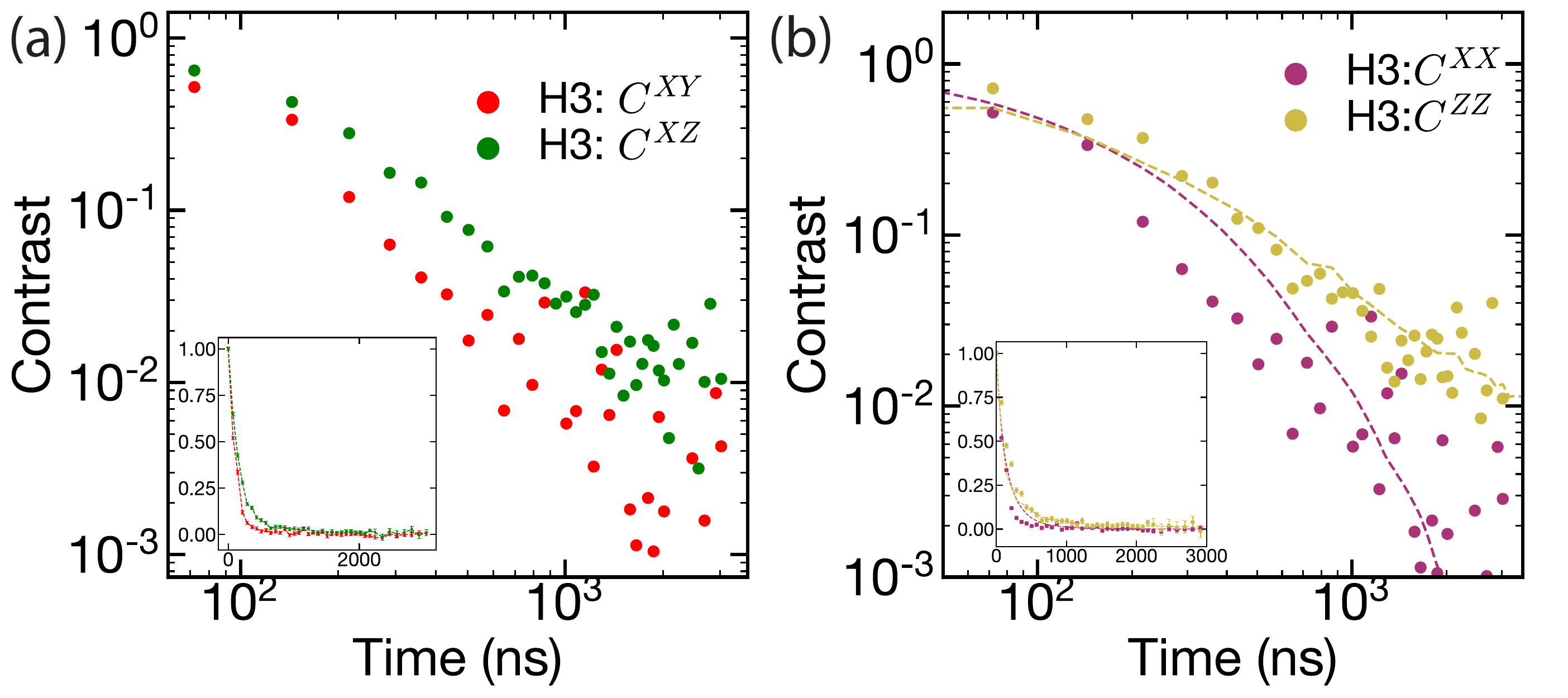}
    \caption{(a) Measured $C^{XZ}$ and $C^{XY}$ signals, and (b) the corresponding extracted local correlations $C^{XX}$ and $C^{ZZ}$ for the three-dimensional sample H3 (68\,ppm) with the numerical simulations (dashed lines).}
    \label{fig:60h_2D_3D_DWW_XY8}
\end{figure}

\begin{figure}[H]
    \centering
\includegraphics[width=0.63\textwidth]{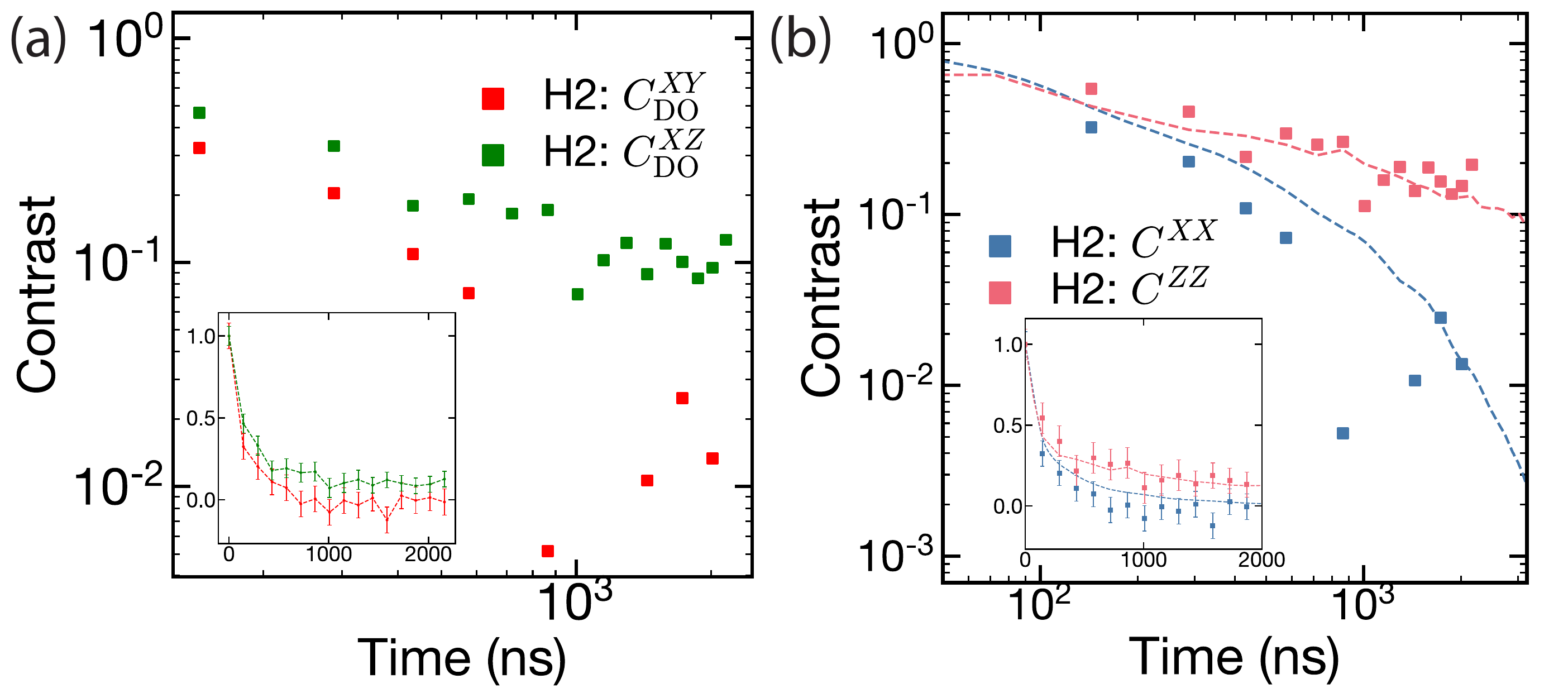}
    \caption{(a) Measured $C^{XZ}$ and $C^{XY}$ signals, and (b) the corresponding extracted local correlations $C^{XX}$ and $C^{ZZ}$ for the two-dimensional sample H2 (68\,ppm) with the numerical simulations (dashed lines).}
    \label{fig:H2_DWW_XY8}
\end{figure}

Fig.~\ref{fig:60h_2D_3D_DWW_XY8},\ref{fig:H2_DWW_XY8} shows the measured $C^{XZ}$ and $C^{XY}$ signals for samples H2 and H3, together with the extracted $C^{XX}$ and $C^{ZZ}$ correlators obtained using the derived coefficients [Eqs.~\eqref{eq:coeff_60h_Cxz} and \eqref{eq:coeff_60h_Cxy}]. 
As predicted, the $C^{ZZ}$ signals exhibits a slower decay associated with spin transport compared to the decoherence-dominated $C^{XX}$ signals. 

\begin{figure}[H]
    \centering
    \includegraphics[width=0.35\textwidth]{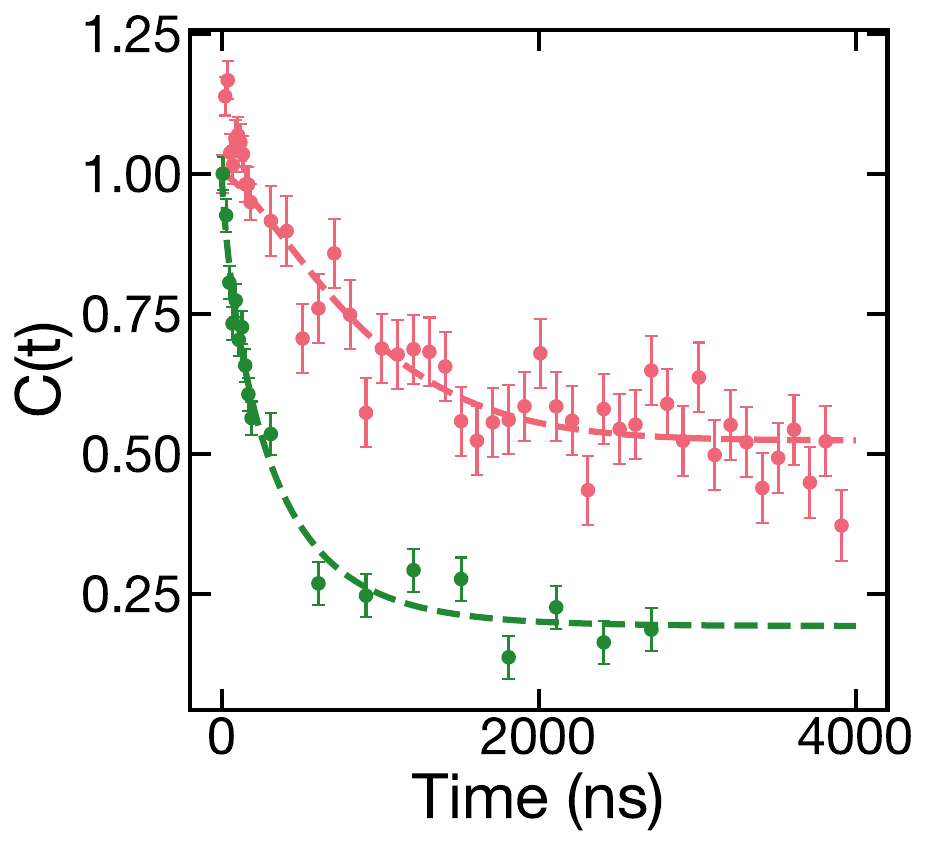}
    \caption{Comparison of disorder wind–unwind spin-locking measurements for samples L3 (pink) and H3 (green).}
    \label{fig:DWW_spin_locking_1h_60h_3D}
\end{figure}

We also perform disorder wind–unwind spin-locking measurements using the H3 sample [Fig.~\ref{fig:DWW_spin_locking_1h_60h_3D}]. Interestingly, the spin-locking signal exhibits a faster decay than that observed in the L3 sample [Fig.~\ref{fig:DWW_spin_locking_1h_60h_3D}], suggesting the presence of additional dynamic noise sources. These may originate from other paramagnetic impurities~\cite{haykal2022} or from off-resonantly driven \vbm spins in the denser \vbm ensemble. 
For numerical simulations of $C^{XX}$ and $C^{ZZ}$ for dense \vbm sample H3, we now incorporate the dipolar interaction-induced behavior as $C_3(t)$: local spin autocorrelation $\sum_i \langle S_i^z(t) S_i^z(0) \rangle$, simulated using cluster DTWA for dipolar XXZ spin dynamics (see Sec.~\ref{supp_sec4_v0}). 
The decay profile is then modeled as $C(t) = C_1(t)\,C_2(t)\,C_3(t)$, which also agrees well with the experimental results [Fig.~\ref{fig:60h_2D_3D_DWW_XY8}]. This agreement demonstrates that the measured signals capture the local spin autocorrelation associated with interaction-driven transport dynamics.

\section{Spin autocorrelations at Hydrodynamical Limit}\label{supp_sec9_v0}

\begin{figure}[h]
    \centering
    \includegraphics[width=0.7\linewidth]{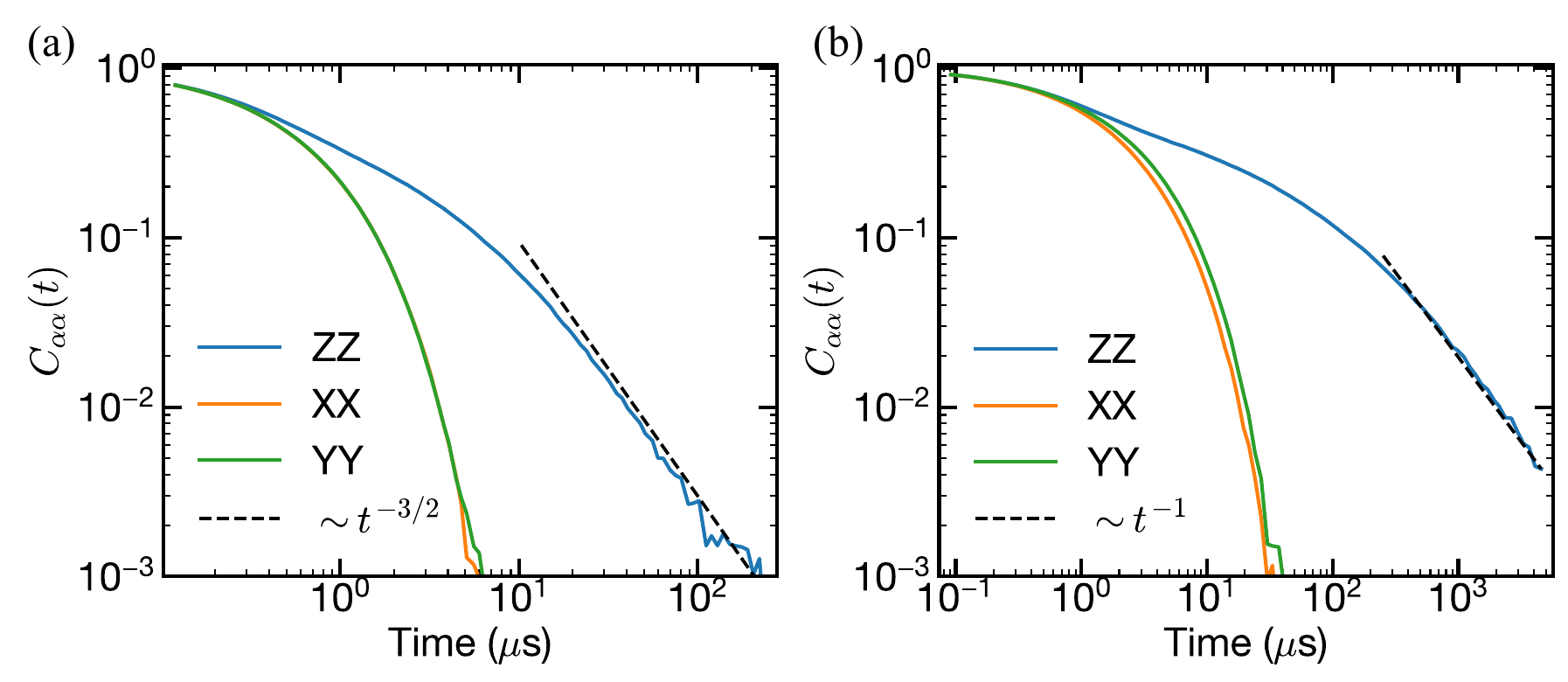}
    \caption{Long-time emergence of diffusive spin hydrodynamics. Numerical simulation of spin autocorrelation functions for sample H3 and H2. The dashed lines indicate the expected hydrodynamic power law $C_{zz}(t)\propto t^{-d/2}$.}
    \label{fig:hydro}
\end{figure}

At late times, the relaxation of the conserved spin polarization is expected to be governed by diffusive hydrodynamics, leading to a local spin autocorrelation $C_{zz}(t)\propto t^{-d/2}$, where $d$ is the spatial dimension. However, in a dilute, disordered spin ensemble, the onset of this asymptotic regime can be significantly delayed, making the apparent power-law exponent extracted at experimentally accessible times substantially smaller than the diffusive prediction.

To investigate this crossover, we extend our numerical simulations to much longer times and larger system sizes, containing up to approximately $1000$ spins with periodic boundary conditions. The large system size is essential to suppress finite-size saturation, which produces a long-time plateau at $C_{zz}\sim 1/N$. As shown in Fig. \ref{fig:hydro}, the autocorrelation eventually approaches the expected $t^{-d/2}$ scaling, confirming the emergence of conventional diffusive hydrodynamics beyond the experimentally accessible timescales.

\newpage
\bibliography{supplement}